\documentclass{article}
\usepackage{arxiv}
\usepackage[utf8]{inputenc}
\usepackage[T1]{fontenc}
\usepackage{amsmath,amssymb,amsfonts}
\usepackage{amsthm}
\usepackage{graphicx}
\usepackage{microtype}
\usepackage{booktabs}
\usepackage{url}
\usepackage{natbib}
\usepackage{caption}
\usepackage{float}
\usepackage{subcaption}
\usepackage[section]{placeins}
\usepackage{hyperref}

\newif\ifdraftfigures
\draftfiguresfalse
\newcommand{\paperimage}[2][]{%
  \ifdraftfigures
    \IfFileExists{#2}{\includegraphics[#1]{#2}}{\includegraphics[#1]{images/placeholder.pdf}}%
  \else
    \includegraphics[#1]{#2}%
  \fi
}

\title{Implicit Painting: Geometric Design of Two-Dimensional Vector Fields for Artistic Image Synthesis and Visualization}

\author{
\href{https://orcid.org/0000-0003-3618-4166}{\includegraphics[scale=0.06]{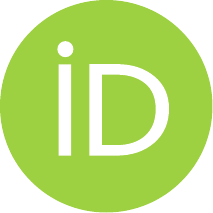}\hspace{1mm}Ergun Akleman} \\
Visual Computing \& Computational Media, SPVFA \\
Computer Science and Engineering, COE \\
Texas A\&M University, USA \\
\texttt{ergun@tamu.edu}
}
\date{December 2026}
\renewcommand{\shorttitle}{Implicit Painting}
\hypersetup{
  pdftitle={Implicit Painting: Geometric Design of Two-Dimensional Vector Fields for Artistic Image Synthesis and Visualization},
  pdfauthor={Ergun Akleman},
  pdfsubject={Computer graphics; vector field design; artistic image synthesis},
  pdfkeywords={implicit curves, dynamical systems, vector fields, artistic rendering, line integral convolution, image transport}
}

\begin{document}
\maketitle

\begin{abstract}
Designing vector fields with prescribed geometric behavior is a challenging problem. Implicitly defined curves provide an alternative to specifying vectors directly: a combination of normal and tangent fields derived from an implicit function defines a family of ordinary differential equations in which the curve can guide the motion. Building on our earlier work on implicit painting, this paper explores the use of this geometric approach to design two-dimensional vector fields for artistic image synthesis, image transformation, and vector field visualization. The interactive software suite provides complementary ways to use the same underlying flows, including trajectory rendering, photograph-based painting, curved integral convolution, and backward color transport. A further motivation is to construct test fields with explicitly prescribed geometric features for evaluating visualization methods.
\end{abstract}


\section{Introduction and Motivation}\label{sec:intro}

Vector fields are widely used in scientific visualization, computer graphics, image processing, and artistic image synthesis. Although the numerical representation of a vector field is relatively straightforward, designing a field whose trajectories exhibit a desired geometric behavior is considerably more difficult. Specifying vectors directly, or choosing the coefficients of an ordinary differential equation, does not necessarily provide intuitive control over the resulting motion. An alternative is to reverse the design process: rather than discovering the geometric structures that emerge from a given differential equation, we begin with desired geometric structures and construct differential equations whose trajectories behave in a prescribed manner relative to those structures.

In our earlier work on implicit painting, we used this principle to render implicitly defined surfaces and solids in three dimensions \citep{Akleman1998Surface,Akleman1998CSG}. We subsequently developed a two-dimensional formulation in which a combination of normal and tangent vector fields derived from an implicitly defined curve provides a simple mechanism for designing ordinary differential equations for illustrations, paintings, and animations \citep{AklemanKocak2015}. Although the two components and their coefficients were already present in the earlier formulation, the qualitative behaviors resulting from the different combinations of their signs were not organized into an explicit classification. In this paper, we revisit the construction from the broader perspective of geometric vector field design, making these behaviors explicit and using them as independent design controls.

\begin{figure}[htbp!]
\centering
\begin{subfigure}[b]{0.49\textwidth}
\centering
\paperimage[width=\linewidth]{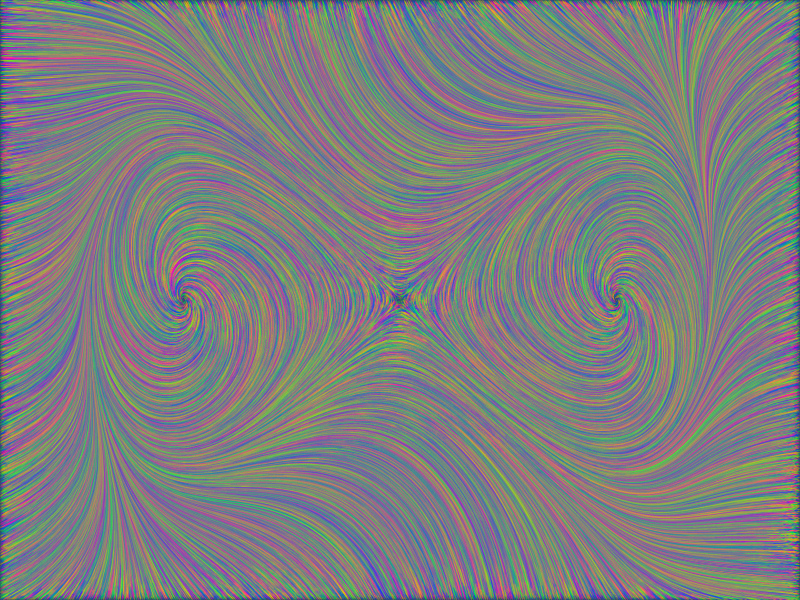}
\caption{Trajectory-based illustration.}
\end{subfigure}\hfill
\begin{subfigure}[b]{0.49\textwidth}
\centering
\paperimage[width=\linewidth]{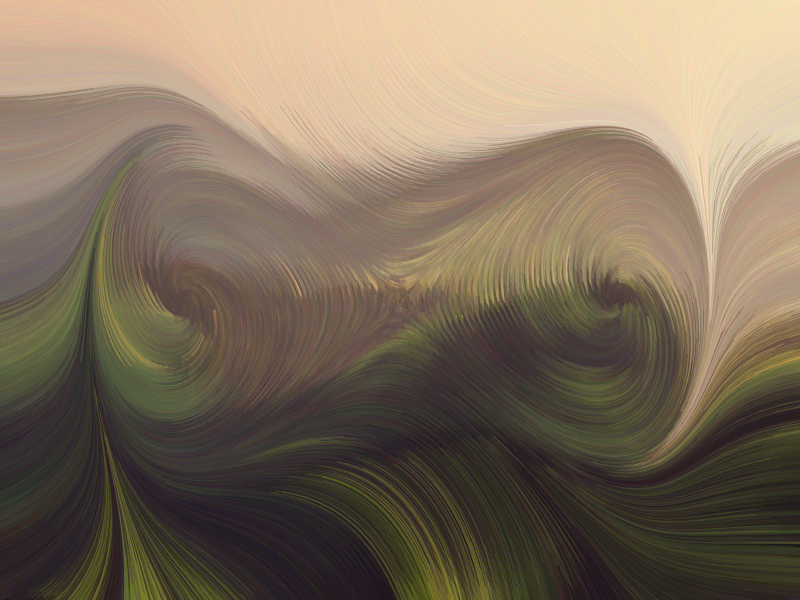}
\caption{Photograph-based painting.}
\end{subfigure}
\hfill
\begin{subfigure}[b]{0.49\textwidth}
\centering
\paperimage[width=\linewidth]{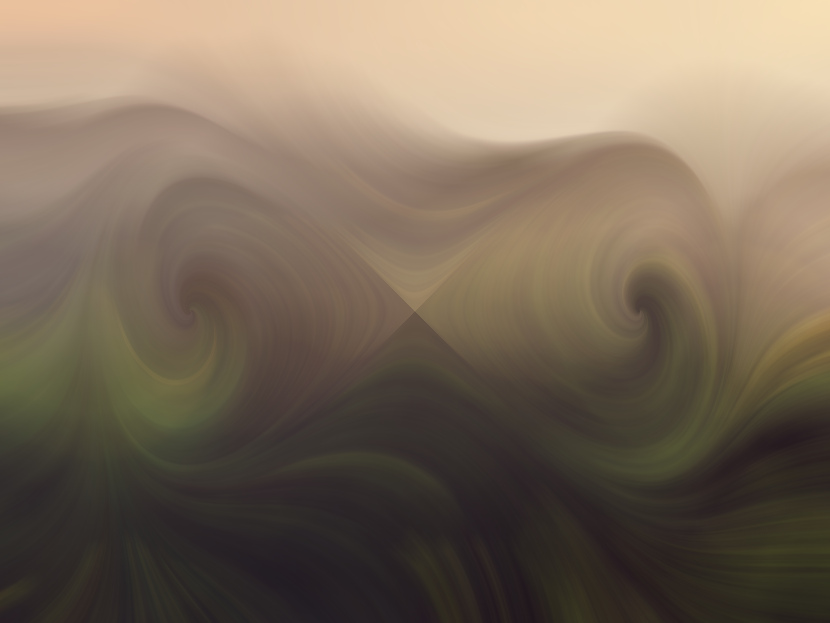}
\caption{Curved integral convolution.}
\end{subfigure}\hfill
\begin{subfigure}[b]{0.49\textwidth}
\centering
\paperimage[width=\linewidth]{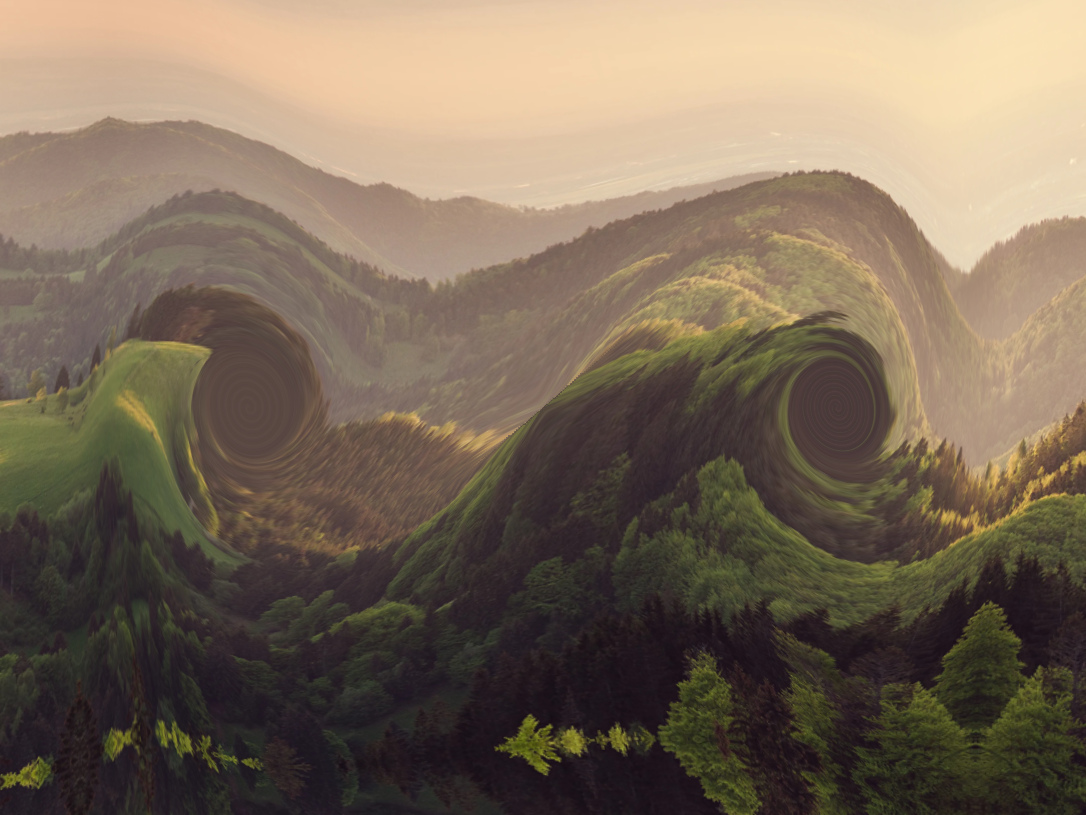}
\caption{Backward color transport.}
\end{subfigure}
\caption{Four complementary visual applications of vector
fields designed using the implicit curve
$f(x,y)=x^4-4(x^2-y^2)=0$.
The images demonstrate how a common geometric construction
can be used for different artistic and image-processing
operations. The source photograph for (b), (c), and (d)
is shown in Figure~\ref{fig:original}.}
\label{fig:teaser}
\end{figure}

\subsection{From Curve Design to Vector Field Design}

Let $f(x,y)=0$ define an implicit curve in the plane. At regular points, the gradient of $f$ is perpendicular to its level curves, and rotating the gradient by $90^\circ$ produces a tangent vector field. These two directions provide geometrically meaningful components of motion: motion normal to the level curves and motion along them. To make the qualitative role of the coefficients explicit, consider the following sign convention:
\begin{equation}
\dot{\mathbf{x}}=\alpha f\nabla f+\beta J\nabla f,
\qquad
J\nabla f=(-f_y,f_x).
\label{eq:intro_signed_field}
\end{equation}
Here, $\alpha$ controls the normal component and $\beta$ controls the tangent component. The factor $f$ in the normal term is essential: it reverses the direction of normal motion on opposite sides of a regular zero contour and makes the normal component vanish on that contour. Consequently, $\alpha<0$ produces attraction toward the zero contour in its regular neighborhood, whereas $\alpha>0$ produces repulsion. The case $\alpha=0$ eliminates normal motion, allowing particles to follow their initial level curves. For a regular simple closed curve whose implicit function is negative inside and positive outside, $\beta>0$ produces counterclockwise circulation and $\beta<0$ produces clockwise circulation. The case $\beta=0$ eliminates the tangential component of motion.

\begin{figure}[htbp!]
\centering
\paperimage[width=0.5\linewidth]{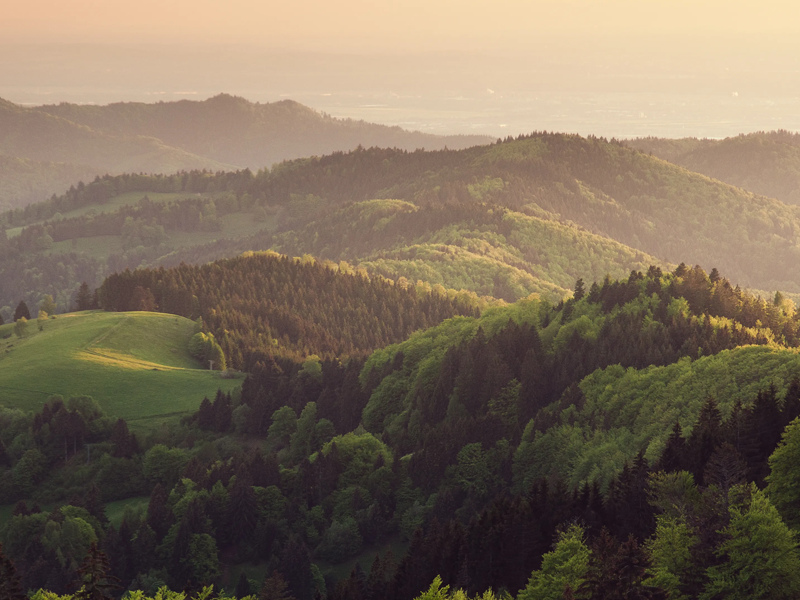}
\caption{Original photograph used in Figure~\ref{fig:teaser}(b), (c), and (d).}
\label{fig:original}
\end{figure}

\begin{table}[htbp!]
\centering
\caption{Nine qualitative normal--tangential flow regimes around a regular closed implicit curve, with $f<0$ inside and $f>0$ outside. The four regimes in the corners combine both components of motion. The zero cases isolate one component or eliminate motion entirely.}
\label{tab:intro_flow_regimes}
\small
\begin{tabular}{@{}llll@{}}
\toprule
 & $\beta>0$ (CCW) & $\beta=0$ & $\beta<0$ (CW) \\
\midrule
$\alpha<0$ & Attractive CCW & Pure attraction & Attractive CW \\
$\alpha=0$ & Pure CCW & Static & Pure CW \\
$\alpha>0$ & Repulsive CCW & Pure repulsion & Repulsive CW \\
\bottomrule
\end{tabular}
\end{table}

This separation identifies four principal oriented flow behaviors when both coefficients are nonzero: counterclockwise attraction, clockwise attraction, counterclockwise repulsion, and clockwise repulsion. Including zero coefficients yields five additional limiting cases, as summarized in Table~\ref{tab:intro_flow_regimes}. In the two pure-normal cases, points on the zero contour are stationary; when both coefficients are zero, the entire field is stationary. We refer to these sign-defined regimes as \emph{vector-topological behaviors} to emphasize the qualitative motion relative to a prescribed oriented curve rather than the particular lengths of its vectors. This terminology describes a design-level classification, not a classification of all possible phase portraits or a claim that all nine regimes are topologically inequivalent under arbitrary coordinate transformations.

A particularly useful consequence is that the geometry of the implicit curve, the normal tendency (attraction or repulsion), and the tangential orientation can be chosen separately. Changing the signs switches the qualitative regime without requiring a change in the prescribed geometry; changing the magnitudes of the coefficients modifies the relative strengths of the two components. The resulting field may still contain critical points, singularities, and other features determined by the implicit function. Nevertheless, this construction gives the designer direct control over the intended behavior in regular regions near the selected curves.

\begin{figure}[htbp!]
\centering
\begin{subfigure}[b]{0.32\textwidth}
\paperimage[width=\linewidth]{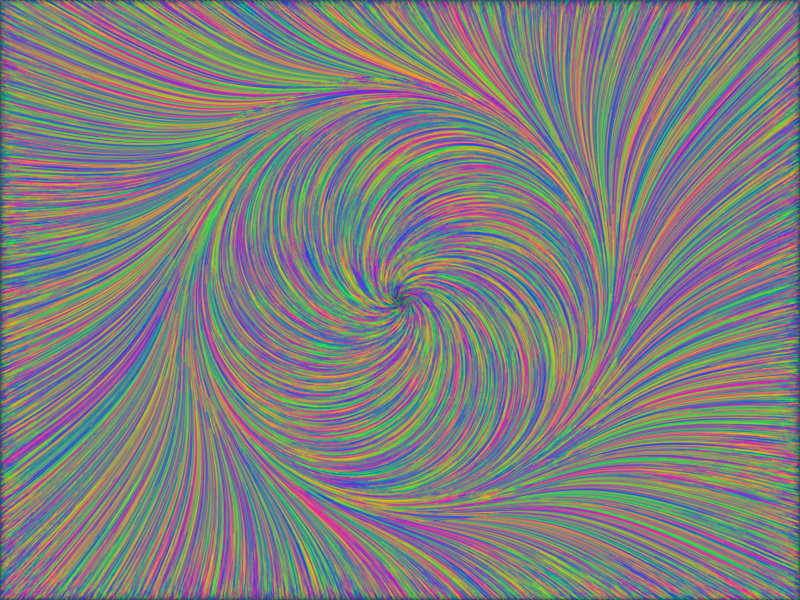}
\caption{$\alpha =-4$ and $\beta=-4$.}
\end{subfigure}\hfill
\begin{subfigure}[b]{0.32\textwidth}
\paperimage[width=\linewidth]{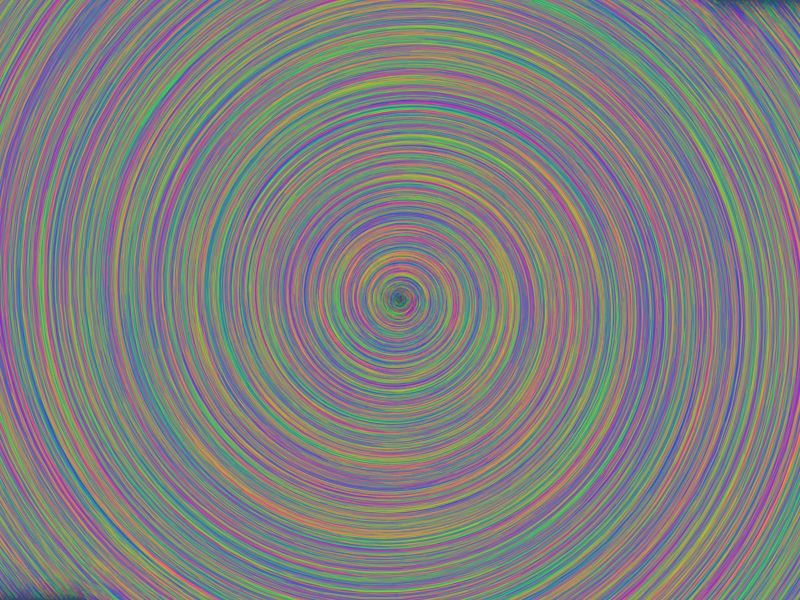}
\caption{$\alpha=0$ and $\beta=-4$.}
\end{subfigure}
\hfill
\begin{subfigure}[b]{0.32\textwidth}
\paperimage[width=\linewidth]{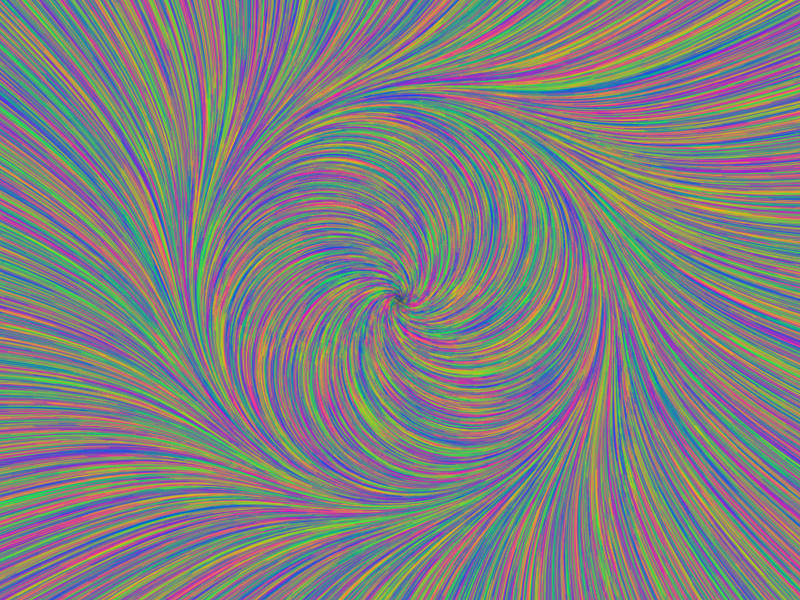}
\caption{$\alpha=4$ and $\beta=-4$.}
\end{subfigure}
\hfill
\begin{subfigure}[b]{0.32\textwidth}
\paperimage[width=\linewidth]{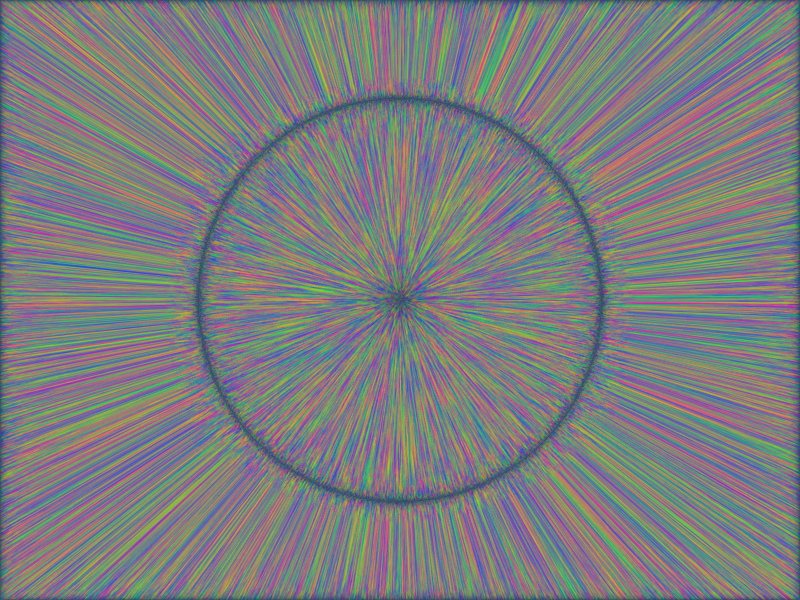}
\caption{$\alpha=-4$ and $\beta=0$.}
\end{subfigure}\hfill
\begin{subfigure}[b]{0.32\textwidth}
\paperimage[width=\linewidth]{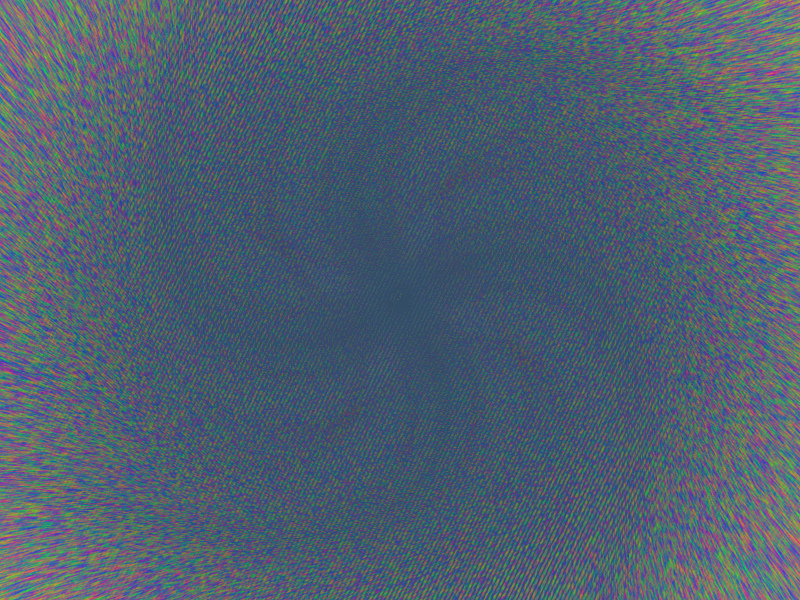}
\caption{$|\alpha| \approx 0$  and $|\beta| \approx 0$.}
\end{subfigure}
\hfill
\begin{subfigure}[b]{0.32\textwidth}
\paperimage[width=\linewidth]{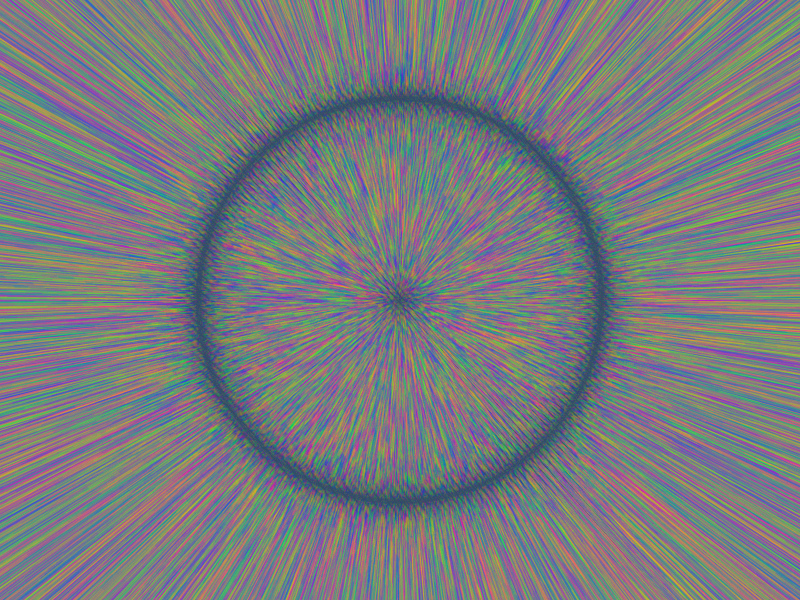}
\caption{$\alpha=4$ and $\beta=0$.}
\end{subfigure}
\hfill
\begin{subfigure}[b]{0.32\textwidth}
\paperimage[width=\linewidth]{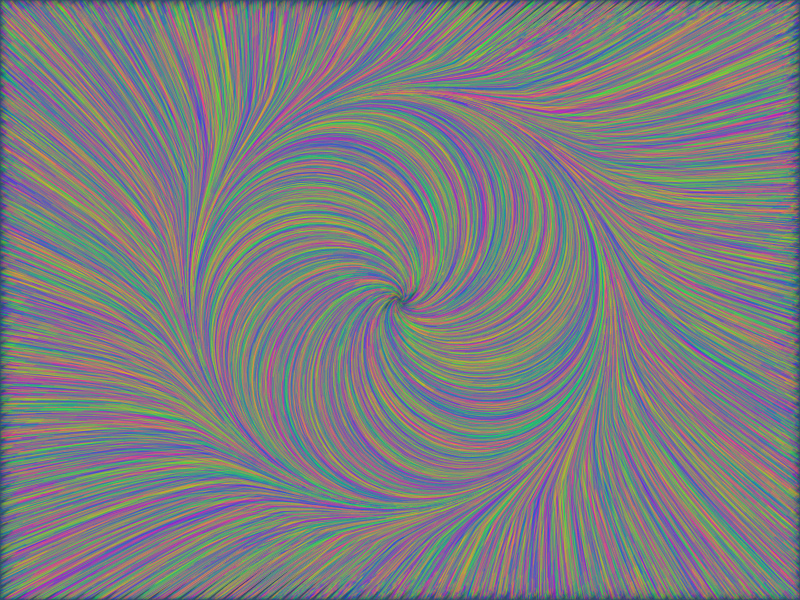}
\caption{$\alpha=-8$ and $\beta=8$.}
\end{subfigure}\hfill
\begin{subfigure}[b]{0.32\textwidth}
\paperimage[width=\linewidth]{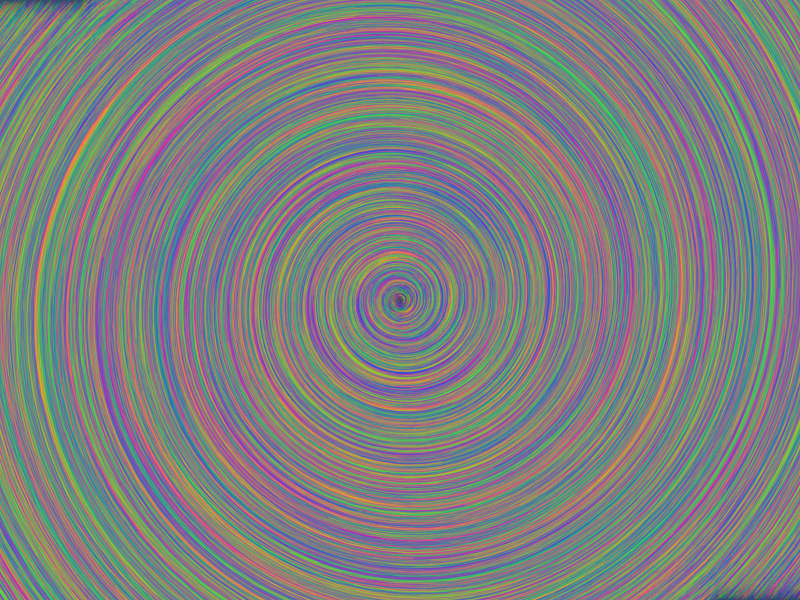}
\caption{$\alpha=0$ and $\beta=8$.}
\end{subfigure}
\hfill
\begin{subfigure}[b]{0.32\textwidth}
\paperimage[width=\linewidth]{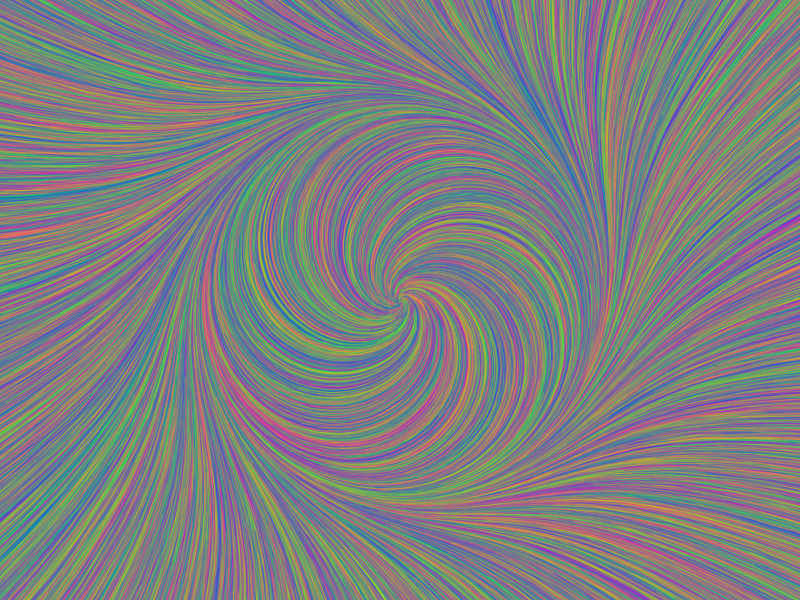}
\caption{$\alpha=8$ and $\beta=8$.}
\end{subfigure}
\hfill
\caption{Nine qualitative flow regimes obtained by varying
the normal coefficient $\alpha$ and the tangential
coefficient $\beta$ while keeping the implicit function
$f(x,y)=x^2+y^2-1$ unchanged.
Simultaneously reversing both coefficients preserves the
unoriented trajectory geometry. The larger coefficient
magnitudes in the bottom row change the speed of motion;
in relative integration this can change the extent of the
rendered trajectories without changing their exact paths
under a common rescaling.
Panel (e) illustrates the near-zero coefficient case.}
\label{fig:teaser1}
\end{figure}

\subsection{Motivation and Applications}

The motivation for this work is not limited to constructing differential equations with prescribed geometric features. Once such a vector field is available, the same field can serve as the basis for several computational processes, illustrated in Figure~\ref{fig:teaser}.

\paragraph{Artistic image synthesis.}
A vector field can guide particles and brush strokes to generate abstract illustrations, animations, and paintings derived from photographs. Line integral convolution (LIC) \citep{CabralLeedom1993} also offers a complementary way to create images by filtering a texture or image along flow trajectories. Rather than treating the resulting patterns solely as representations of preexisting scientific data, we treat the design of the underlying vector field as part of the artistic process. Geometric control of the field can therefore provide a means of controlling the structure of flow-based artworks.

\paragraph{Image transformations.}
The flow of a designed differential equation can also be interpreted as an image-space transformation. By transporting color information along trajectories, one can explore geometric rearrangements of source images, with the implicit curves providing a means of controlling the underlying flow. Forward trajectory painting, curved integral convolution, and backward color transport use this common geometric information in different ways and can produce different types of images.

\paragraph{Evaluation of vector field visualization methods.}
Designed fields can provide controlled examples for investigating how visualization methods communicate known features of a flow. In particular, we can keep the geometry of the implicit curve fixed while independently changing the normal tendency and the direction of circulation. These controlled variations make it possible to examine which visualization methods reveal attraction, repulsion, and the orientation of trajectories, and which are primarily sensitive to unoriented streamline geometry. For example, conventional symmetric LIC does not in general distinguish a field from its complete reversal, even though the corresponding directed flows have opposite normal and tangential behaviors. This makes the sign-defined regimes useful as a basis for comparative visualization experiments.

\begin{figure}[htbp!]
\centering
\begin{subfigure}[b]{0.49\textwidth}
\paperimage[width=\linewidth]{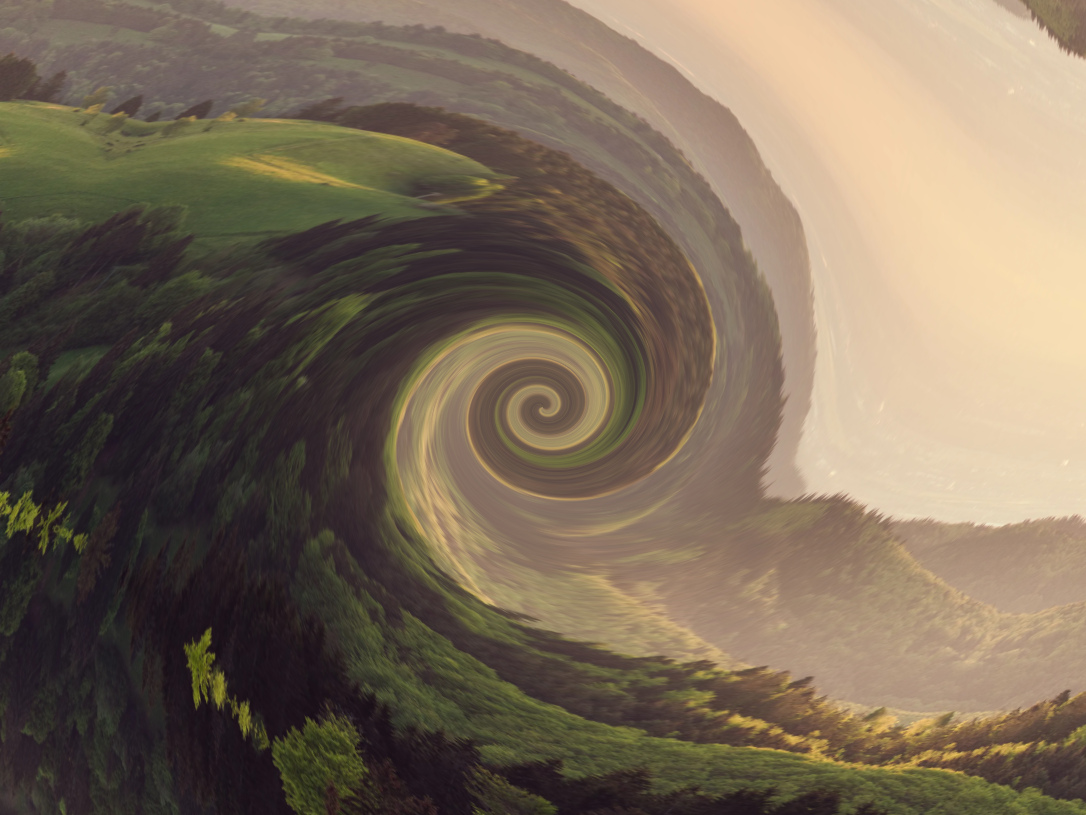}
\caption{$\beta <0$.}
\end{subfigure}\hfill
\begin{subfigure}[b]{0.49\textwidth}
\paperimage[width=\linewidth]{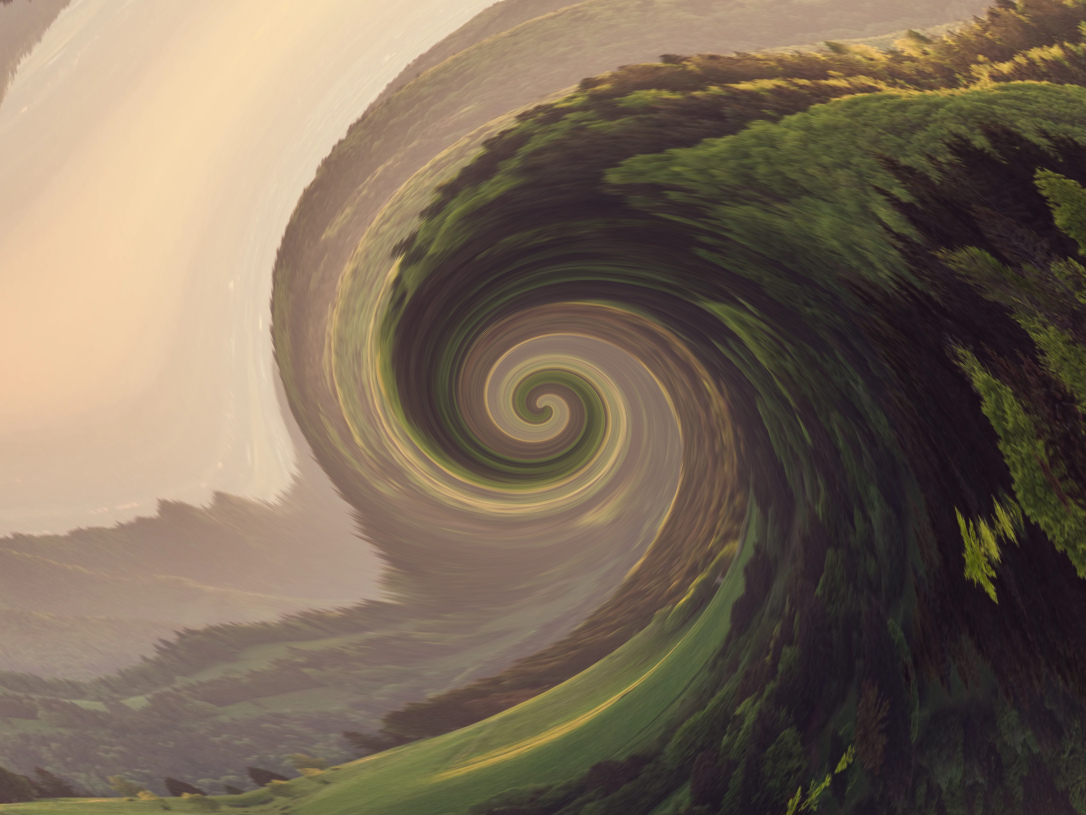}
\caption{$\beta > 0$.}
\end{subfigure}
\hfill
\caption{The effect of reversing the tangential coefficient
$\beta$ in backward color transport using the circular
implicit function $f(x,y)=x^2+y^2-1$.
The two images exhibit spiral deformations with opposite
handedness.}
\label{fig:teaser2}
\end{figure}

\subsection{Contributions and Organization}

The principal contributions of this paper are as follows:

\begin{itemize}
\item \textbf{An explicit classification of geometrically controlled vector field behaviors.} We distinguish the normal and tangential components of motion through their signs, including their zero cases, and organize the resulting nine qualitative regimes around a prescribed implicit curve. This classification makes explicit the design controls implicit in our earlier formulation.

\item \textbf{A common framework for flow-based visual computing applications.} We bring together trajectory visualization and painting, differential-equation photo painting, curved integral convolution, and backward color transport within an interactive software suite. The mathematical foundation is shared across these applications, while their computational interpretation and image-generation processes differ.

\item \textbf{Geometric control of convolution-based artistic images and flow-based transformations.} We explore how prescribed implicit geometry and independent control of the normal and tangent components can guide the appearance of flow-based images and the transformation of existing images.

\item \textbf{A framework for constructing controlled vector field visualization test cases.} We propose using implicit curves and their sign-defined behaviors to create families of test fields with known geometric and local dynamical properties. Such families provide a means of examining the capabilities and limitations of different visualization techniques under controlled variations of the underlying flow.
\end{itemize}

The remainder of the paper is organized as follows. Section~\ref{sec:previouswork} discusses the relationship of this work to previous research. Section~\ref{sec:theory} presents the mathematical framework for designing vector fields from implicit curves, and Section~\ref{sec:implementation} describes the numerical formulation and interactive software. Section~\ref{sec:results} illustrates the applications and discusses the use of controlled test fields. Finally, Section~\ref{sec:discussion} summarizes the implications and limitations of the approach and identifies directions for future work.

\begin{figure}[htbp!]
\centering
\begin{subfigure}[b]{0.32\textwidth}
\paperimage[width=\linewidth]{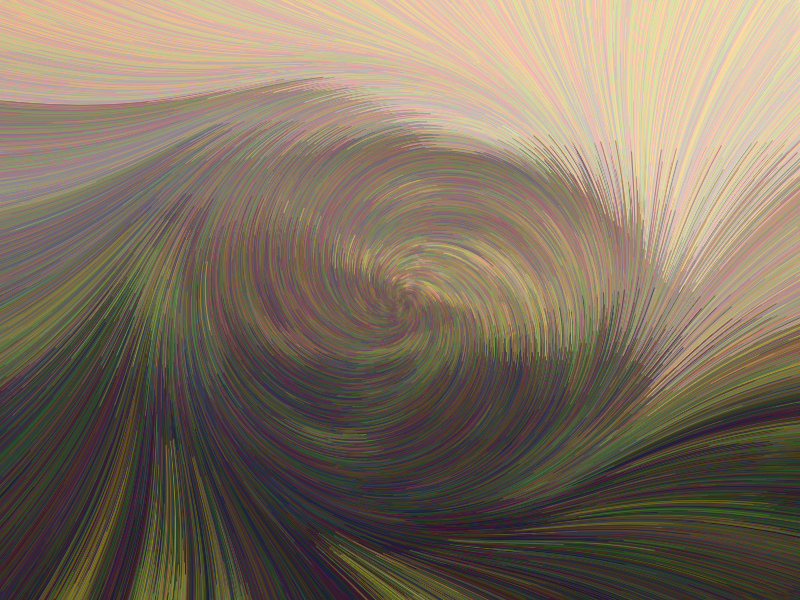}
\caption{$\alpha =-4$.}
\end{subfigure}\hfill
\begin{subfigure}[b]{0.32\textwidth}
\paperimage[width=\linewidth]{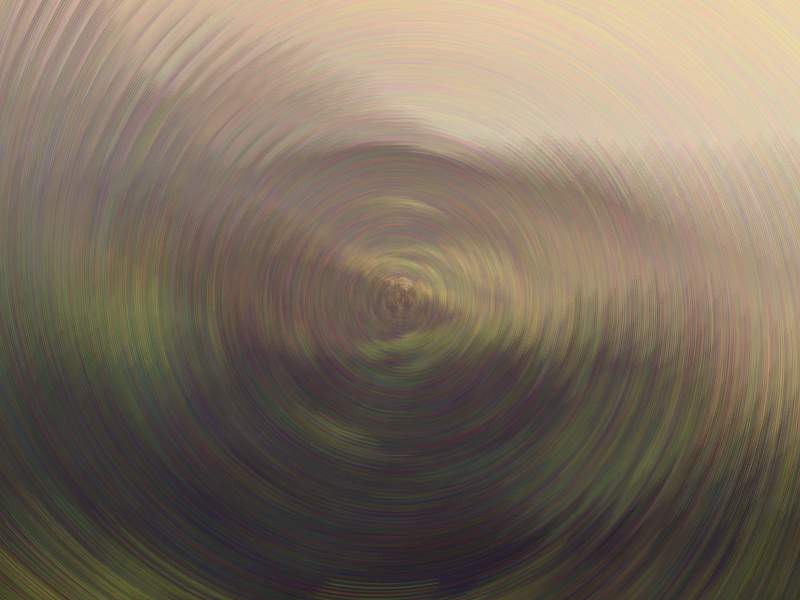}
\caption{$\alpha=0$.}
\end{subfigure}
\hfill
\begin{subfigure}[b]{0.32\textwidth}
\paperimage[width=\linewidth]{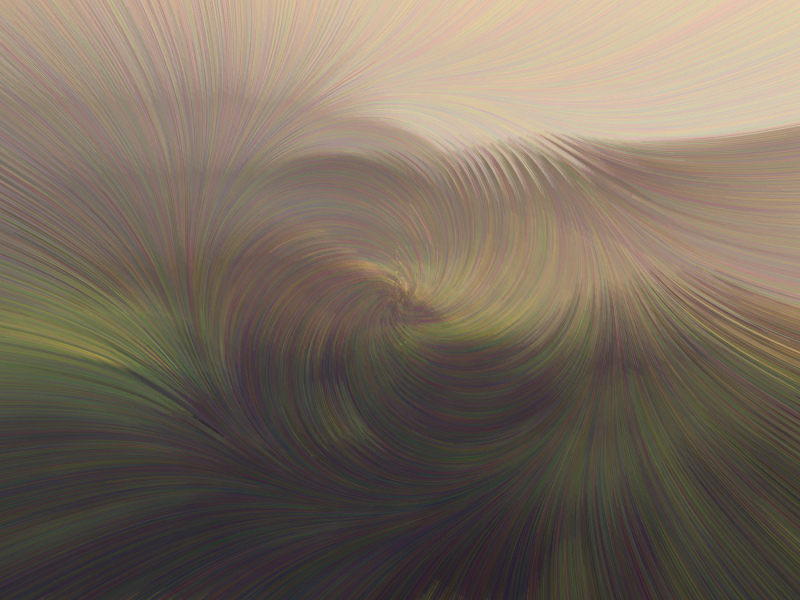}
\caption{$\alpha=4$.}
\end{subfigure}
\hfill
\caption{The effect of the normal coefficient $\alpha$
on photograph-based painting using the circular implicit
function $f(x,y)=x^2+y^2-1$. The three images correspond
to attraction, pure circulation, and repulsion,
respectively, illustrating how the normal component
influences the geometric organization of brush strokes.}
\label{fig:teaser3}
\end{figure}
\section{Previous Work}\label{sec:previouswork}

The development of a differential equation from prescribed geometric and qualitative properties connects several research areas that have evolved largely independently, including dynamical systems, computer-aided geometric design, scientific visualization, robotics, and non-photorealistic rendering. We review these areas from the perspective of designing vector fields rather than solely analyzing or visualizing existing fields. We then discuss the relationship of the present framework to our earlier implicit painting research and to complementary methods of flow-based image synthesis and transformation.

\subsection{Analysis and Design of Dynamical Systems}

The qualitative theory of ordinary differential equations provides powerful tools for understanding the behavior of solutions without necessarily computing them explicitly. In particular, the analysis of equilibria, periodic orbits, stability, and bifurcations provides a foundation for interpreting the geometric structures of vector fields. \citet{Kocak1989} developed an experimental approach to studying differential and difference equations using PHASER, an interactive computer program that facilitates the investigation of dynamical systems. \citet{HaleKocak1991} presented a systematic mathematical treatment of the geometry and bifurcations of dynamical systems, including planar autonomous systems, periodic orbits, and conservative and gradient systems. These works illustrate the importance of combining mathematical analysis with visual and computational experimentation.

A complementary problem arises in engineering and design. In the conventional analysis problem, the differential equation is specified and its qualitative behavior is sought. In the design problem, the desired geometric and qualitative behavior is specified first, and an appropriate differential equation is sought. Although these two perspectives are closely connected, an interactive design method requires a representation in which changes to the design parameters have predictable geometric consequences. Even relatively simple systems can exhibit substantial changes in their phase portraits as their coefficients are varied. Constructing a family of equations whose coefficients have explicit geometric interpretations is therefore particularly useful for a designer. The distinction between the analysis and design perspectives is central to our approach; it does not imply that inverse or constructive problems have been neglected in the mathematical literature.

\subsection{Inverse Problems and Realization of Limit Cycles}

The mathematical literature on inverse problems of dynamical systems includes early work by \citet{Almukhamedov1963,Almukhamedov1965} on the relationship between the construction of differential equations and prescribed limit cycles. A related problem, commonly referred to as the realization problem for limit cycles, is to determine whether vector fields belonging to a specified class can exhibit a prescribed configuration of periodic orbits. For example, \citet{LlibreRodriguez2004} provided an explicit construction of planar polynomial vector fields whose limit-cycle configurations are topologically equivalent to prescribed finite configurations of pairwise disjoint simple closed curves. \citet{MargalefPeralta2016} extended this line of research to realizations with prescribed periods, multiplicities, and stability properties, subject to appropriate compatibility conditions.

These results are particularly significant for the constructive theory of planar dynamical systems. Our objective differs in emphasis: rather than seeking a polynomial differential equation that realizes a given configuration up to topological equivalence, we use an implicit function as a geometric design primitive and derive a vector field directly from its differential properties. We are not restricted to polynomial implicit functions, provided that the required derivatives exist in the regions of interest. A regular component of the prescribed zero contour is an invariant curve of our construction, and its local normal stability and tangential orientation can be selected independently. This approach permits the use of implicit modeling operations for defining relatively complex geometric configurations. It also admits cases with no normal motion or no tangential motion, which are useful in visual computing even when they do not constitute isolated periodic orbits. We do not seek to characterize all possible global phase portraits or replace the more general realization theorems.

\subsection{Geometric Vector Field Design in Computer Graphics}

The representation of vector field topology in terms of critical points and their connections was established as an important visualization technique by \citet{HelmanHesselink1989}. While topology extraction begins with an existing vector field, topology-based design reverses this process. In particular, \citet{Theisel2002} introduced a construction in which control polygons specify critical points and separatrices, and a piecewise-linear field is constructed to realize the specified topological skeleton. Theisel also identified the use of such designed fields as test data for judging the effectiveness of vector field visualization techniques. This motivation is closely related to our proposed use of implicit-curve-based fields for controlled visualization experiments.

\citet{ZhangMischaikowTurk2006} developed a vector field design system for planar domains and surfaces that combines basis vector fields and supports operations for moving and canceling singularities. Their work demonstrates the usefulness of explicitly controlling vector field features for computer graphics applications, including texture synthesis and artistic rendering. \citet{ChenEtAl2007} extended topological vector field design and editing to periodic orbits, using techniques based on Conley theory and Morse decomposition. Their system incorporates constraints for creating periodic orbits near user-specified curves, as well as operations for simplifying and analyzing the resulting fields. They also constructed examples with prescribed periodic-orbit properties to investigate visualization methods. Other approaches have emphasized the efficient construction of smoothly varying tangent vector fields from user-specified constraints. For example, \citet{FisherEtAl2007} formulated interactive field design over triangle meshes using discrete differential forms and constrained least squares.

These approaches demonstrate that both mathematical topology and geometric constraints can provide meaningful design controls. Our approach is complementary in that the primary design primitive is an implicit function, from which the normal and tangent components of a planar vector field are obtained directly. We do not require specification of a complete topological skeleton or numerical optimization of a sampled field to establish the invariance of a regular prescribed zero contour. Conversely, the implicit function does not automatically prescribe all other critical points, separatrices, or global connections in the field. Our sign-defined regimes provide a compact mechanism for exploring variations in local flow behavior while keeping the implicit geometry fixed. Such families can supplement existing techniques for constructing visualization test data, particularly when the effect of changing the orientation or normal stability of the motion is of interest.

\subsection{Guiding Vector Fields in Robotics}

The problem of producing motion along a geometrically prescribed curve also arises naturally in motion planning and robotic control. In this context, the vector field is designed to direct a physical agent toward a path and subsequently guide it along that path. \citet{GoncalvesEtAl2010} constructed vector fields for convergence to and circulation along curves defined in $n$-dimensional spaces, including time-varying curves represented by the intersection of implicit hypersurfaces. In their construction, a potential-based normal component induces convergence, while a component orthogonal to the associated gradients produces circulation. The sign of the latter component controls the circulation direction. This is a particularly close relationship to the decomposition of motion into curve-normal and tangential components in implicit painting.

In subsequent work, \citet{KapitanyukEtAl2018}, first made available as a preprint in 2016, developed an implicit-curve-based guiding vector field for path-following control of nonholonomic mobile robots. Their unnormalized guiding field combines a tangent vector with a negative error-weighted gradient. When the tracking error is taken to be the implicit function itself, this is a special case of the normal--tangent formulation described in Section~\ref{sec:intro}, up to a choice of tangential orientation and coefficients. They investigate convergence conditions, the effect of critical points, and the construction of a controller that steers a physical robot along the resulting field.

In robot path-following applications, convergence to the target path and persistent motion along it are typically the desired properties. In artistic image synthesis and flow-based image processing, however, repulsion, elimination of the normal component, or elimination of the tangential component may be equally useful. Rather than considering these choices only as changes to the behavior of a path-following controller, we explicitly organize the signs of the two components as qualitative design regimes. Our emphasis is not the control of a physical robot but the use of the field itself as a geometric object for visual computing. The related robotics literature also suggests possible directions for future extensions to time-varying implicit curves and higher-dimensional spaces.

\subsection{Implicit Painting and Particle-Based Rendering}

The present framework builds on our earlier work on implicit painting, initially developed for three-dimensional objects and later extended to two-dimensional images. We briefly review both developments and their relationship to particle-based rendering.

\subsubsection{Implicit Painting in Three Dimensions}

Implicit representations have long been used in the construction and rendering of geometric objects. \citet{BloomenthalWyvill1990} investigated techniques for interactively designing and visualizing implicit surfaces, including gradient-based methods for locating points on such surfaces. \citet{WitkinHeckbert1994} introduced a particle-based method for sampling and controlling implicit surfaces in which particles are constrained to remain on a surface and can move tangentially to obtain more uniform sampling distributions. Local repulsion between particles facilitates their distribution over the surface.

Our earlier work on implicit painting \citep{Akleman1998Surface,Akleman1998CSG} used particle motion to create a painting process on implicit surfaces and solids. Instead of using particles solely to sample a surface, we treated their trajectories as continuously drawn brush strokes and the geometric objects as three-dimensional canvases. These publications provide the historical foundation for our use of geometrically defined objects to guide simulated brush motion.

Subsequent research on the artistic rendering of implicit models also explored the use of moving particles for stroke construction. \citet{FosterEtAl2005}, who discussed our earlier implicit painting methods, employed particle-based sampling to locate and stylize outlines and other important surface features of BlobTree implicit models. \citet{JeppEtAl2006} used steering and flocking behaviors to guide particles and place pen-and-ink strokes on implicit models. In contrast to methods that emphasize the depiction of existing geometric surfaces, in the present two-dimensional work the geometry of the implicit curve and the dynamics derived from it are themselves design tools for creating imagery.

\subsubsection{Two-Dimensional Implicit Painting}

The direct mathematical predecessor of the present work is \citet{AklemanKocak2015}. In that work, we developed designed families of two-dimensional differential equations by combining curve-normal and tangent vector fields derived from implicit functions. The method permitted us to make an implicitly represented curve an attracting orbit while controlling the normal and tangential components of the flow. We used the resulting trajectories for abstract illustrations, animations, and photograph-based paintings.

The mathematical construction in that paper is retained here. The present work places additional emphasis on a systematic treatment of the signs of both coefficients, including the cases in which one or both components vanish. It treats the resulting attraction, repulsion, and oriented circulation as complementary design choices rather than restricting attention to attracting orbits. Moreover, the current suite uses the designed fields not only for particle motion and brush strokes but also for convolution-based image synthesis and backward color transport. This facilitates comparisons between distinct visual computing processes operating on the same underlying geometric vector field.

\subsection{Flow Visualization and Artistic Image Synthesis}

Beyond directly rendering trajectories, vector fields can be used to filter textures and transport image colors. These operations establish connections between two complementary research areas: scientific visualization and artistic image synthesis.

\subsubsection{Line Integral Convolution and Flow Visualization}

\citet{CabralLeedom1993} introduced line integral convolution (LIC), in which a texture is filtered along trajectories of a vector field. The method reveals the geometric organization of the flow through the characteristics of the resulting image. \citet{StallingHege1995} introduced techniques for accelerating the calculation of LIC and making it independent of the input resolution. Conventional LIC using a symmetric kernel does not, however, distinguish the two orientations of the same streamline. To address this limitation, \citet{WegenkittlEtAl1997} developed oriented line integral convolution (OLIC), using an asymmetric kernel and a sparse input texture to communicate the orientation of a flow.

Another relevant texture-based method is the image-based flow visualization (IBFV) technique of \citet{VanWijk2002}, which simulates the transport and decay of dye by repeatedly warping images and blending them with background textures. It provides a common computational framework for generating different types of two-dimensional flow visualizations, including animated textures, particle-like effects, and streamlines. These developments demonstrate that distinct visual representations can be obtained from a common vector field.

The possibility of constructing fields with known qualitative features for testing visualization techniques has been recognized in earlier work \citep{Theisel2002,ChenEtAl2007}. Our framework provides a particular family of controlled examples in which the implicit geometry remains unchanged while the signs of the normal and tangent coefficients are varied. Simultaneously reversing both coefficients reverses the orientation of every trajectory without altering its unoriented geometric path. Consequently, the four regimes in which both coefficients are nonzero form two pairs of mutually time-reversed fields, making them suitable test cases for distinguishing visual representations of streamline geometry from those of directed motion.

\subsubsection{Image Advection, Warping, and Artistic Rendering}

In non-photorealistic rendering, \citet{Hertzmann1998} demonstrated the use of spatially varying curved brush strokes and colors from a reference photograph to create images with a painterly appearance. In this approach, information derived from the source image guides the arrangement of the brush strokes. LIC has also been used explicitly for artistic rendering. \citet{WangLee2003} presented impressionist LIC (ILIC), which uses directional information derived from photographs to produce stylized images. \citet{LindemeierEtAl2013} incorporated LIC into a painterly rendering process to generate brush strokes for the eDavid painting robot. These methods establish that convolution along a vector field is useful for artistic purposes as well as scientific visualization.

Our objective complements these approaches because the underlying vector field is itself a subject of geometric design. An implicit curve can prescribe the organization of an artwork independently of the colors and structures in a source photograph. The source image is therefore optional for abstract image synthesis or can serve as a separate input when producing photograph-based artworks. The same field can be used with different rendering and transformation methods without redesigning its geometry.

An additional connection is to image advection and flow-induced warping. The use of backward characteristic tracing for transport is well established in computer graphics, for example in the fluid simulation method of \citet{Stam1999}. Image-based flow visualization \citep{VanWijk2002} likewise transforms image information according to the underlying flow. Our use of backward color transport shares the idea of evaluating source information at positions determined by tracing a flow backward. In our setting, however, the underlying field is obtained from prescribed implicit geometry rather than being required to satisfy the governing equations of a physical fluid. Thus, the image transformation itself can become part of the artistic design process, while the geometric framework remains common to the other visual computing applications.

\section{Theoretical Framework}\label{sec:theory}

We present the mathematical construction underlying all four applications. Starting from an implicit function, we establish how normal and tangential motion can be controlled independently, discuss more complex implicit geometries, and formulate the resulting flows as image-space transformations.

\subsection{Implicit Curves and Their Associated Vector Fields}
Let $f:\Omega\subseteq\mathbb{R}^2\rightarrow\mathbb{R}$ be a differentiable implicit function, and let its zero set be
\begin{equation}
 C(f)=\{\mathbf{x}\in\Omega:f(\mathbf{x})=0\}.
 \label{eq:curve}
\end{equation}
At regular points, the gradient field $\nabla f=(f_x,f_y)$ is normal to the level sets. Rotating it counterclockwise by $90^\circ$ in Cartesian coordinates produces the tangential field
\[
 J\nabla f=(-f_y,f_x),\qquad \nabla f\cdot J\nabla f=0.
\]
Equivalently, embedding the plane in a right-handed three-dimensional coordinate system and taking $\mathbf{k}=(0,0,1)$, the tangential field is obtained from the cross product $\mathbf{k}\times(f_x,f_y,0)=(-f_y,f_x,0)$, whose first two components give $J\nabla f$.
We use the sign convention introduced in Section~1.1 throughout this paper. The geometric construction follows our earlier work \citep{AklemanKocak2015}, with the coefficients and tangential orientation chosen here to make the qualitative behavior of the flow explicit.

\begin{figure}[htbp!]
\centering
\begin{subfigure}[b]{0.49\textwidth}
\fbox{\paperimage[width=\linewidth]{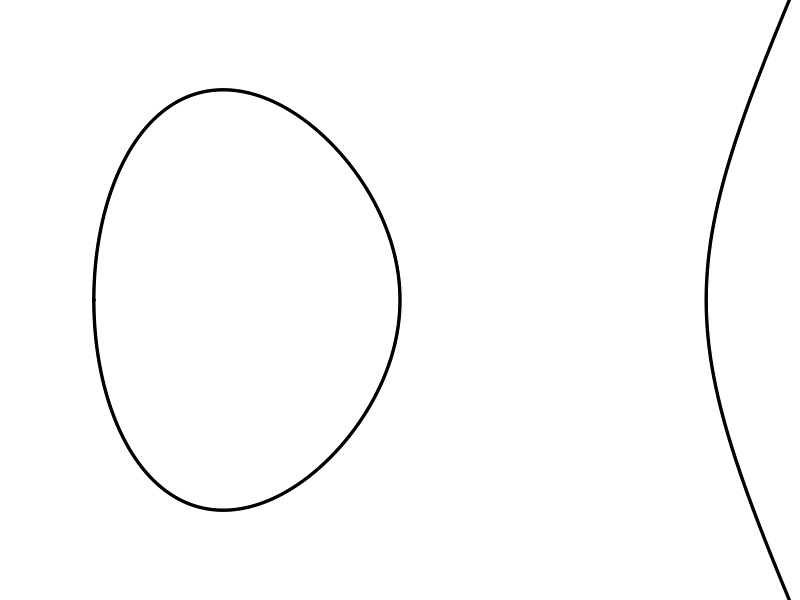}}
\caption{$y^2-x^3+1.5x=0$.}
\end{subfigure}\hfill
\begin{subfigure}[b]{0.49\textwidth}
\fbox{\paperimage[width=\linewidth]{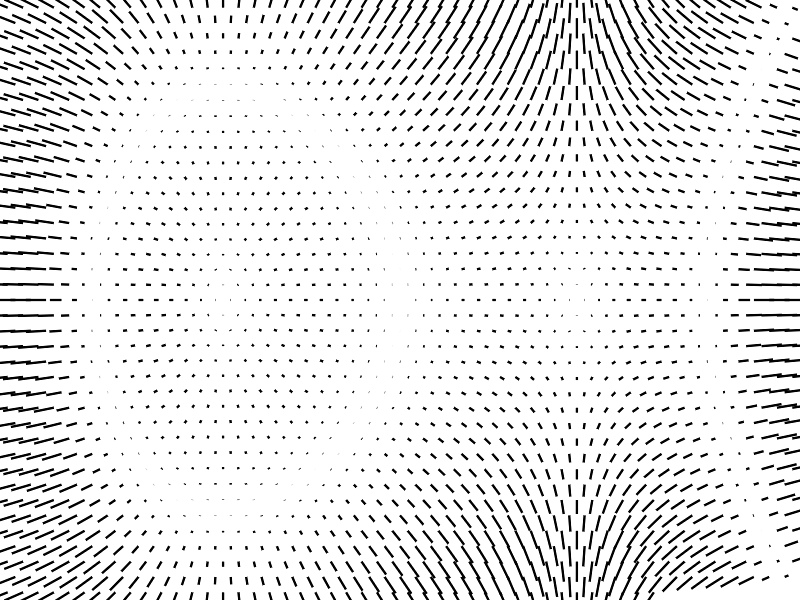}}
\caption{Curve-normal field.}
\end{subfigure}\hfill
\begin{subfigure}[b]{0.49\textwidth}
\fbox{\paperimage[width=\linewidth]{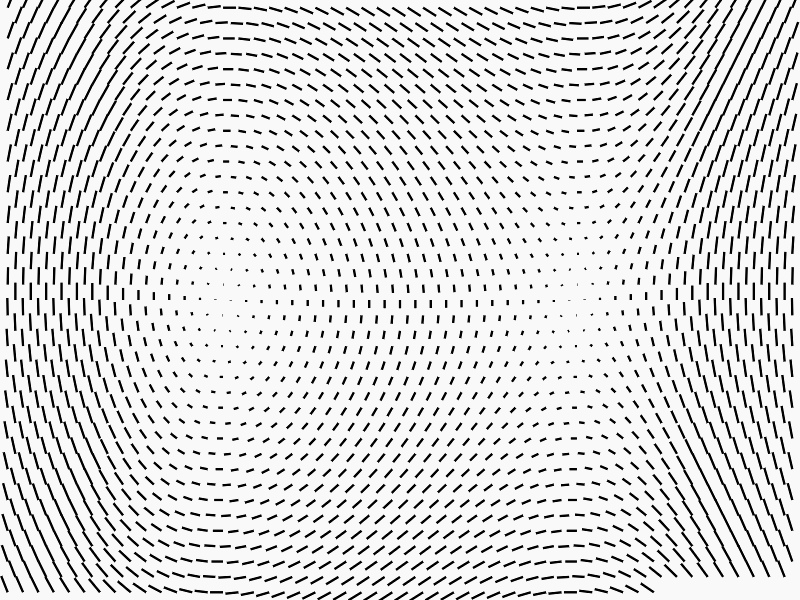}}
\caption{Tangent field.}
\end{subfigure}\hfill
\begin{subfigure}[b]{0.49\textwidth}
\fbox{\paperimage[width=\linewidth]{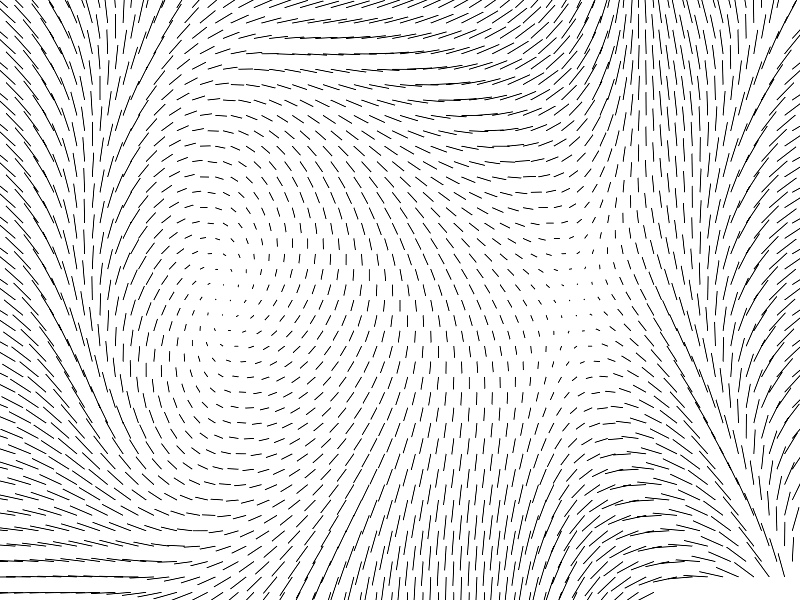}}
\caption{Combined field.}
\end{subfigure}
\caption{Construction of a vector field from the implicit function $f(x,y)=y^2-x^3+1.5x$. The four panels show (a) the zero contour (implicit curve), (b) the attracting normal field $-f\nabla f$, (c) the tangential field $(f_y,-f_x)$, and (d) a linear combination of the normal and tangential fields. In the sign convention of Equation~\eqref{eq:ode}, panels (b) and (c) represent the regimes $\alpha<0$, $\beta=0$ and $\alpha=0$, $\beta<0$, respectively. The vector lengths represent the local magnitudes of the corresponding fields.}
\label{fig:normal_tangent}
\end{figure}

\subsection{Designing Ordinary Differential Equations}
Building on the normal--tangent construction introduced in our earlier work, we define the autonomous vector field
\begin{equation}
 \dot{\mathbf{x}}=\mathbf{V}(\mathbf{x})
 =\alpha f\nabla f+\beta J\nabla f,
 \label{eq:ode}
\end{equation}
where $\alpha,\beta\in\mathbb{R}$ independently control normal and tangential motion, respectively. The factor $f$ reverses the normal component across a regular zero contour, and the tangential component is orthogonal to the gradient. Along a differentiable solution,
\[
 \frac{d}{dt}f(\mathbf{x}(t))
 =\alpha f(\mathbf{x}(t))\|\nabla f(\mathbf{x}(t))\|^2.
\]
Consequently, the squared residual satisfies
\begin{equation}
 \frac{d}{dt}\frac{f(\mathbf{x}(t))^2}{2}
 =\alpha f(\mathbf{x}(t))^2\|\nabla f(\mathbf{x}(t))\|^2.
 \label{eq:energy}
\end{equation}
For $\alpha<0$ the squared residual is nonincreasing, while for $\alpha>0$ it is nondecreasing. When $\alpha=0$, the implicit function is constant along every trajectory. In regular neighborhoods of the zero contour these properties provide a mechanism for controlling attraction, repulsion, and motion along the level curves. On the regular zero contour itself, the motion is tangential when $\beta\ne0$ and stationary when $\beta=0$. The energy identity alone does not imply global convergence for arbitrary implicit functions. Figure~\ref{fig:normal_tangent} illustrates the two components and their combination for a cubic implicit curve with a closed component and a separate open component.

\begin{figure}[htbp!]
\centering
\begin{subfigure}[b]{0.32\textwidth}
\fbox{\paperimage[width=\linewidth]{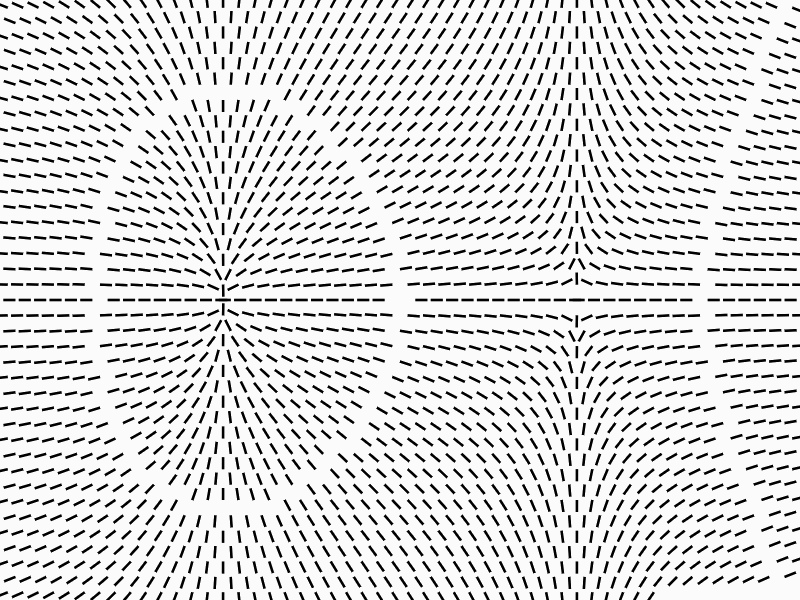}}
\caption{Curve-normal field.}
\end{subfigure}\hfill
\begin{subfigure}[b]{0.32\textwidth}
\fbox{\paperimage[width=\linewidth]{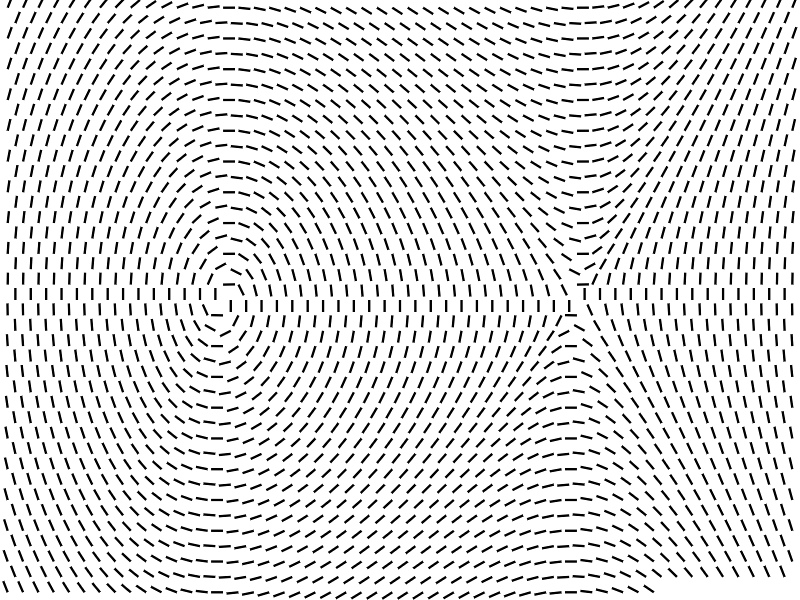}}
\caption{Tangent field.}
\end{subfigure}\hfill
\begin{subfigure}[b]{0.32\textwidth}
\fbox{\paperimage[width=\linewidth]{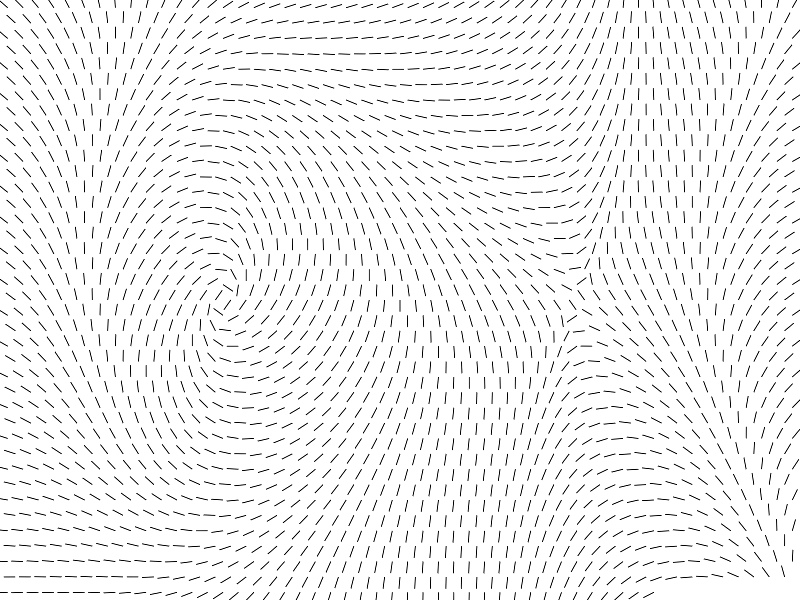}}
\caption{Combined field.}
\end{subfigure}
\caption{Normalized representations of the three vector fields shown in Figure~\ref{fig:normal_tangent}. 
Normalization removes magnitude information while preserving local vector directions, making the directional organization of the fields more apparent.}
\label{fig:normal_tangent1}
\end{figure}

\subsection{Attractors, Repellers, and Circulation}

The normal and tangential coefficients provide two independent design controls. The sign of $\alpha$ determines attraction to or repulsion from a regular zero contour, whereas the sign of $\beta$ determines the orientation of tangential motion. For a regular simple closed curve with $f<0$ inside and $f>0$ outside, positive $\beta$ gives counterclockwise circulation and negative $\beta$ gives clockwise circulation. Indeed, in a neighborhood where $\|\nabla f\|\ge m>0$, Equation~\eqref{eq:energy} implies that a nonzero residual $|f(\mathbf{x}(t))|$ decays at least exponentially for $\alpha<0$, and grows at least exponentially for $\alpha>0$, as long as the trajectory remains in that neighborhood. With a sufficiently smooth implicit function, a regular closed component of the zero contour is a periodic orbit for $\beta\ne0$; locally it is attracting when $\alpha<0$ and repelling when $\alpha>0$. When $\alpha=0$, trajectories remain on their initial level sets, and when $\beta=0$, every point on the zero contour is an equilibrium. If both coefficients vanish, the entire vector field is zero. These are the nine sign-defined regimes introduced in Section~1.1.

The construction also applies to implicit functions with multiple connected components and open curves. The orientation of tangential motion is defined locally by $J\nabla f$; clockwise and counterclockwise should therefore be understood with respect to the orientation and sign convention of each closed component rather than as a global description of an arbitrary implicit curve. Critical points of $f$, at which $\nabla f=0$, are equilibria for every choice of $\alpha$ and $\beta$. Such points, as well as nonregular portions of the zero contour, may introduce additional features into the flow.

\begin{figure}[htbp!]
\centering
\begin{subfigure}[b]{0.31\textwidth}
\centering
\paperimage[width=\linewidth]{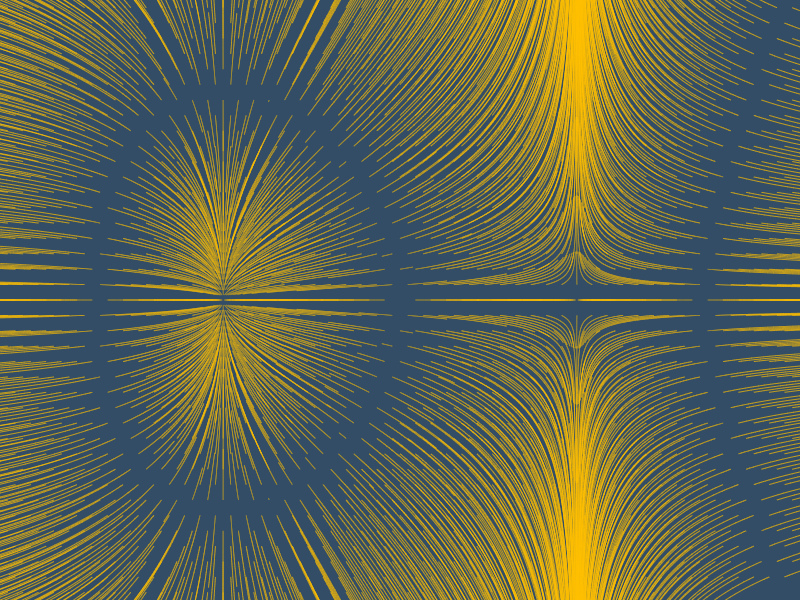}
\caption{Purely normal flow.}
\end{subfigure}\hfill
\begin{subfigure}[b]{0.31\textwidth}
\centering
\paperimage[width=\linewidth]{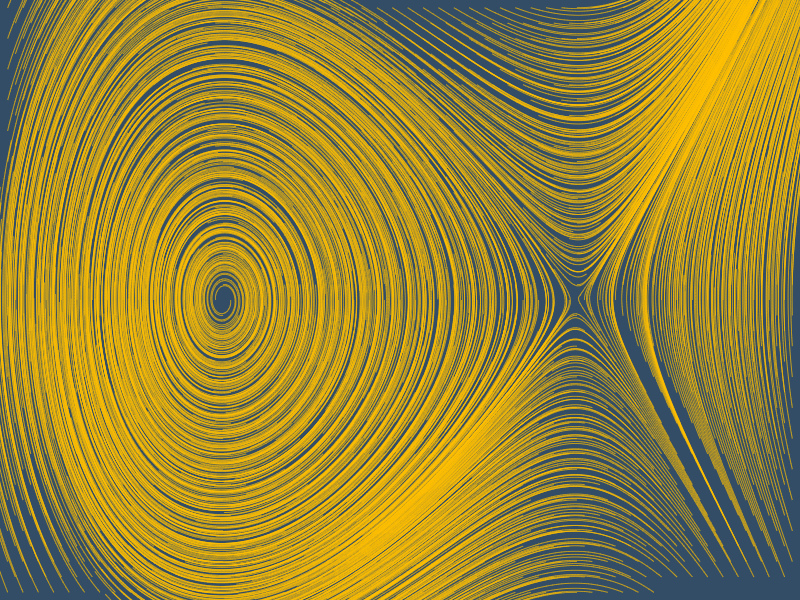}
\caption{Purely tangential flow.}
\end{subfigure}\hfill
\begin{subfigure}[b]{0.31\textwidth}
\centering
\paperimage[width=\linewidth]{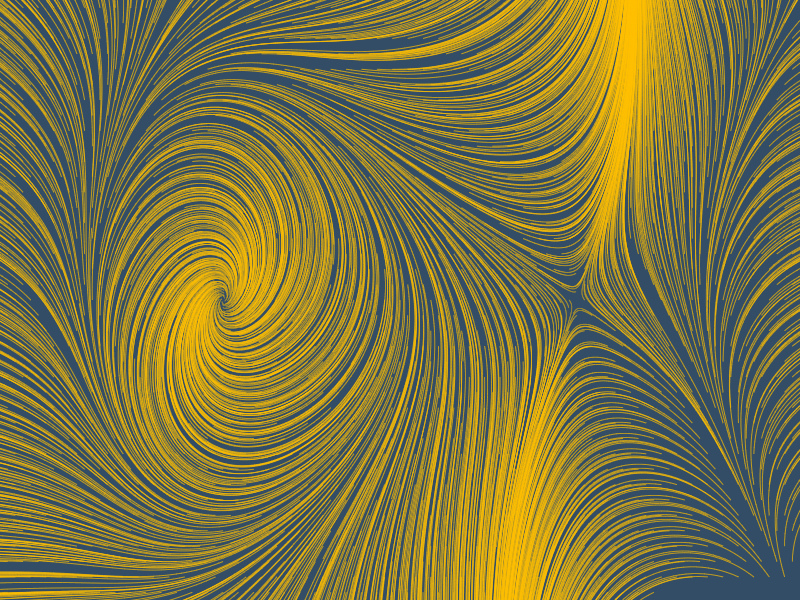}
\caption{Combined flow.}
\end{subfigure}
\caption{Trajectory-based representations of the vector  fields derived from $f(x,y)=y^2-x^3+1.5x$.  The images reveal the global geometric organization of the purely normal, purely tangential, and combined  flows through numerical integration of their 
corresponding ordinary differential equations.}
\label{fig:attractor_repeller}
\end{figure}

Figures~\ref{fig:normal_tangent}--\ref{fig:attractor_repeller} illustrate three complementary ways of representing the designed vector fields. The original vector fields in Figure~\ref{fig:normal_tangent} retain information about both local direction and magnitude. Figure~\ref{fig:normal_tangent1} shows normalized vectors, which emphasize local direction by eliminating differences in magnitude. Wherever $\mathbf{V}\ne\mathbf{0}$, the normalized field
\[
 \widehat{\mathbf{V}}=\frac{\mathbf{V}}{\|\mathbf{V}\|}
\]
has the same oriented trajectory geometry as the original field, but a different parametrization of motion. Normalization is undefined at stationary points, and the original speeds and finite-time endpoints cannot in general be recovered from the normalized field alone.

Figure~\ref{fig:attractor_repeller} shows the third representation: trajectories obtained by numerically integrating the corresponding differential equations. The geometric organization of the flow becomes more readily apparent through the accumulation of these extended paths. However, an unoriented trajectory representation does not necessarily distinguish attraction from repulsion or clockwise from counterclockwise motion: simultaneously reversing both coefficients reverses every trajectory's time orientation without changing its unoriented path. For finite integration times and discrete sampling, the rendered images may nevertheless differ. Animated particles, arrows, and appropriately oriented texture representations can supply the directional information missing from unoriented paths.

The geometry of a field can thus be designed independently of the choice of visualization method. Given the same underlying ODE, the designer can choose to represent it using vectors, trajectories, moving brush strokes, curved integral convolution, or flow-based image transformations. This separation motivates both the artistic applications and the use of designed fields as controlled test cases for vector field visualization methods.

An interesting feature of the combined normal and tangential fields is that spiral handedness and the direction of circulation are not necessarily equivalent. For an attracting circular contour, particles approach the curve from opposite normal
directions on its interior and exterior. Although the tangential direction remains unchanged, the resulting spirals exhibit opposite geometric handedness on the two sides of the contour. Consequently, the apparent handedness of an unoriented trajectory should not be confused
with the actual direction of particle motion.

\subsection{Designing More Complicated Implicit Curves}
An important advantage of Equation~\eqref{eq:ode} is that the complexity of the vector field can be introduced through the design of a single scalar function. Rather than constructing a complicated ordinary differential equation directly, we can first construct the curve (or collection of curves) around which we want particles to move. The geometry of the implicit model determines the spatial organization of the field, whereas the coefficients $\alpha$ and $\beta$ determine its attraction, repulsion, and tangential motion. Consequently, a considerable body of earlier research on implicit shape modeling can be used for designing vector fields. We briefly describe three complementary approaches, all of which are available as interactive, browser-based demonstrations.

\paragraph{Ray-polynomial constructions.}
Our earlier work on interactive implicit modeling introduced methods for constructing generalized star shapes and ray-quadrics \citep{Akleman1996StarSolids,Akleman1996RayQuadrics,Akleman1998RayQuadrics}. In two dimensions, let $\mathbf{x}=\mathbf{c}+r\mathbf{u}$, where $\mathbf{c}$ is a selected origin, $r=\|\mathbf{x}-\mathbf{c}\|$, and $\mathbf{u}$ is a unit direction. A ray-polynomial can be written in the form
\begin{equation}
 f(\mathbf{c}+r\mathbf{u})
 =\sum_{k=0}^{d}c_k(\mathbf{u})r^k,
 \qquad r>0.
 \label{eq:ray_polynomial}
\end{equation}
The coefficients are functions of direction, rather than necessarily constants. A ray-linear function can represent a star-shaped boundary with one positive radial root in each direction, while ray-quadrics permit two radial roots, making it possible, for example, to construct a region between nested boundaries. Direction-dependent distance functions provide additional geometric controls \citep{AklemanChen1999Distance}. Our ray-polynomial software \citep{AklemanRayPolynomialSoftware} demonstrates these constructions using editable generalized star shapes, radial representations derived from closed B-splines, and generalized distance functions. These controls can therefore be used to design geometrically meaningful zero contours without directly specifying the vectors of an ODE. Regularity of the resulting function, including its behavior at the chosen origin, must be considered when deriving the vector field.

\paragraph{Functional composition of implicit models.}
More general shapes can be constructed by applying functional operations to simple implicit models. For example, adopting a negative-inside sign convention, the familiar functional counterparts of union, intersection, and difference are $\min(f_1,f_2)$, $\max(f_1,f_2)$, and $\max(f_1,-f_2)$, respectively. Coincident or degenerate boundaries may require additional care when identifying the zero contour with the boundary of the corresponding set. Our earlier work on constant-time updateable operations introduced exact and approximate set operators for editing complex implicit shapes efficiently \citep{AklemanChen1999ConstantTime,AklemanChen1999Coupled}. The accompanying software \citep{AklemanConstantTimeSoftware} illustrates constructions based on convex and star polygons, unions and differences of components, general simple polygons, and sampled open and closed B-spline curves. Such constructions extend the geometric design of the vector field to disconnected components, regions with holes, and intricate silhouettes. In particular, a thin region derived from an open curve supplies boundary contours rather than an unmodified open attracting curve.

The appropriate order of construction is to combine scalar functions first and then derive the vector field from the resulting function. For a differentiable composition
\begin{equation}
 F(\mathbf{x})=\Phi(f_1(\mathbf{x}),\ldots,f_m(\mathbf{x})),
 \qquad
 \nabla F=\sum_{i=1}^{m}\frac{\partial\Phi}{\partial f_i}\nabla f_i,
 \label{eq:implicit_composition}
\end{equation}
we substitute $F$ and its gradient into Equation~\eqref{eq:ode}. This preserves the energy identity of Equation~\eqref{eq:energy} with $f$ replaced by $F$. In contrast, adding independently designed vector fields does not in general make the desired composite zero contour invariant. The choice of functional operator is important: exact Boolean constructions may introduce corners or nondifferentiable switching locations, whereas differentiable blending operators can provide smoother fields.

\paragraph{Continuous families of implicit curves.}
Our more recent H\"older--Minkowski transcendental operators \citep{YildizEtAl2027HolderMinkowski} provide a particularly useful mechanism for exploring families of implicit curves. Rather than selecting a discrete union or intersection operation, a designer can vary an exponent to obtain intermediate implicit functions. In the equal-weight case, the operator for $m$ signed implicit functions takes the form
\begin{equation}
 H_p(f_1,\ldots,f_m)=
 \begin{cases}
 \displaystyle\frac{1}{p}\log\left(
 \frac{1}{m}\sum_{i=1}^{m}\exp(pf_i)\right), & p\ne0,\\[4pt]
 \displaystyle\frac{1}{m}\sum_{i=1}^{m}f_i, & p=0.
 \end{cases}
 \label{eq:holder_minkowski_curve}
\end{equation}
For increasingly negative $p$ the function approaches the minimum, and for increasingly positive $p$ it approaches the maximum. With the interior convention above, these correspond to union and intersection. The more general construction incorporates log-weights and retains homogeneous quantities during hierarchical aggregation, allowing associative accumulation and an idempotent projected average. In particular, the equal-weight expression returns $f$ when all inputs are the same function $f$. The current software \citep{AklemanHolderMinkowskiSoftware} demonstrates this continuous design space with circles, polygonal constructions, and spline-derived shapes.

For differentiable input functions, the equal-weight operator with finite $p$ also has a simple gradient:
\begin{equation}
 \nabla H_p=
 \sum_{i=1}^{m}
 \frac{\exp(pf_i)}{\sum_{j=1}^{m}\exp(pf_j)}\nabla f_i.
 \label{eq:holder_minkowski_gradient}
\end{equation}
It can thus be used directly in our ODE formulation. Varying $p$ or the log-weights changes the implicit geometry and thereby changes the associated vector field, independently of changes to $\alpha$ and $\beta$. Topological changes, including mergers or disappearance of zero contours, can occur during this process; smoothness of the function does not guarantee regularity of every zero contour.

\paragraph{Implicit geometry versus vector field behavior.}
Two implicit functions representing the same zero contour do not necessarily produce the same vector field. For instance, replacing $f$ by $g=cf$, with $c>0$, leaves the zero contour unchanged but scales the normal term $\alpha f\nabla f$ by $c^2$ and the tangent term $\beta J\nabla f$ by $c$. Thus even the relative strength of normal and tangential motion can depend on the functional representation of a fixed curve. Furthermore, any point at which the gradient vanishes is an equilibrium of Equation~\eqref{eq:ode}. These observations distinguish the design of an implicit function from the design of its zero set alone. They also motivate considering different implicit representations of the same shape when developing vector-field examples. A collection of our previous implicit-modeling publications is available online \citep{AklemanImplicitModelingArchive}.


\subsection{Flows and Image-Space Transformations}
\label{sec:flow_transformations}

A further application of geometrically designed ordinary differential equations is the transformation of two-dimensional space. A transformation can be interpreted as a vector field describing the displacement of every point, and, conversely, integrating a vector field over a specified time produces a spatial transformation. This relationship permits us to use the same implicit geometry that guides particle trajectories to control the deformation of an image.

\paragraph{Image transformations as displacement fields.}
Let $\Omega_s,\Omega_d\subseteq\mathbb{R}^2$ be the source and destination image domains, expressed in a common coordinate system. In image transformation, rather than transporting each source pixel forward to its new position, it is often preferable to visit each destination pixel and determine the source position from which its color should be sampled. This approach, commonly known as inverse or backward mapping, is well established in digital image warping \citep{Wolberg1990,BeierNeely1992}. For example, the feature-based image metamorphosis technique of \citet{BeierNeely1992}, used for the facial transformations in Michael Jackson's \emph{Black or White} video, determines source sampling positions using corresponding line segments in the two images.

Let $I:\Omega_s\rightarrow\mathbb{R}^k$ be a source image with $k$ color channels, and let $M:\Omega_d\rightarrow\Omega_s$ be a map specifying a source position for each destination position. The transformed image $I_M$ is given by
\begin{equation}
 I_M(\mathbf{x})=I(M(\mathbf{x})).
 \label{eq:backward_image_mapping}
\end{equation}
The advantage of this formulation is that an explicit forward transformation is not necessary. Any well-defined map from destination positions to source sampling positions can be used in Equation~\eqref{eq:backward_image_mapping}, even if that map is not the mathematical inverse of a bijective forward transformation. Since every destination pixel is evaluated, holes caused by forward scattering of discrete pixels are avoided. Sampling between source pixels requires interpolation, and sampling outside the available source domain requires a boundary convention.

The difference between the mapped and original positions gives a two-dimensional displacement vector field:
\begin{equation}
 \mathbf{d}_M(\mathbf{x})=M(\mathbf{x})-\mathbf{x},
 \qquad
 M(\mathbf{x})=\mathbf{x}+\mathbf{d}_M(\mathbf{x}).
 \label{eq:displacement_map}
\end{equation}
Thus, designing an image-space mapping is equivalent to designing a displacement field, provided that the resulting sampling positions are defined. In our earlier work on caricature, we constructed such spatial displacements by combining local transformations derived from corresponding simplices \citep{AklemanPalmerLogan2000}. More recently, we explored image deformations based on conformal maps in the complex plane and conformal interpolation of locally specified rotations, scalings, and translations \citep{AklemanAkgun2021,AklemanAkgun2023}. Although caricature motivated several of these investigations, their underlying methods are not restricted to faces. They provide transformations of points throughout a two-dimensional space.

\paragraph{Ordinary differential equations as generators of transformations.}
A displacement field should be distinguished from the instantaneous velocity field of an ordinary differential equation. Let $\mathbf{V}:\Omega\rightarrow\mathbb{R}^2$ be an autonomous velocity field, and denote by $\Phi_t(\mathbf{x})$ the position at time $t$ of a particle initially at $\mathbf{x}$:
\begin{equation}
 \frac{d}{dt}\Phi_t(\mathbf{x})=
 \mathbf{V}(\Phi_t(\mathbf{x})),\qquad
 \Phi_0(\mathbf{x})=\mathbf{x}.
 \label{eq:flow_map}
\end{equation}
For any time $T$ for which the solutions exist uniquely, this equation defines the map $\Phi_T$ on the corresponding set of initial positions. The associated finite displacement field is
\begin{equation}
 \mathbf{d}_T(\mathbf{x})
 =\Phi_T(\mathbf{x})-\mathbf{x}
 =\int_0^T\mathbf{V}(\Phi_t(\mathbf{x}))\,dt.
 \label{eq:flow_displacement}
\end{equation}
In particular, $\mathbf{d}_T(\mathbf{x})/T$ approaches $\mathbf{V}(\mathbf{x})$ as $T$ approaches zero. For finite times, however, the displacement generally differs from $T\mathbf{V}(\mathbf{x})$, since the velocity is evaluated along a moving trajectory. Integration therefore produces a continuous family of transformations rather than a single prescribed displacement map.

The construction of transformations through ODE flows is well established in dynamical systems and in diffeomorphic image registration \citep{BegEtAl2005}. For a locally Lipschitz autonomous vector field, uniqueness of trajectories yields
\begin{equation}
 \Phi_T^{-1}=\Phi_{-T}
 \label{eq:inverse_flow_map}
\end{equation}
on the domains where the corresponding forward and backward solutions exist. If $\mathbf{V}$ is continuously differentiable, the flow maps are diffeomorphisms between these domains. This does not mean that every arbitrary displacement field is the finite-time flow of an autonomous ODE.

To display the forward deformation of an image induced by $\mathbf{V}$, we therefore trace trajectories backward from destination pixels for a duration $T$:
\begin{equation}
 I_T(\mathbf{x})=I_0(\Phi_{-T}(\mathbf{x})).
 \label{eq:backward_color_transport}
\end{equation}
Equivalently, we can integrate $-\mathbf{V}$ forward for duration $T$ from each destination position. Alternatively, $\Phi_T$ itself can be selected directly as the source sampling map, in which case the apparent forward motion of image features corresponds to the reverse flow. In an autonomous system, changing both coefficients in Equation~\eqref{eq:ode} to their opposites reverses the velocity field, and hence exchanges the roles of the forward and backward maps.

Equation~\eqref{eq:backward_color_transport} is closely related to the backward characteristic tracing used in image advection and fluid simulation \citep{Stam1999,VanWijk2002}. Here, however, our objective is to design $\mathbf{V}$ geometrically rather than to reproduce the motion of a physical fluid. Substituting the implicit-curve-based field of Equation~\eqref{eq:ode} into Equation~\eqref{eq:flow_map} yields a family of transformations in which the geometry of the curve, the normal tendency, the tangential orientation, and the integration duration are explicit controls. For example, attractions and repulsions can produce compression and expansion near prescribed curves, while tangential motion rearranges image information along level curves. Under the regularity and existence conditions above, distinct points do not merge at finite flow times, even when their trajectories converge toward an attracting curve asymptotically. In discretized images, strong compression can nonetheless lead to undersampling and loss of visible detail. Unlike curved integral convolution, which combines samples along a trajectory, this transformation samples at the trajectory's endpoint.

\paragraph{A broader interpretation of image-space mapping.}
The idea of using spatially varying sampling maps for artistic depiction is also related to our painting-camera technique \citep{MeadowsAkleman2000,AklemanEtAl2023CameraPainting}. In those works, spatially varying camera parameters determine which parts of a scene contribute to individual output pixels. A particularly direct connection to two-dimensional image transformations arises in our more recent work on representing apparent three-dimensional shapes using two-dimensional non-conservative vector fields \citep{AklemanWangGonen2023Mock3D}, and using shape maps to create stylized reflections and refractions through image compositing \citep{AklemanWangGonen2024Compositing}. From an image-space perspective, these effects can be viewed as determining where to sample background or foreground image information at each output location, with the map depending on the represented shape and the desired optical effect. The camera and shape-map constructions need not themselves be ODE flows or even invertible maps.

The present framework brings this interpretation together with the geometric design of differential equations: rather than designing a spatial displacement directly, we design a velocity field whose trajectories determine sampling positions. This gives the designer new ways to organize image transformations around intentionally prescribed implicit geometry, using the same field that can otherwise generate paintings, animations, or controlled vector-field visualization examples.

\section{Algorithmic Formulation and Interactive Software}\label{sec:implementation}

The 2D Implicit Painting software suite is available through the project page \citep{AklemanImplicitPaintingSuite}. The four browser-based applications share the implicit-curve-based construction in Equation~\eqref{eq:ode}, but use the resulting vector fields in different ways. In addition to the geometry and qualitative behavior of the flow, the methods provide independent controls over the sampling of space, the selection of colors, and the manner in which color information is combined or transported.

\subsection{Interactive Design of Vector Fields}\label{sec:interactive_field_design}

Each application allows the user to select a predefined implicit function or enter a mathematical expression for $f(x,y)$. Examples include circular, polygonal, parabolic, figure-eight, and composite curves. The predefined four-circle model uses a smooth approximation of a minimum operation, illustrating the use of functional composition described in Section~\ref{sec:theory}. A polygon is represented by the maximum of affine functions associated with its edges. More general expressions can be entered using a restricted mathematical language containing arithmetic operators, powers, and selected elementary functions.

The normal and tangential directions can be computed using the gradient and a vector product (cross product), respectively. To define the tangential orientation unambiguously, we embed the plane in a right-handed three-dimensional coordinate system, with $\mathbf{k}=(0,0,1)$ perpendicular to the plane. Identifying the gradient with $(f_x,f_y,0)$, we obtain
\[
 \mathbf{k}\times\nabla f=(-f_y,f_x,0).
\]
Dropping the zero third component gives precisely the planar vector $J\nabla f$ defined in Section~\ref{sec:theory}. The order of the cross product is important: placing $\mathbf{k}$ first gives a counterclockwise rotation of the gradient by $90^\circ$, whereas reversing the order gives a clockwise rotation.

With this convention, the vector field used for integration can be expressed as
\begin{equation}
 \mathbf{V}(\mathbf{x})
 =\alpha f(\mathbf{x})\nabla f(\mathbf{x})
 +\beta\bigl(\mathbf{k}\times\nabla f(\mathbf{x})\bigr),
 \label{eq:implemented_field}
\end{equation}
where the cross product is interpreted in the plane as described above. The sign of $\alpha$ controls attraction or repulsion, while the sign of $\beta$ selects the tangential orientation. In particular, changing the sign of $\alpha$ does not change the tangential component. For a regular closed contour with an outward-oriented gradient ($f<0$ inside and $f>0$ outside), $\beta>0$ gives counterclockwise circulation and $\beta<0$ gives clockwise circulation for the forward field. Changing the sign of the implicit function itself is a different operation: replacing $f$ by $-f$ preserves the normal term $f\nabla f$ but reverses the tangential component.

The software provides separate magnitude and direction controls for each component. Let $A,B\geq0$ be the selected magnitudes and let $s_n,s_t\in\{-1,1\}$ be the numerical values of the internal direction flags. The existing implementation evaluates the normal component using $-f\nabla f$ and the tangent component using $(f_y,-f_x)$, which is the planar form of $\nabla f\times\mathbf{k}$. Thus Equation~\eqref{eq:implemented_field} describes the local vector evaluated by the implementations when
\[
 \alpha=-s_n A,\qquad \beta=-s_t B.
\]
This conversion allows us to report all coefficients using a common mathematical convention without changing the underlying integration algorithms. For an interface that uses signed coefficients directly, the mathematical convention is simply negative $\alpha$ for attraction, positive $\alpha$ for repulsion, positive $\beta$ for the counterclockwise rotation of the gradient, and negative $\beta$ for its reversal. Either component can be eliminated by setting its magnitude to zero. Together, these controls provide access to all nine sign-defined regimes without changing the implicit function.

For the CPU moving-brush and trajectory methods, unedited presets have analytical or piecewise gradient evaluations, while editable functions use central differences. The GPU methods translate the mathematical expression into a fragment shader and evaluate both the function and its numerical gradient at the positions required by the integration. In particular, for a finite difference interval $\varepsilon$,
\begin{equation}
 f_x(x,y)\simeq\frac{f(x+\varepsilon,y)-f(x-\varepsilon,y)}{2\varepsilon},
 \qquad
 f_y(x,y)\simeq\frac{f(x,y+\varepsilon)-f(x,y-\varepsilon)}{2\varepsilon}.
 \label{eq:finite_difference_gradient}
\end{equation}
The implementations use small fixed intervals in mathematical coordinates. The image is mapped to a bounded region of the plane, with its horizontal coordinate ranging from $-1.6$ to $1.6$ and a vertical mapping determined by the application. In the GPU convolution and transport applications, the mathematical vertical extent is chosen according to the aspect ratio of the image.


\subsection{Numerical Integration and Sampling}\label{sec:numerical_integration}

The numerical methods use discrete updates of a particle position. Two useful ways of controlling these updates are to preserve the vector magnitudes or to take a prescribed spatial step along the local vector direction.

\subsubsection{Relative and Absolute Step Lengths}

In relative integration, the elementary forward Euler update in mathematical coordinates is
\begin{equation}
 \mathbf{x}_{i+1}=\mathbf{x}_i+h\mathbf{V}(\mathbf{x}_i).
 \label{eq:relative_euler}
\end{equation}
The magnitude of the displacement depends on the magnitude of the vector. In contrast, an absolute spatial step of length $\ell$ can be obtained, away from stationary points, by normalizing the vector:
\begin{equation}
 \mathbf{x}_{i+1}=\mathbf{x}_i+
 \ell\frac{\mathbf{V}(\mathbf{x}_i)}
 {\|\mathbf{V}(\mathbf{x}_i)\|}.
 \label{eq:absolute_euler}
\end{equation}
Backward updates are obtained by subtracting the displacement instead. Both methods recompute the vector at the current position rather than following a fixed direction. The first approximates integration with respect to ODE time; the second approximates integration with respect to arc length when normalization is performed in the metric of the mathematical domain. Absolute stepping is useful when the visual objective is to reveal trajectory geometry without emphasizing variations in speed. In either case the step size must be sufficiently small to approximate a curved trajectory. Multiplying both $\alpha$ and $\beta$ by the same positive constant rescales ODE time without changing the exact oriented trajectory geometry. In relative stepping this can change the length of the path traced over a specified number of steps. In absolute stepping the common positive scale cancels upon normalization, away from stationary points and numerical thresholds. Changing the relative magnitudes of the two coefficients, in contrast, generally changes the geometry of the trajectories.

The moving-brush programs use explicit Euler updates, with a limit on displacement for large vector magnitudes. The general vector field visualization tool also supports fixed pixel-length steps. The dedicated photograph-painting application uses the relative update with a base time step of $0.004$. The GPU convolution and transport programs expose integration distance, relative vector scaling, and the number of steps. In these programs the total integration parameter is divided among the requested steps, so the sampling resolution can be increased without intentionally increasing the total parameter.

The normalization in pixel coordinates must be distinguished from normalization in mathematical coordinates. In particular, the current backward transport shader evaluates the field in mathematical coordinates but applies its displacement in normalized texture coordinates. For nonsquare images this introduces aspect-ratio-dependent scaling of the displacements in mathematical coordinates. Consequently, comparisons of path geometry between applications require matching the implicit function and effective integration conventions and accounting for the coordinate conversion (or using a square image domain).

\subsubsection{Spatial Distribution of Starting Points}

For trajectories, the visualization application can generate random starting points or regular and staggered point grids. When the equation parameters are changed in the static trajectory mode, it retains the previously sampled starting positions and color assignments. This allows a controlled comparison of different fields using the same set of trajectories.

Continuous painting uses a different strategy to obtain spatial coverage without storing a random permutation of all pixels. Let $P=WH$ be the number of pixels in a $W\times H$ image. Select a random offset $k_0$ and a stride $d$ that is relatively prime to $P$. The successive pixel indices are then
\begin{equation}
 k_j=(k_0+jd)\bmod P,\qquad j=0,\ldots,P-1.
 \label{eq:pixel_permutation}
\end{equation}
Since $\gcd(d,P)=1$, all indices in this sequence are distinct. Thus every pixel center is visited once in each traversal, with only a constant amount of additional storage. A new offset and stride are selected for the next traversal. This is a randomized cyclic traversal rather than a uniformly sampled permutation of all possible pixel orders.

For photograph painting, some brush origins are also placed outside the photograph in a narrow exterior margin (with a probability of $0.25$ when a photograph is loaded). The initial color for such a brush is obtained from the nearest source-image boundary pixel. Only the visible portions of the brush trajectory are rendered. This helps avoid restricting all contributions near the image boundary to brush strokes originating inside the image.

\subsubsection{Stationary Points and Boundaries}

The normalized direction is undefined when $\mathbf{V}=\mathbf{0}$. Static trajectory plotting and backward transport terminate their integration at sufficiently small vectors in their absolute-step and transport implementations, respectively. The absolute-step animated brush mode of the visualization program instead selects a random direction at a zero or invalid vector as a rendering fallback. This fallback should not be interpreted as part of the original ODE. Moving brushes leaving a permitted computational region or reaching their prescribed lifetime are reseeded. The convolution method has a separate local filtering rule near stationary pixels, described below.


\subsection{Random Color Generation and Controlled Randomness}\label{sec:color_randomization}

The design of a vector field determines the geometric organization of a rendered image, but does not specify its colors. Random color assignment is therefore an independent design problem. The objective is not simply to generate arbitrary colors: the randomization should allow control of color diversity, the relationship of the colors to a source photograph, and the spatial scale of the initial random pattern.

\subsubsection{Discrete Circular Color Palettes}

A simple and useful construction is to distribute $m$ candidate colors uniformly in angle around a hue circle. Let
\begin{equation}
 \theta_j=\theta_0+\frac{2\pi j}{m},
 \qquad j=0,\ldots,m-1,
 \label{eq:discrete_palette}
\end{equation}
where $\theta_0$ controls the phase of the palette. A color index $j$ is selected randomly from these $m$ possibilities.

In an HSV representation, each angle specifies a hue with selected saturation and value. Converting the resulting palette to RGB gives a discrete set of display colors that can be assigned to brushes or pixels. Varying the number of colors and the phase can produce very different palettes even when the underlying vector field is unchanged. The general trajectory visualization application also provides controls over palette saturation and brightness; the HSV/RGB palette in the dedicated photograph-painting application uses full saturation and value.

The corresponding construction in CIELAB distributes chromatic vectors around a circle in the $a^*b^*$ plane. Given a lightness $L^*$ and chroma radius $C$, the candidate colors are
\begin{equation}
 \mathbf{c}_j=(L^*,C\cos\theta_j,C\sin\theta_j).
 \label{eq:lab_palette}
\end{equation}
For $m\geq2$, the mean of the chromatic vectors with equal weights is zero. In the ideal Lab representation, this permits a large chromatic variation about the same lightness without introducing a preferred chromatic direction. The corresponding display colors need not have this exact cancellation property because of conversion to RGB, gamut clipping, and subsequent image compositing.

\subsubsection{Controlled Randomization of Source Colors}

Let $\mathbf{c}_s$ be the color sampled from a photograph and $\mathbf{c}_r$ a randomly selected palette color. A direct interpolation of RGB components is
\begin{equation}
 \mathbf{c}_t=(1-t)\mathbf{c}_r+t\mathbf{c}_s,
 \qquad 0\leq t\leq1.
 \label{eq:rgb_color_mix}
\end{equation}
At $t=0$, the palette determines the color; at $t=1$, the original source color is used. This is an interpolation in display RGB coordinates, not necessarily in linear-light RGB or perceptually uniform coordinates.

An alternative, used by the photograph mode of the general vector field visualization application, interpolates hue along the shorter arc of the HSV hue circle while retaining the saturation and value of the source pixel. This can modify the chromatic appearance of a source image while retaining its local saturation and value structure.

In the Lab brush method of the dedicated photograph-painting application, we write the source color as $(L_s^*,a_s^*,b_s^*)$ and set $C_s=\sqrt{(a_s^*)^2+(b_s^*)^2}$. The randomly selected chromatic vector has the same initial chroma as the source, but a different direction. The brush color is
\begin{equation}
 \mathbf{c}_t=
 \left(
 L_s^*,\,
 (1-t)C_s\cos\theta_j+t a_s^*,\,
 (1-t)C_s\sin\theta_j+t b_s^*
 \right).
 \label{eq:lab_color_mix}
\end{equation}
Thus lightness remains constant in Lab before conversion to display RGB. At intermediate values of $t$, the chroma may decrease because of vector interpolation. The CIELAB and RGB constructions are therefore distinct methods of controlling the influence of randomized colors and of the source image. A single color mixing parameter does not imply that the two methods produce identical visual changes.

\subsubsection{Spatial Randomness and Noise Grain Size}

Random colors can be assigned either to individual brush strokes or to the spatial samples of an image. The latter is important for integral convolution. A discrete palette is used to construct a random image $R(\mathbf{x})$, which can then be combined with an original image $I(\mathbf{x})$ to form the convolution source
\begin{equation}
 S_t(\mathbf{x})=(1-t)R(\mathbf{x})+tI(\mathbf{x}).
 \label{eq:noise_image_mix}
\end{equation}
The randomization is applied before convolution. When $I$ is fixed and the random palette distribution has nonzero variance, the covariance of the random contribution to $S_t$ is proportional to $(1-t)^2$. Thus $t$ provides a direct means of reducing the magnitude of the random perturbation. The palette itself determines the directions and range of the perturbations in color space.

Independent of the mixing parameter, the noise-grain control changes the spatial scale of random color assignment. At integer grain levels $g=0,1,2,3,4$, colors are assigned to square cells of side length $2^g$ pixels. A fractional value selects between the two adjacent cell sizes using a spatial hash, rather than interpolating colors between them. For a fixed noise seed and palette this produces a repeatable noise texture. The shader generates this texture in a separate pass and caches it so that the geometry of the underlying flow can be changed without changing the noise realization.

In the current CIC implementation, the RGB and HSV noise options generate the same discrete saturated HSV palette converted to RGB. The alternative Lab noise palette is independent of the source photograph and uses fixed lightness and chroma ($L^*=65$ and $C=45$) before conversion to RGB. These noise constructions should not be confused with the source-dependent brush-color interpolation of Equation~\eqref{eq:lab_color_mix}.


\subsection{Trajectory-Based Illustration and Painting}\label{sec:trajectory_painting}

Trajectories provide a common geometric foundation for both vector field visualization and painting. Depending on the application, they can be displayed directly or interpreted as paths of moving brushes that carry and deposit colors.

\subsubsection{Static Trajectories and Animated Particles}

The simplest application of a designed vector field is to compute and display its integral curves from selected starting points. The visualization software supports finite static trajectories with random or regular starting positions as well as animated particles. Static trajectories provide geometric information about the paths of the flow. Animation additionally makes the direction of motion visible and can reveal whether the particles move toward or away from the prescribed implicit curve.

In static comparisons, the same starting positions and palette assignments are retained when the field parameters are changed. Accordingly, observed changes in the rendered paths can be attributed to changes in the field and integration parameters, rather than to an independent random resampling of the starting positions.

\subsubsection{Abstract Painting with Moving Brushes}

A moving brush can be regarded as a particle whose trajectory is rendered incrementally. Each brush has a color, stroke width, opacity, and finite lifetime measured in integration steps. After its lifetime expires or it leaves the allowed computational region, it is assigned a new starting position. Many brushes can evolve simultaneously, with the drawing work distributed across animation frames.

Repeated drawing of semi-transparent strokes gradually creates an image. Because colors are assigned to brush strokes rather than separately to every trajectory sample, relatively coherent colored curves can emerge from a randomized palette. The cumulative result also depends on drawing order, stroke density, and the time at which the artist stops the process. These are artistic controls in addition to the underlying differential equation.

\subsubsection{Photograph-Based Painting}

In photograph painting, the source photograph is retained as an immutable image. At the beginning of each stroke, a color is obtained from the photograph at the brush origin and combined with a random palette color using the selected color construction. The resulting color is retained for the lifetime of the stroke. Subsequent samples along the trajectory are used to determine the brush geometry, not to replace its color. This enables a brush to carry color across different regions of the source image.

The photograph can also be used as the initial canvas on which the brush strokes are layered. A uniform blue source and canvas are available when no photograph is loaded. The RGB and Lab modes of the dedicated program share the same numerical integration and drawing process but differ in how the initial brush colors are obtained. Consequently, their differences can be investigated independently of the geometry of the flow.

\subsection{Curved Integral Convolution}\label{sec:curved_integral_convolution}

A complementary way to use a field is to filter an image along its trajectories. The approach is related to conventional line integral convolution (LIC) \citep{CabralLeedom1993,StallingHege1995}. We use the term \emph{curved integral convolution} (CIC) in the software to emphasize the use of designed curved paths and to distinguish the operation from straight-line directional filtering. Standard LIC itself integrates along streamlines; the use of curved integration paths is not in itself a new property of LIC.

\subsubsection{Straight-Line versus Curved Sampling}

For a uniform vector field, integration produces straight trajectories and filtering along these trajectories becomes a directional blur. For nonuniform fields, however, using only the direction at the center of a filter can lead to substantially different results from tracing the actual trajectories.

\begin{figure}[htbp!]
\centering
\begin{subfigure}[b]{0.49\textwidth}
\centering
\paperimage[width=\linewidth]{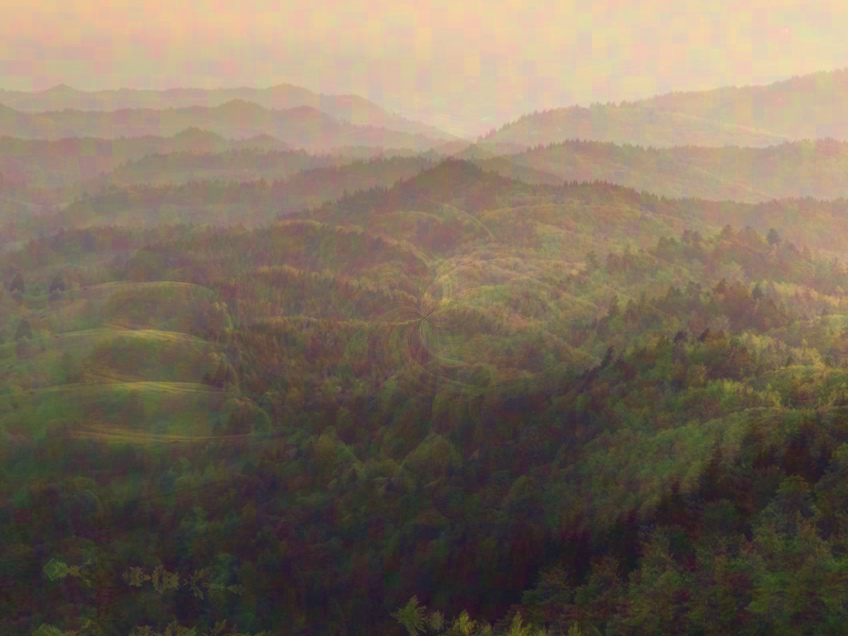}
\caption {Straight-line directional filtering.}
\end{subfigure}\hfill
\begin{subfigure}[b]{0.49\textwidth}
\centering
\paperimage[width=\linewidth]{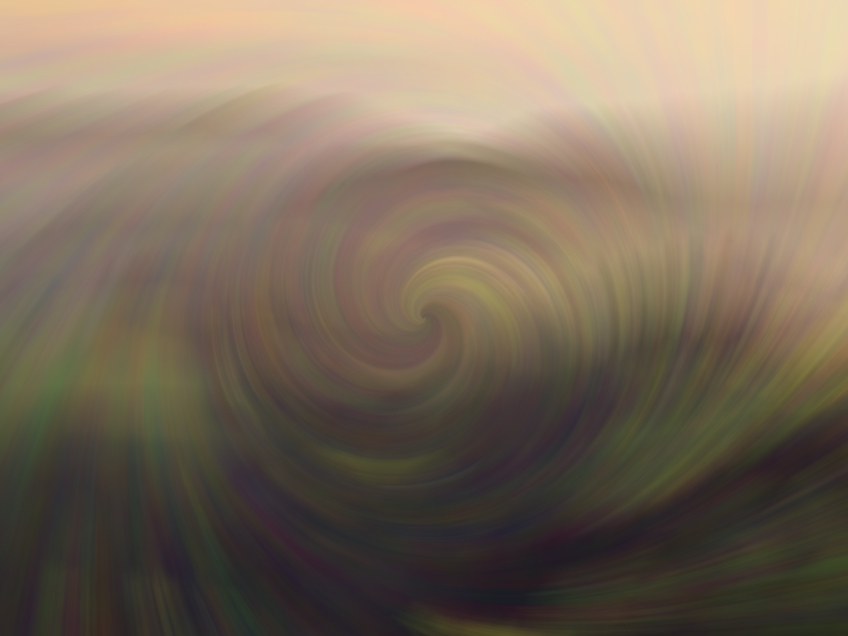}
\caption{Curved Integral Convolution.}
\end{subfigure}
\caption{Comparison of straight-line directional filtering and curved integral convolution using the same source 
photograph and vector field. Straight-line sampling uses the local vector direction at each output pixel, whereas 
curved sampling follows the trajectories of the underlying ordinary differential equation. The latter reveals the spiral organization of the designed flow, which is largely lost in the straight-line approximation.}
\label{fig:cic_sampling_geometry}
\end{figure}

For instance, in a field with circular level curves and purely tangential motion, the appropriate integration path follows the circle. A straight line tangent to the circle at the output pixel is only a local approximation. The two sampling paths increasingly differ as the filter length increases. If the objective is to visualize the geometry of the vector field or produce curved painterly structures, recalculating the direction at each integration step is essential. This distinction applies to the total vector field, including both normal and tangential components, and not just to fields that are everywhere tangent to their implicit level sets. Figure~\ref{fig:cic_sampling_geometry} illustrates the difference for a designed flow with spiral trajectories: evaluating the direction at successive sample locations reveals the spiral structure, which is largely lost when sampling along straight local directions.

\subsubsection{Bidirectional Sampling and Averaging}

For a given output pixel $\mathbf{x}_0$, we generate two sequences of sample positions by integrating the vector field in the forward and backward directions. A total of $2N+1$ color samples are obtained by taking $N$ steps in each direction and including the center sample. The spatial support of the filter is determined by the integration duration or the prescribed distance, while the number of steps determines its sampling resolution.

For equal weights and RGB component averaging, the discrete filter can be written as
\begin{equation}
 I_{\mathrm{CIC}}(\mathbf{x}_0)
 =\frac{1}{2N+1}\sum_{i=-N}^{N} S_t(\mathbf{x}_i).
 \label{eq:discrete_cic}
\end{equation}
This is a discrete box-weighted approximation of integration along a trajectory; in absolute-distance mode the samples approximate uniform spacing along the curve. In relative mode, the spatial spacing depends on the magnitude of the vector. The two modes can therefore produce different convolution results even for the same underlying streamline geometry. For a fixed convolution source and symmetric bidirectional sampling, simultaneously reversing $\alpha$ and $\beta$ exchanges the two sampling directions. The ideal symmetric average is consequently insensitive to this reversal, even though the directed flow changes. This property illustrates why static symmetric flow convolution cannot by itself establish the distinction between mutually time-reversed regimes.

When a sampling position leaves the source image, its texture coordinates are reflected repeatedly at the image boundaries. The reflection is applied to the color sampling positions, not to the vector field or the integration path. At approximately stationary pixels, where both forward and backward positions remain within half a pixel of the center, the implementation uses small, symmetrically distributed offsets around the center to prevent a single unfiltered noise grain from dominating the result. This isotropic fallback is an image-processing choice, not the trajectory geometry of the stationary point.

\subsubsection{From Noise-Based Visualization to Painterly Images}

Equation~\eqref{eq:noise_image_mix} provides a continuous connection between conventional noise-based flow visualization and the filtering of a source photograph. With the mixing parameter $t$ near zero and a sufficiently varied random palette, the structures in the output arise predominantly from the anisotropic filtering of spatial noise. Nearby pixels with similar trajectories share color samples and therefore tend to produce correlated, elongated patterns. These patterns can reveal the geometry of the designed field.

At intermediate values of $t$, the convolution combines color information from the source photograph with the random texture. The underlying image can become increasingly recognizable, while flow-aligned color variations can create a painterly appearance. The relative contributions of these two effects are controlled independently of the implicit curve and the ODE parameters. The software intentionally bypasses convolution at the $100\%$ original-image setting ($t=1$), allowing the original photograph to be recovered exactly at this endpoint.

The amount of randomness, its spatial scale, and the convergence of the averaging operation are all important. A palette containing only one color provides no spatial variation on a uniform background, whereas a sufficiently diverse palette can reveal the field. On the other hand, averaging too many independent, fine-grained samples can reduce contrast. Thus the palette, grain size, and integration extent provide related but distinct controls.

\subsubsection{Circular Averaging of Color}

In addition to the geometry of the sampling path, the definition of a color average is important. The software provides arithmetic RGB averaging, arithmetic CIELAB averaging, and a hue-based circular averaging method in CIELAB. The latter should be distinguished from curved spatial integration: the circular operation here is in the chromatic plane, rather than in the image domain \citep{akleman2023circular}.

Let the $j$th sample, converted to Lab, be $(L_j^*,a_j^*,b_j^*)$. Define $C_j=\sqrt{(a_j^*)^2+(b_j^*)^2}$ and denote its hue angle by $\theta_j=\operatorname{atan2}(b_j^*,a_j^*)$ for nonneutral samples. Let $K=2N+1$ and let $\theta_c$ denote the hue of the center sample. The mean lightness and mean chroma are
\begin{equation}
 \overline L=\frac{1}{K}\sum_j L_j^*,
 \qquad
 \overline C=\frac{1}{K}\sum_j C_j.
 \label{eq:cic_mean_lab}
\end{equation}
A chroma-weighted circular sum of relative hue directions is then formed:
\begin{equation}
 \mathbf{q}=\sum_j C_j
 \begin{pmatrix}
 \cos(\theta_j-\theta_c)\\
 \sin(\theta_j-\theta_c)
 \end{pmatrix}.
 \label{eq:cic_circular_sum}
\end{equation}
Near-neutral samples do not vote on the hue direction in the implementation. When the chromatic sum is nonzero, its angle yields the new hue relative to the center, and its normalized magnitude measures the agreement of the hue directions:
\begin{equation}
 \theta_{\mathrm{out}}=\theta_c+\operatorname{atan2}(q_y,q_x),
 \qquad
 \rho=\frac{\|\mathbf{q}\|}{\sum_j C_j}.
 \label{eq:cic_hue_coherence}
\end{equation}
By the triangle inequality, $0\leq\rho\leq1$. A value near one indicates coherent hue directions; a value near zero indicates strong cancellation. If no appreciable chromatic direction exists, the output is treated as neutral.

The current implementation attenuates the mean chroma according to $C_{\mathrm{out}}=\overline C\sqrt{\rho}$ and reconstructs the Lab color as
\begin{equation}
 \left(\overline L,\,
 C_{\mathrm{out}}\cos\theta_{\mathrm{out}},\,
 C_{\mathrm{out}}\sin\theta_{\mathrm{out}}\right).
 \label{eq:cic_cyclic_lab}
\end{equation}
The circular sum avoids the discontinuity associated with an arithmetic average of hue angles across the hue wraparound. The coherence-dependent attenuation reduces chroma when sampled hues disagree. Ignoring the small neutral-sample thresholds, Cartesian Lab averaging would give chroma $\overline C\rho$ with the same resultant hue. The square-root attenuation used here is a design choice that retains more chroma for partially coherent colors while giving zero chroma for complete cancellation. Results are converted back to display RGB, including gamut clipping where necessary.


\subsection{Backward Color Transport}\label{sec:backward_transport_implementation}

The fourth application, which we call the Ant Map, implements the backward image sampling described in Section~\ref{sec:flow_transformations}. For each output pixel, the GPU computes the corresponding source position by integrating the negative of the selected vector field, that is, by reversing both signed coefficients of Equation~\eqref{eq:implemented_field} during backward tracing. The coefficients reported for an experiment describe the selected forward field, not the reversed sampling direction. The source color is then obtained by sampling an immutable input texture, with mirrored extension at the image boundaries.

Unlike convolution, backward transport does not average the colors along the path. If $\mathbf{x}_{-N}$ is the last of $N$ backward integration steps, the two operations can be contrasted as follows, using equal-weight arithmetic RGB averaging for convolution:
\begin{equation}
 I_{\mathrm{transport}}(\mathbf{x}_0)=I(\mathbf{x}_{-N}),
 \qquad
 I_{\mathrm{CIC}}(\mathbf{x}_0)
 =\frac{1}{2N+1}\sum_{i=-N}^{N}S_t(\mathbf{x}_i).
 \label{eq:transport_vs_convolution}
\end{equation}
The former rearranges colors according to an endpoint mapping; the latter combines the colors encountered along an extended path. The backward transport application does not require random colors and can operate directly on a photograph or other source image. Its distance and step controls allow the user to explore progressively different image transformations.

Exact invertibility of an ODE flow under suitable conditions should be distinguished from numerical invertibility of the software output. Euler integration, finite-resolution sampling, interpolation, clipping, and reflected texture boundaries can prevent exact numerical reconstruction by simply reversing the field.

\subsection{Software Architecture and Reproducibility}\label{sec:software_architecture}

The applications are distributed as interactive HTML programs. The visualization and moving-brush applications evaluate fields and advance particles in JavaScript, accumulating their strokes using the two-dimensional canvas. The convolution and backward transport applications use WebGL2 fragment shaders to evaluate the field and sample source image textures at each output pixel. Image convolution uses a separate cached GPU-generated noise texture. This arrangement permits the user to modify many geometric and color parameters without constructing an explicit vector-field texture on the CPU.

Table~\ref{tab:software_methods} summarizes the four applications. The source image is optional in the painting and convolution programs, whereas an image containing spatial variation is needed to observe meaningful geometric deformations in backward color transport.

\begin{table}[htbp!]
\centering
\small
\caption{The four applications use a common implicit vector-field formulation but differ in how trajectories and color information are used.}
\label{tab:software_methods}
\begin{tabular}{@{}p{0.30\linewidth}p{0.29\linewidth}p{0.32\linewidth}@{}}
\toprule
Application & Computation & Color and rendering operation\\
\midrule
Vector field visualization & Static or evolving trajectories & Palette-colored paths and animated particles\\
Photograph painting & Moving brushes with reseeding & Source-dependent brush colors, layered strokes\\
Curved integral convolution & Bidirectional trajectory integration & Noise and image samples averaged along trajectories\\
Backward color transport & Backward trajectory integration & Source image sampled at the endpoint\\
\bottomrule
\end{tabular}
\end{table}

\section{Results and Applications}\label{sec:results}


The common differential-equation framework makes it possible to examine the effects of geometric design, trajectory integration, random color generation, and the choice of rendering operation separately. We organize the examples around controlled modifications of these parameters. In some comparisons, the source image and the implicit function are held fixed while we change the rendering process. In others, the color parameters or field geometry are varied independently. The objective is to investigate the connections and differences between the applications, rather than simply to present unrelated examples of artwork.

\subsection{Geometric Control of Vector Fields}\label{sec:results_geometric_fields}

We first consider fields constructed from regular closed implicit curves and more complicated implicit models. For a regular closed curve we can systematically vary the two component signs, including zero, without changing the underlying implicit function. The four combinations of nonzero coefficients exhibit normal motion together with circulation; the other five cases isolate a component or eliminate motion. These examples provide a reference for interpreting the effects of the differential equation itself, independently of the color and rendering parameters.

\begin{figure}[htbp!]
\centering
\begin{subfigure}[b]{0.31\textwidth}
\paperimage[width=\linewidth]{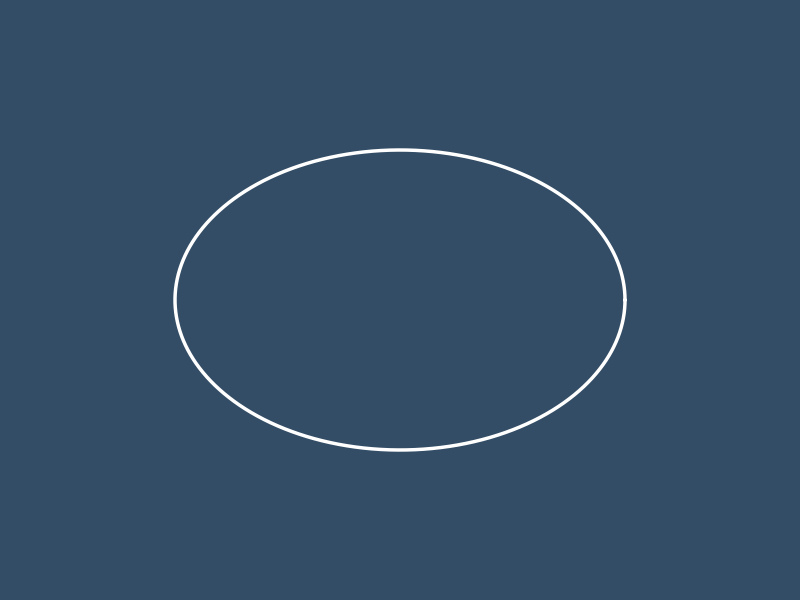}
\paperimage[width=\linewidth]{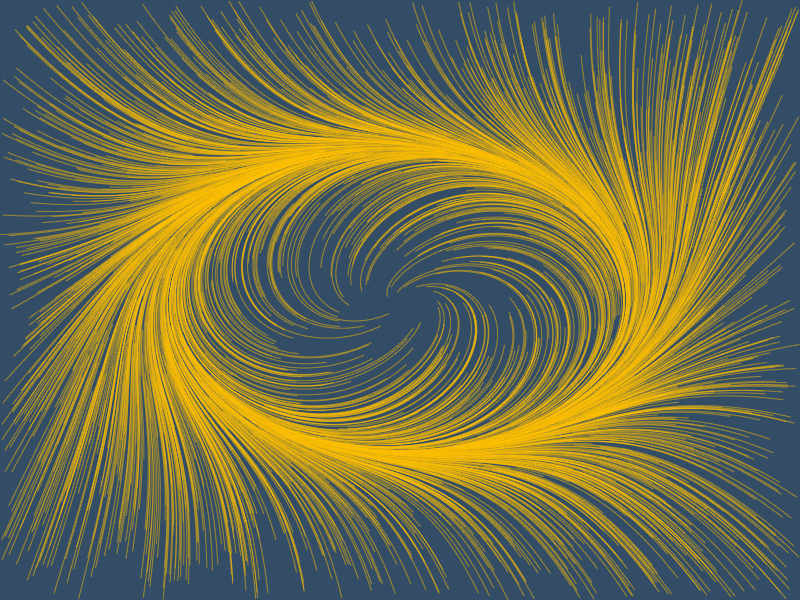}
\caption{Regular elliptical contour.}
\end{subfigure}\hfill
\begin{subfigure}[b]{0.31\textwidth}
\paperimage[width=\linewidth]{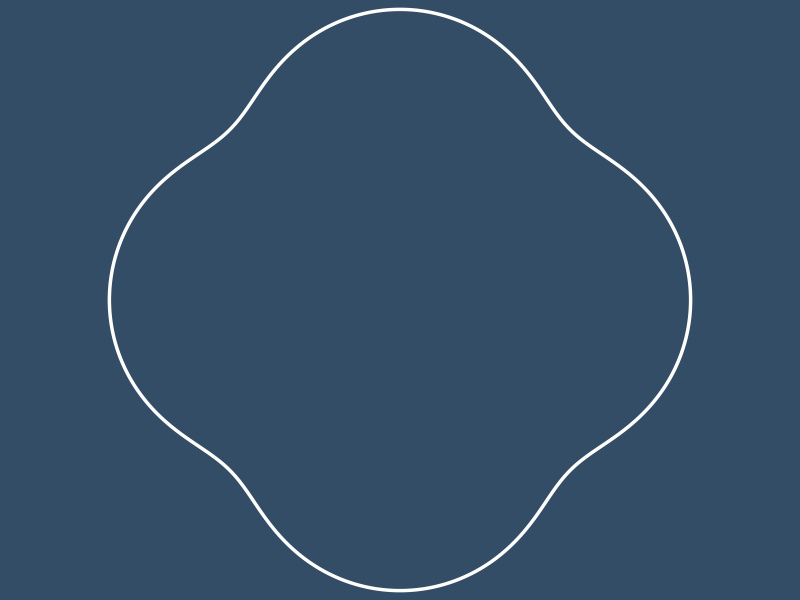}
\paperimage[width=\linewidth]{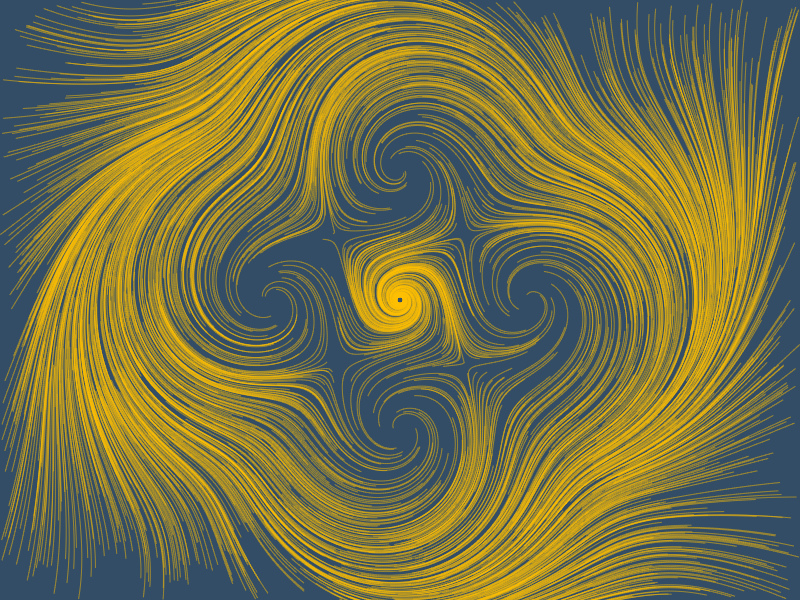}
\caption{Smooth union of four circles.}
\end{subfigure}\hfill
\begin{subfigure}[b]{0.31\textwidth}
\paperimage[width=\linewidth]{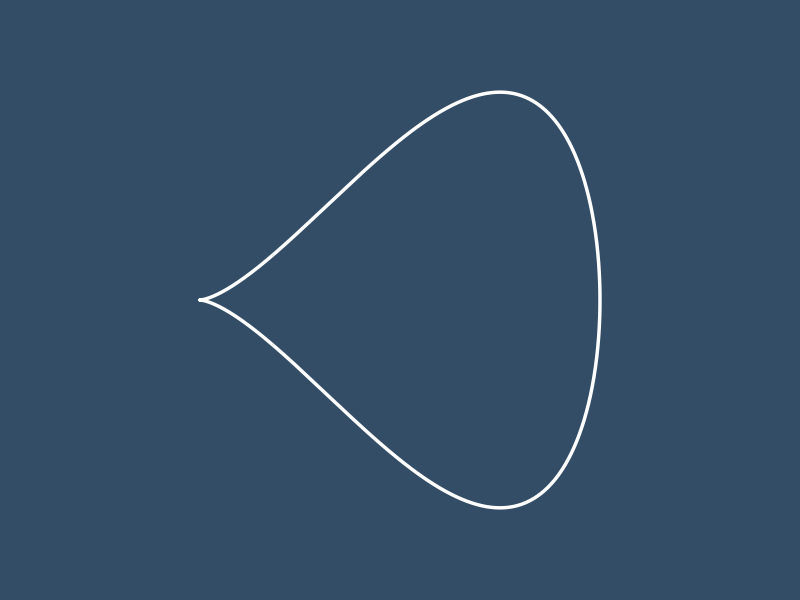}
\paperimage[width=\linewidth]{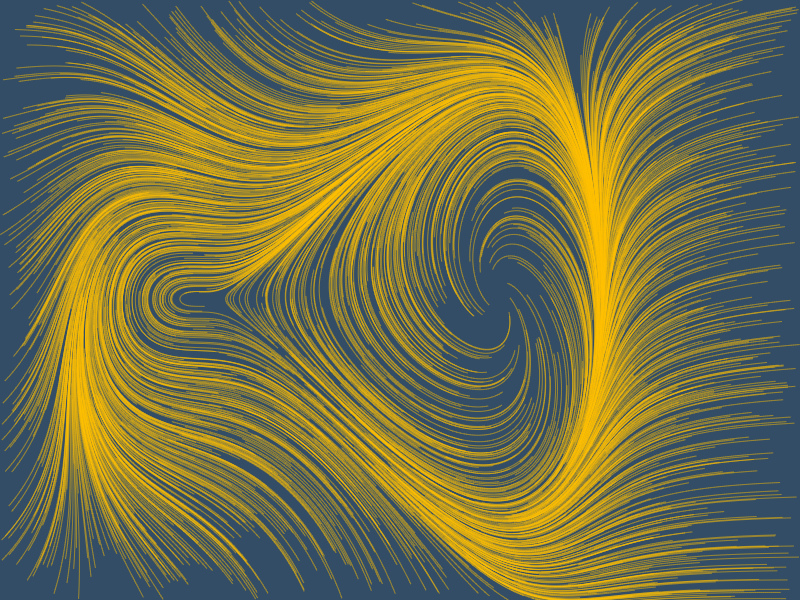}
\caption{Closed contour with a cusp.}
\end{subfigure}
\caption{Designed vector fields for three implicit geometries. The top row shows the prescribed curves and the bottom row shows the corresponding trajectories.}
\label{fig:fields}
\end{figure}

We also consider geometric complexity. The implicit design framework permits both single and multiple contours, as well as models with nonsmooth boundaries or critical points.
Figure~\ref{fig:fields} illustrates this range. 
The smooth approximation to the union of four circles 
shown in Figure~\ref{fig:fields}(b) is defined by
\begin{equation}
f(x,y)=-\frac{1}{8}\log\left(
\sum_{(u,v)\in S}\exp\left[-8\left((x-u)^2+
(y-v)^2-0.4\right)\right]\right),
\label{eq:four_circle_union}
\end{equation}
where $S=\{(-0.53,0),(0.53,0),(0,-0.53),(0,0.53)\}$.
The other two examples are the regular ellipse
$f(x,y)=x^2/0.9^2+y^2/0.6^2-1$ and the closed algebraic
curve with a cusp $f(x,y)=y^2-(x+0.8)^3(0.8-x)$.

To isolate the influence of geometry, the three trajectory images in
Figure~\ref{fig:fields} use identical rendering parameters:
$\alpha=-4$, $|\beta|=4$ with the same tangential orientation,
700 randomly seeded trajectories, up to 80 integration steps per
trajectory, a fixed step distance of 2 pixels, and a single hue of
$45^\circ$. Despite these common settings, the three relatively
simple implicit geometries generate substantially different
trajectory patterns, including complex structures in the
four-circle and cusp examples.

\subsection{Abstract Painting with Designed Vector Fields}\label{sec:results_abstract_painting}

The same trajectory geometry can be interpreted artistically by varying the colors and rendering parameters. In particular, repeated moving-brush strokes permit different visual organizations of color even when the implicit function and its coefficients are kept unchanged. Changing the palette may alter chromatic relationships without modifying the trajectories, while changes in brush length, width, and opacity affect the appearance and accumulation of the strokes.

\begin{figure}[htbp!]
\centering
\begin{subfigure}[b]{0.31\textwidth}
\centering
\paperimage[width=\linewidth]{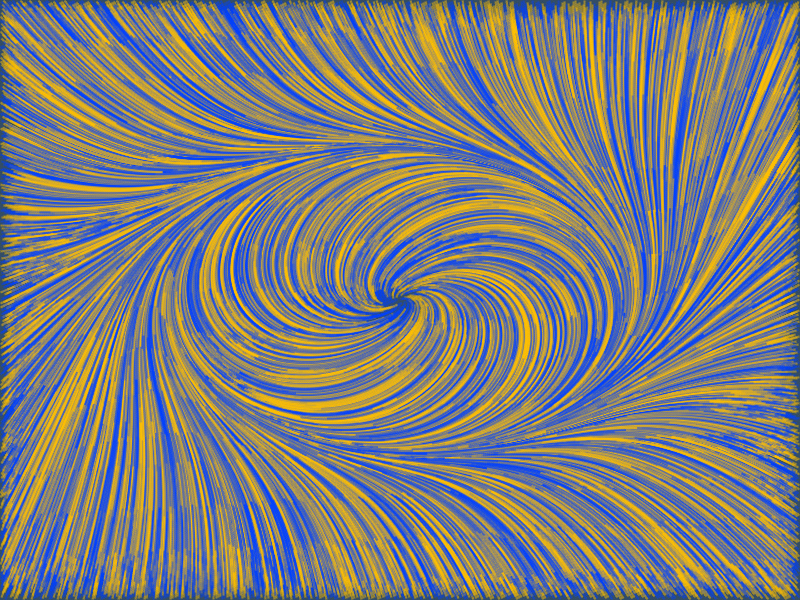}
\caption{Ellipse, two colors.}
\end{subfigure}\hfill
\begin{subfigure}[b]{0.31\textwidth}
\centering
\paperimage[width=\linewidth]{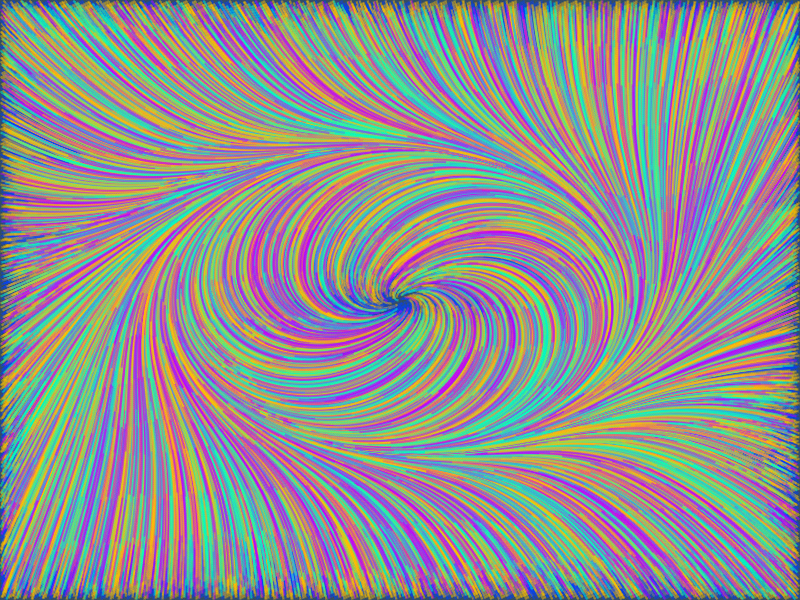}
\caption{Ellipse, three colors.}
\end{subfigure}\hfill
\begin{subfigure}[b]{0.31\textwidth}
\centering
\paperimage[width=\linewidth]{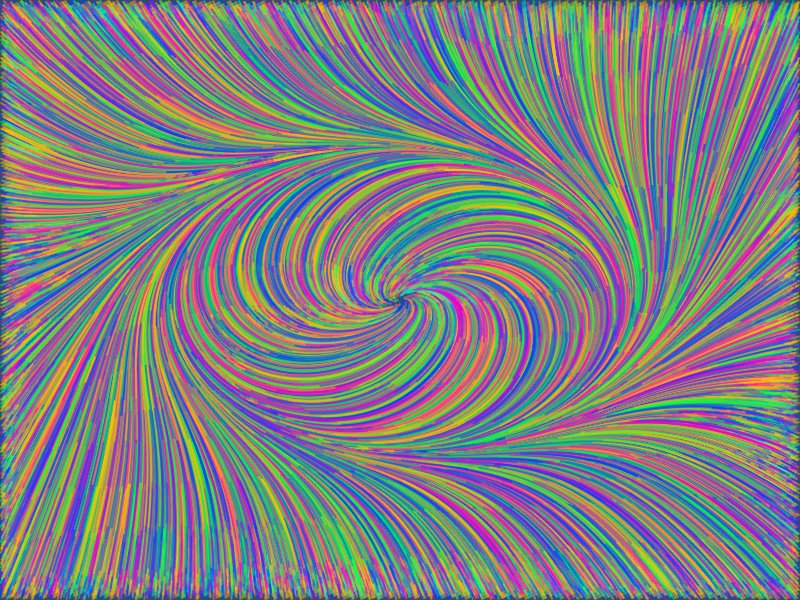}
\caption{Ellipse, four colors.}
\end{subfigure}

\medskip
\begin{subfigure}[b]{0.31\textwidth}
\centering
\paperimage[width=\linewidth]{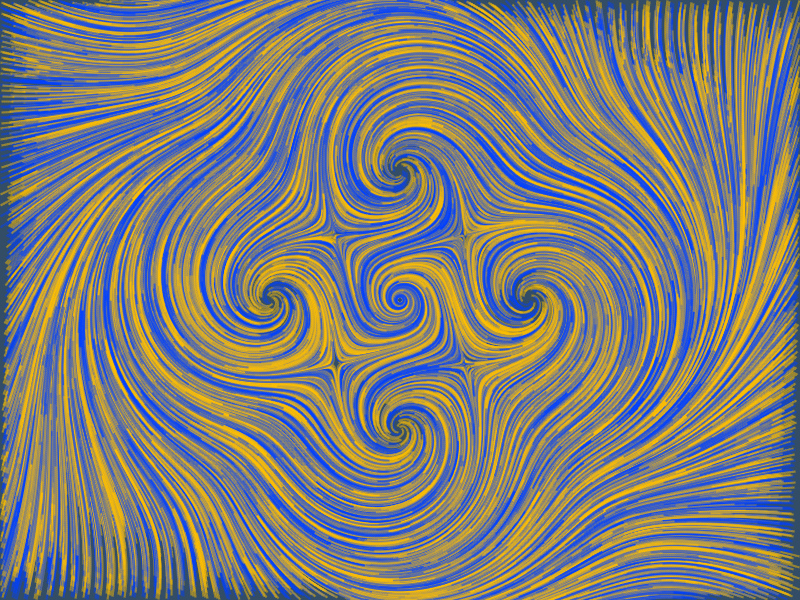}
\caption{Four circles, two colors.}
\end{subfigure}\hfill
\begin{subfigure}[b]{0.31\textwidth}
\centering
\paperimage[width=\linewidth]{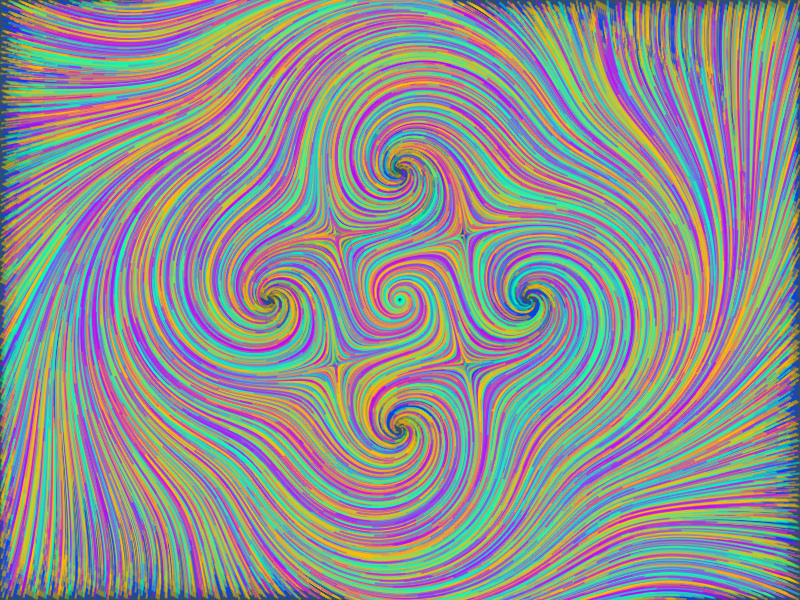}
\caption{Four circles, three colors.}
\end{subfigure}\hfill
\begin{subfigure}[b]{0.31\textwidth}
\centering
\paperimage[width=\linewidth]{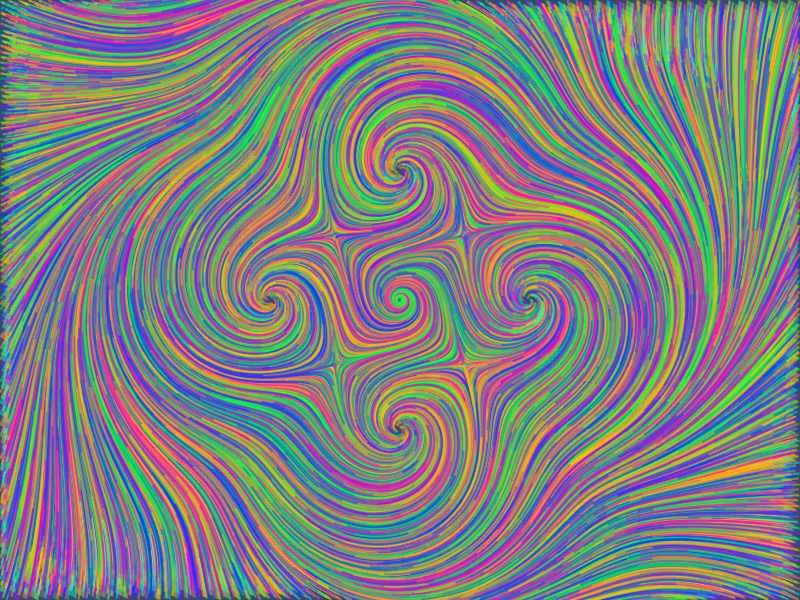}
\caption{Four circles, four colors.}
\end{subfigure}

\caption{Abstract paintings generated by moving brushes along elliptical (top) and four-circle (bottom) vector fields with two, three, and four palette hues (left to right).}
\label{fig:artworks}
\end{figure}

Figure~\ref{fig:artworks} compares three palettes on each of two fields: the ellipse and the smooth union of four circles from Figure~\ref{fig:fields}(a) and (b), respectively. The palettes contain two, three, or four equally spaced hues, with a common hue rotation of $45^\circ$ and full saturation and brightness.

All six paintings use $\alpha=-4$, $|\beta|=4$, the same tangential orientation, 100 concurrent brushes, a maximum stroke lifetime of 80 integration steps, a fixed step distance of 2 pixels, a stroke width of 2 pixels, and an opacity of 0.5, with comparable drawing durations. The images are individual stochastic realizations. Comparisons within each row illustrate the effects of palette design on a fixed field, while comparisons within each column illustrate how the same palette is organized differently by the two fields.

\subsection{Photograph-Based Painting}\label{sec:results_photo_painting}

A photograph provides a spatially varying source of colors for trajectory-based painting. The color mixing methods in Section~\ref{sec:color_randomization} permit varying the relation between the original image and the colors carried by the brushes. In the RGB mode, complete palette colors contribute to the brush color, whereas the source-dependent Lab mode maintains the source lightness prior to conversion and compositing.

\begin{figure}[htbp!]
\centering
\begin{subfigure}[b]{0.31\textwidth}
\centering
\paperimage[width=\linewidth]{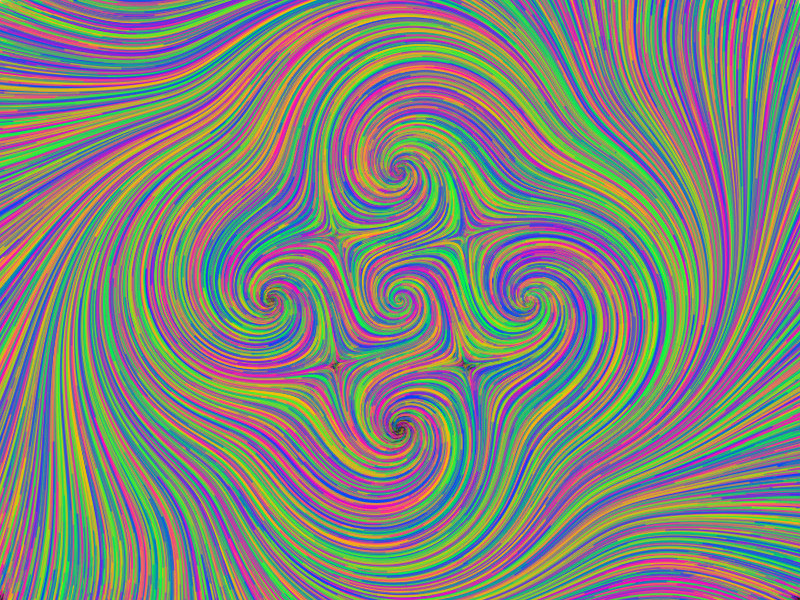}
\caption{HSV/RGB, $t=0$.}
\end{subfigure}\hfill
\begin{subfigure}[b]{0.31\textwidth}
\centering
\paperimage[width=\linewidth]{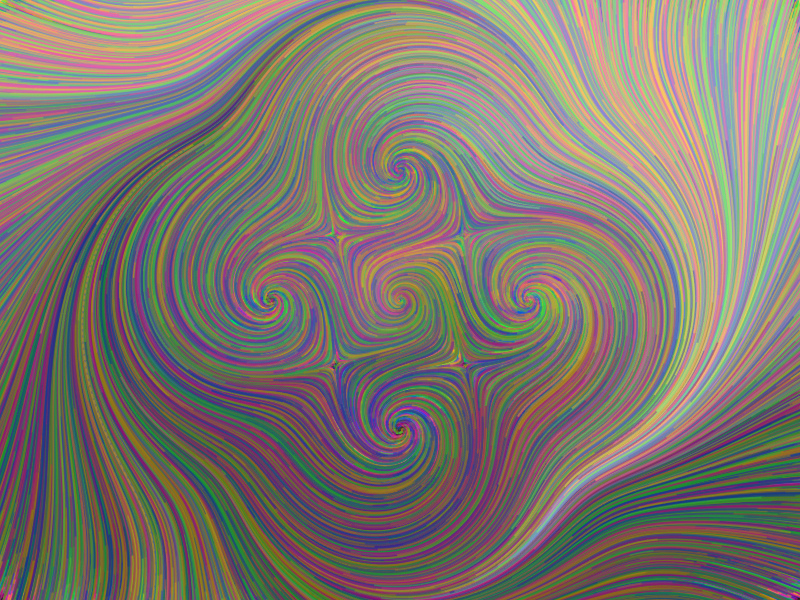}
\caption{HSV/RGB, $t=0.50$.}
\end{subfigure}\hfill
\begin{subfigure}[b]{0.31\textwidth}
\centering
\paperimage[width=\linewidth]{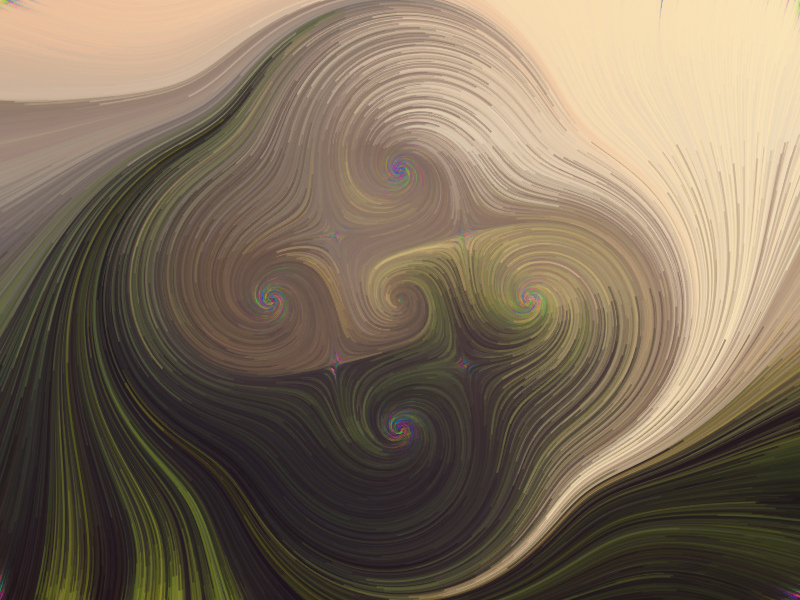}
\caption{HSV/RGB, $t=0.75$.}
\end{subfigure}

\medskip
\begin{subfigure}[b]{0.31\textwidth}
\centering
\paperimage[width=\linewidth]{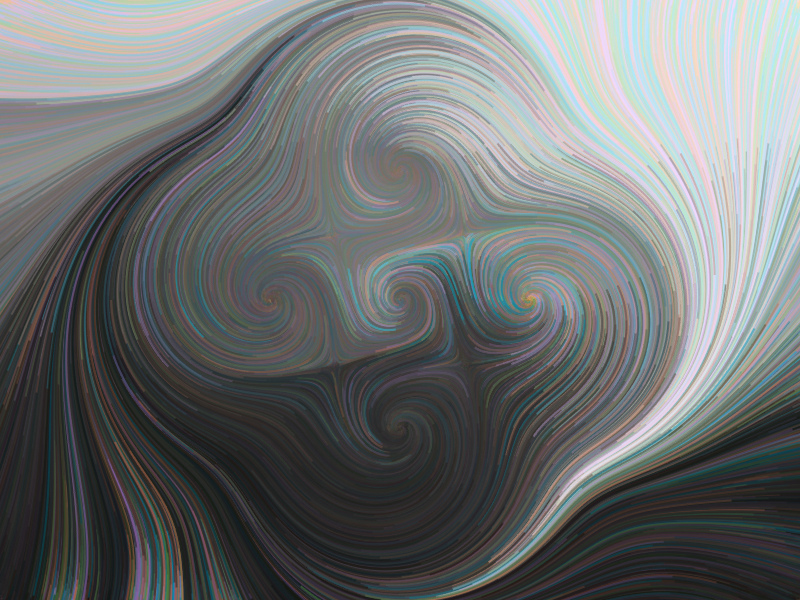}
\caption{CIELAB, $t=0$.}
\end{subfigure}\hfill
\begin{subfigure}[b]{0.31\textwidth}
\centering
\paperimage[width=\linewidth]{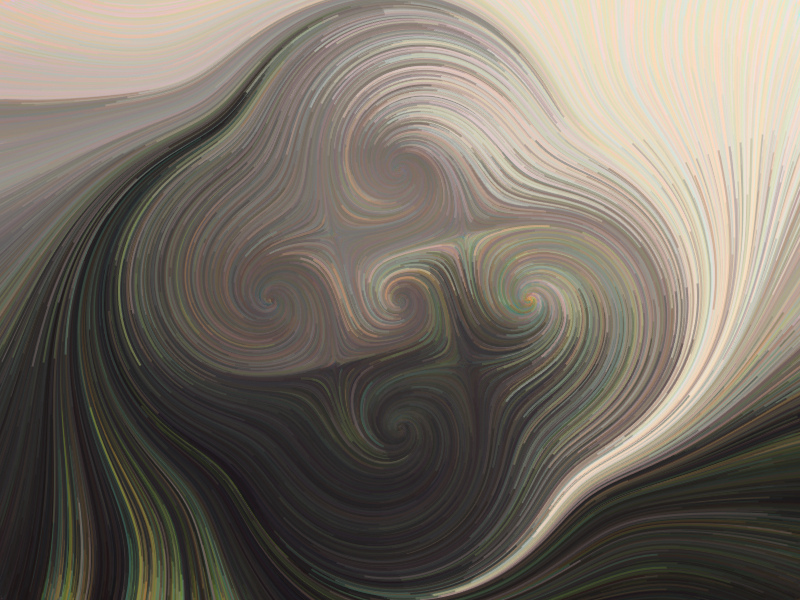}
\caption{CIELAB, $t=0.50$.}
\end{subfigure}\hfill
\begin{subfigure}[b]{0.31\textwidth}
\centering
\paperimage[width=\linewidth]{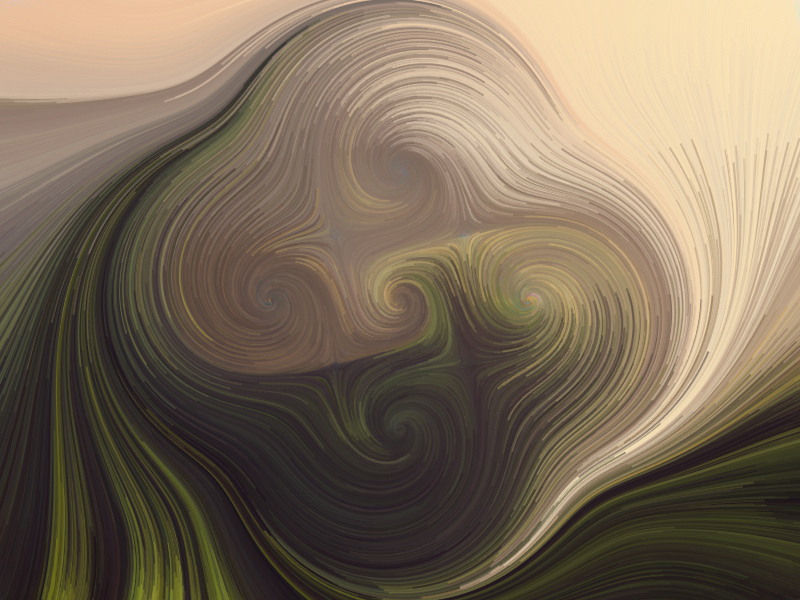}
\caption{CIELAB, $t=0.75$.}
\end{subfigure}
\caption{Photograph-based moving-brush paintings using RGB interpolation of HSV palette colors (top) and source-dependent CIELAB chromatic interpolation (bottom), with increasing source-image contribution from left to right.}
\label{fig:photo}
\end{figure}

The comparison in Figure~\ref{fig:photo} uses the source photograph in Figure~2 and the smooth union of four circles in Equation~\eqref{eq:four_circle_union}. For both methods, we retain the field coefficients and tangential orientation from Figure~\ref{fig:artworks}, together with 100 concurrent brushes, a maximum lifetime of 80 integration steps, a 2-pixel stroke width, an opacity of 0.5, and four equally spaced palette directions with a phase of $45^\circ$. The original-image contribution is varied over $t=0$, $0.50$, and $0.75$.

At $t=0$, RGB interpolation of HSV palette colors yields brush colors independent of the photograph, whereas the source-dependent CIELAB method retains source lightness and initial chroma at each brush origin while randomizing its hue. Thus, the tonal organization of the photograph remains apparent in Figure~\ref{fig:photo}(d), while (a) is dominated by the random palette. Increasing $t$ reduces the randomized contribution in both methods.

\subsection{Effects of Convolution Path Geometry}\label{sec:results_curved_sampling}

A circular vector field illustrates the importance of the sampling-path geometry. For a purely tangential circular field, its exact trajectories are circles. A filter that uses only the initial tangent direction does not follow these circles; for sufficiently long filters, its straight-line sampling positions can be far from the corresponding curved trajectory. Curved integral convolution instead reevaluates the vector direction during integration.

\begin{figure}[htbp!]
\centering
\begin{subfigure}[b]{0.31\textwidth}
\centering
\paperimage[width=\linewidth]{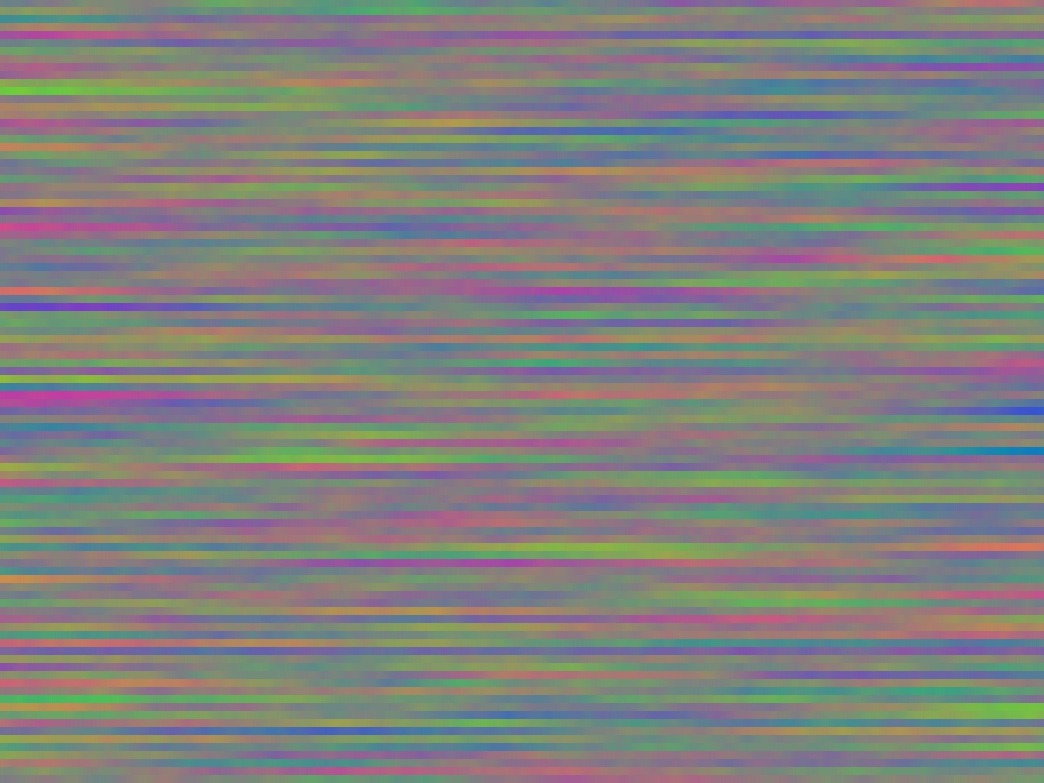}
\caption{Straight, $g=3$.}
\end{subfigure}\hfill
\begin{subfigure}[b]{0.31\textwidth}
\centering
\paperimage[width=\linewidth]{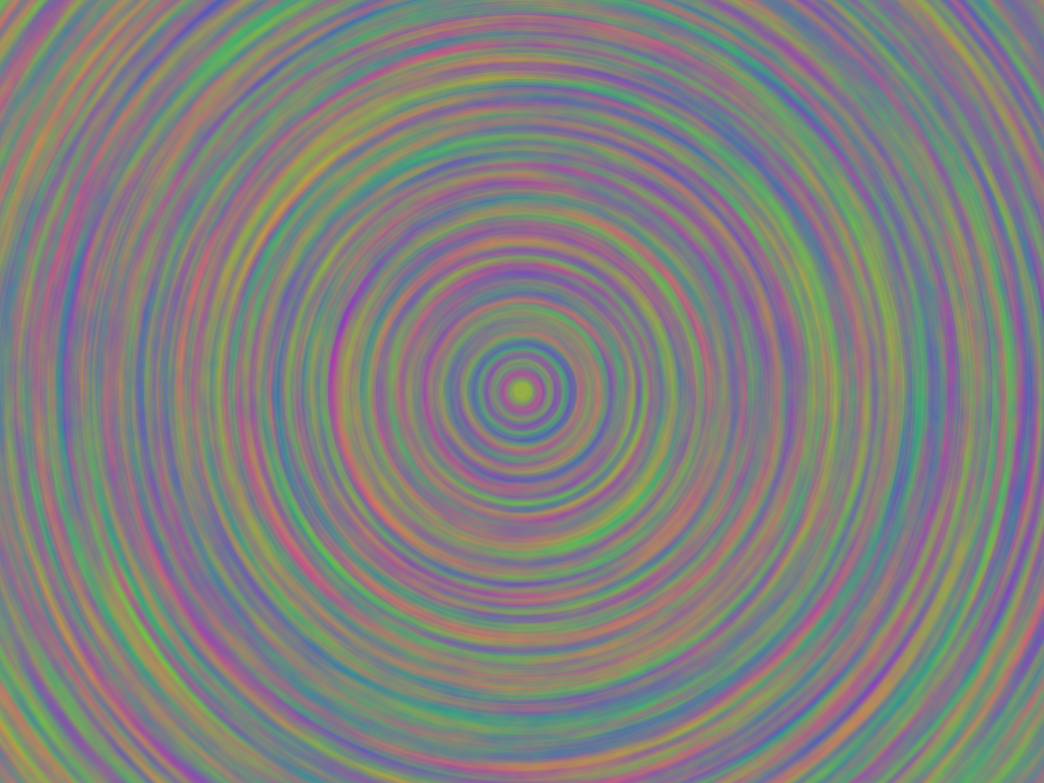}
\caption{Circular, $g=3$.}
\end{subfigure}\hfill
\begin{subfigure}[b]{0.31\textwidth}
\centering
\paperimage[width=\linewidth]{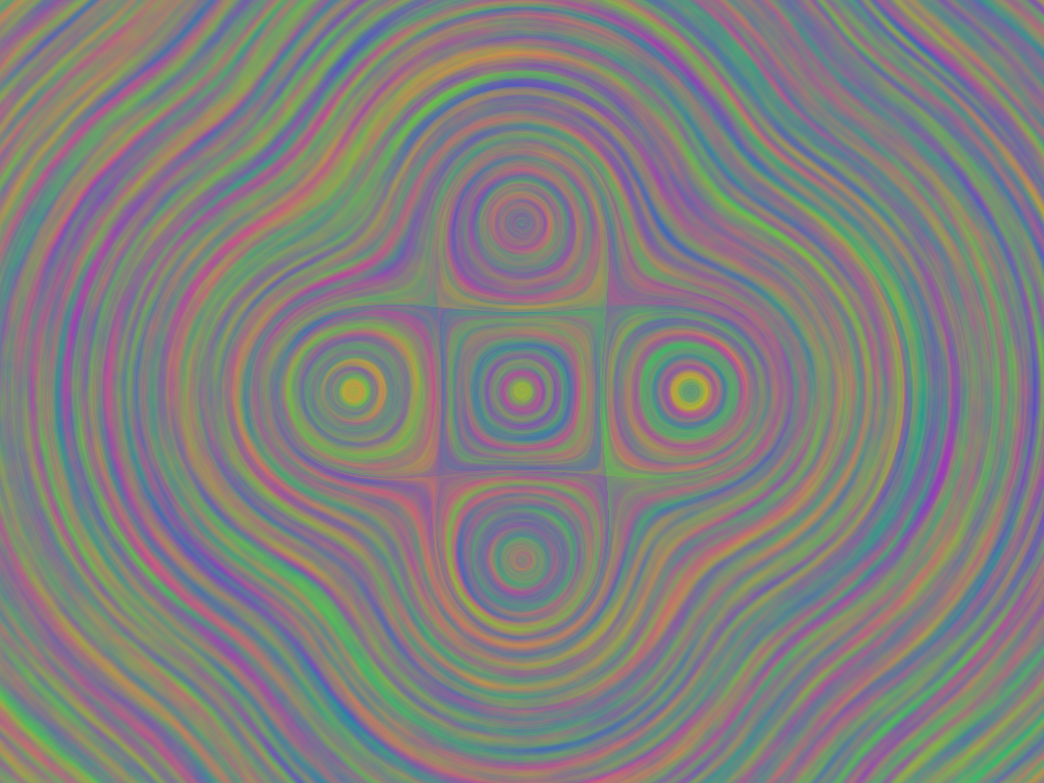}
\caption{Four circles, $g=3$.}
\end{subfigure}

\medskip
\begin{subfigure}[b]{0.31\textwidth}
\centering
\paperimage[width=\linewidth]{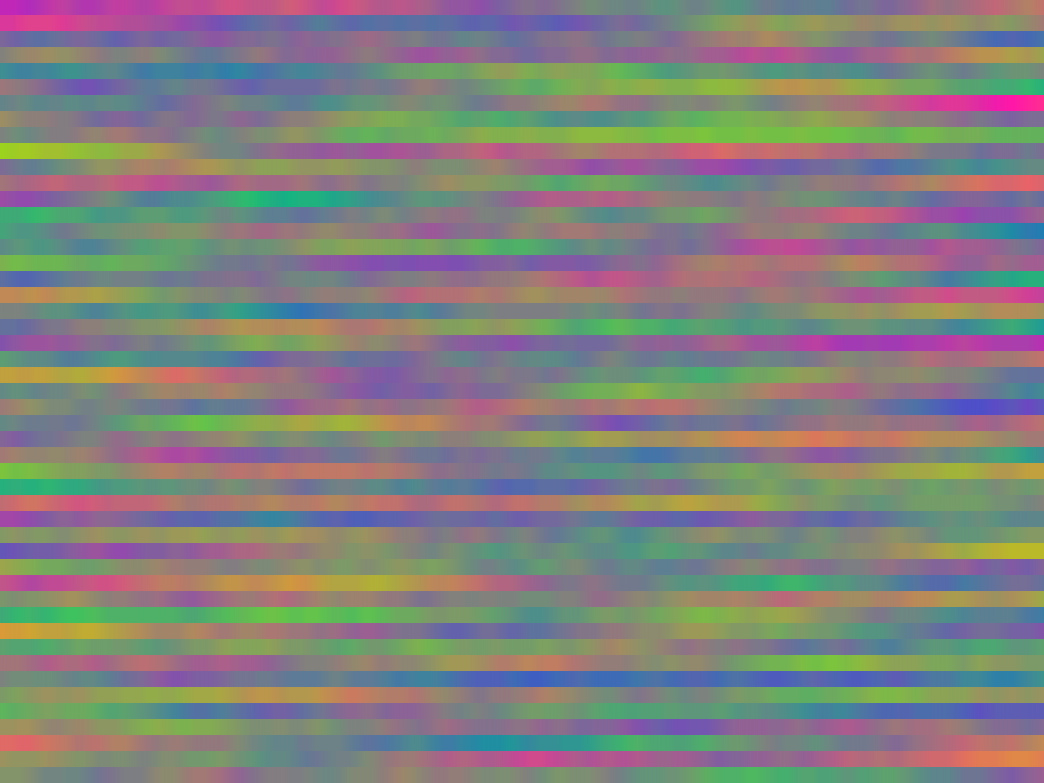}
\caption{Straight, $g=4$.}
\end{subfigure}\hfill
\begin{subfigure}[b]{0.31\textwidth}
\centering
\paperimage[width=\linewidth]{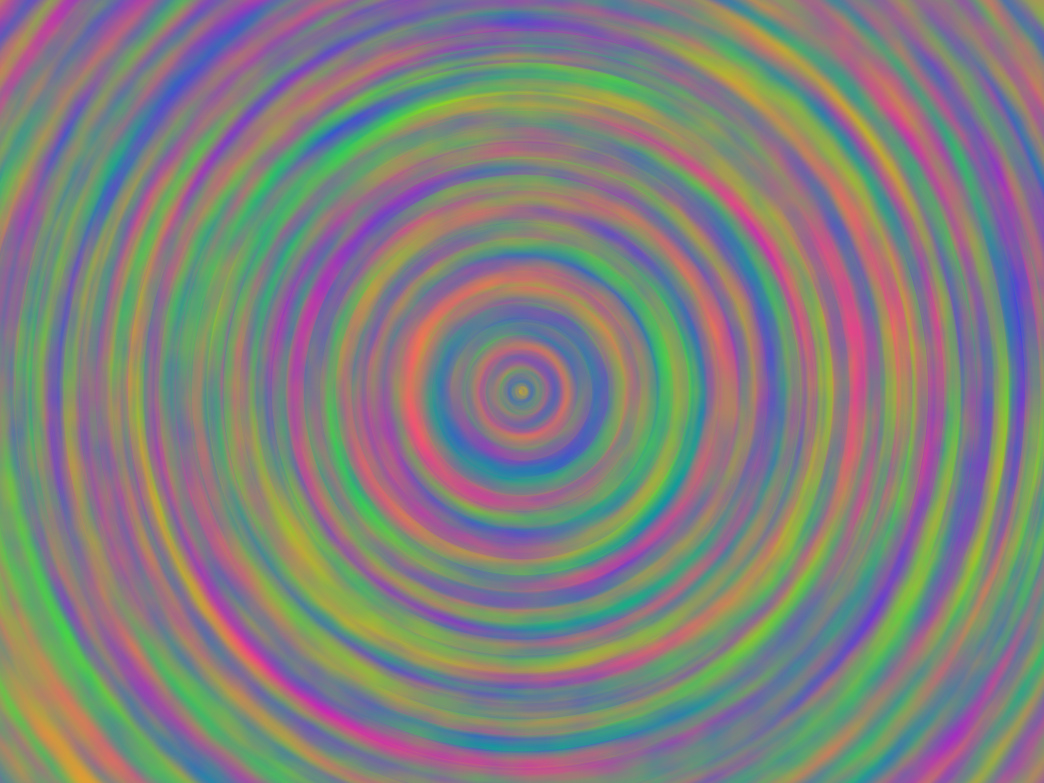}
\caption{Circular, $g=4$.}
\end{subfigure}\hfill
\begin{subfigure}[b]{0.31\textwidth}
\centering
\paperimage[width=\linewidth]{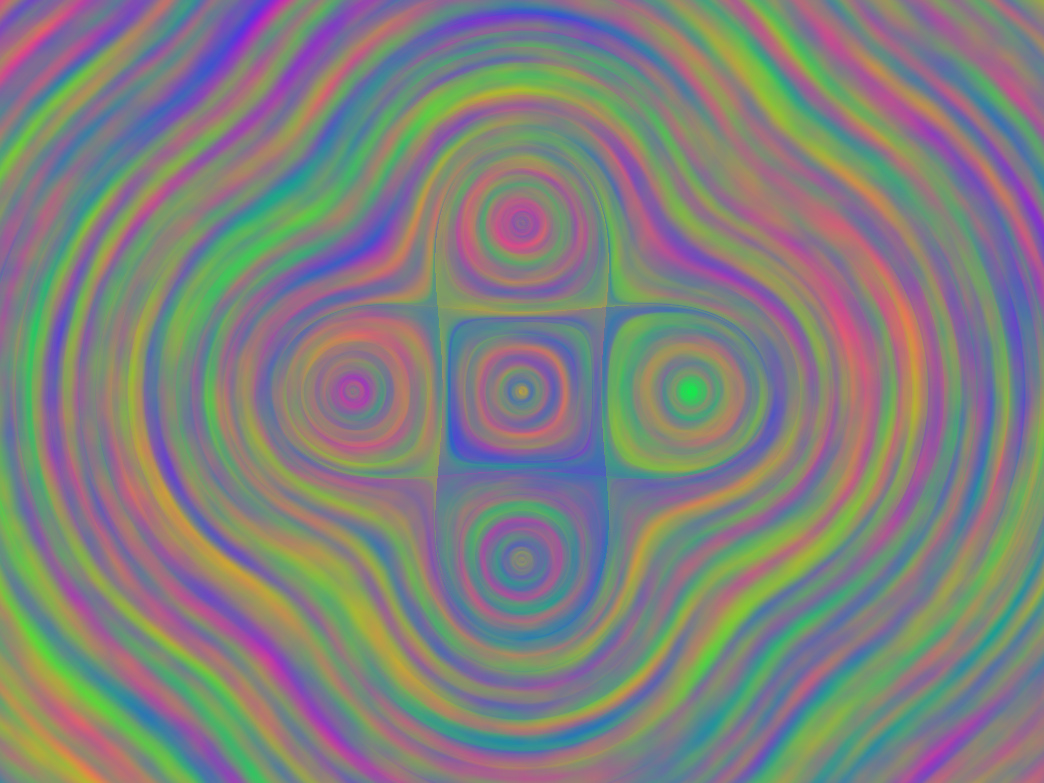}
\caption{Four circles, $g=4$.}
\end{subfigure}

\caption{Curved integral convolution along straight, circular, and four-circle fields (left to right) at noise grain levels $g=3$ (top) and $g=4$ (bottom).}
\label{fig:cic_straight_curved_comparison}
\end{figure}

Figure~\ref{fig:cic_straight_curved_comparison} compares three path geometries using the same curved integral convolution algorithm: straight paths generated by $f(x,y)=y$, circular paths generated by $f(x,y)=x^2+y^2-1$, and more complex curved paths generated by the smooth union of four circles in Equation~\eqref{eq:four_circle_union}. This is a comparison of fields rather than a comparison between a frozen-direction filter and conventional streamline-based LIC.

For this comparison and the convolution experiments in Figures~\ref{fig:randomness_transition} and~\ref{fig:cic_color_average}, we use four equally spaced palette hues with a phase of $45^\circ$, 100 integration steps per direction, and an absolute integration distance setting of $12.5\%$ of the image width. For Figure~\ref{fig:cic_straight_curved_comparison}, we set $\alpha=0$, $|\beta|=4$ (purely tangential flow), $t=0$ (no photograph contribution), and arithmetic RGB averaging. The two rows use noise grain levels $g=3$ ($8\times8$ pixels) and $g=4$ ($16\times16$ pixels), respectively.

Within each row, the geometry of the visible color bands reflects the designed field, ranging from straight lines to circular and more complex curves. Within each column, the larger noise grains produce broader bands and stronger visible chromatic variations without changing the field.

\subsection{From Vector Field Visualization to Painterly Images}\label{sec:results_noise_to_painting}

Perhaps the most interesting property of the convolution-based approach is the relationship between randomization and the appearance of the resulting image. If the convolution source consists primarily of spatially random colors, the output is determined largely by the geometry of the vector field. If the random component is reduced, information from the original photograph becomes increasingly important. The underlying flow can remain unchanged throughout this process.

In this way, vector field visualization and painterly image synthesis can be viewed as different regions of the same design space. The purpose of the following experiments is to explore this transition systematically, rather than to assume that one particular amount of randomness always produces a desirable painterly effect.

\subsubsection{Effect of the Randomization Amplitude}

\begin{figure}[htbp!]
\centering
\begin{subfigure}[b]{0.31\textwidth}
\centering
\paperimage[width=\linewidth]{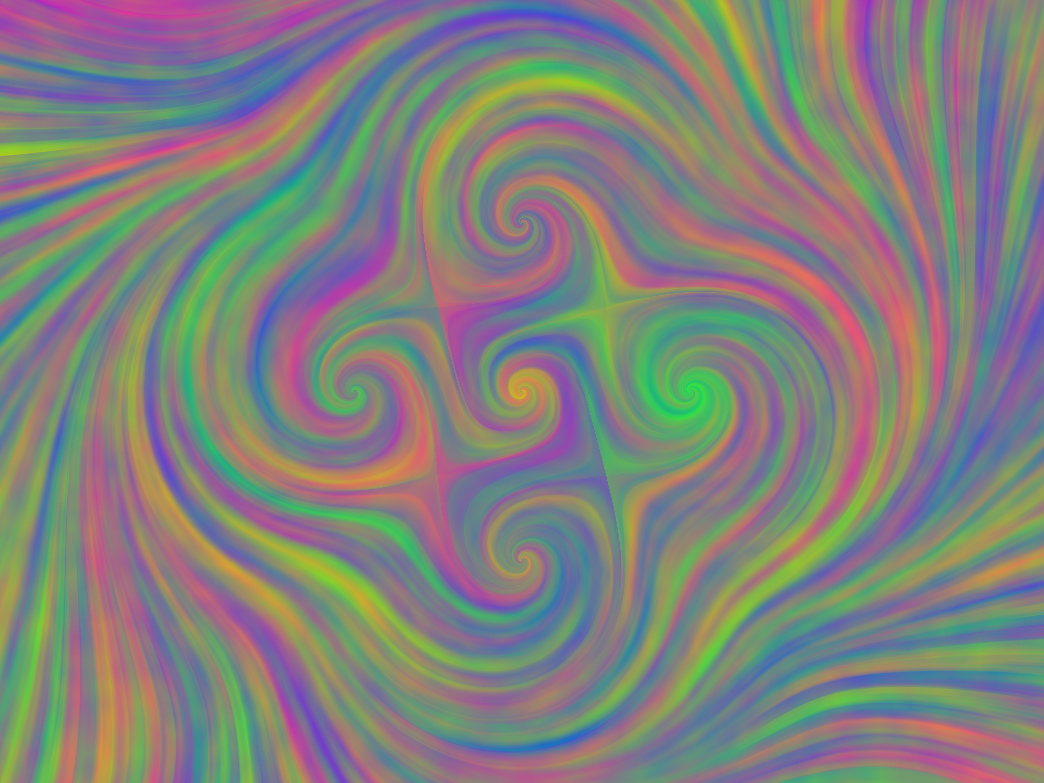}
\caption{$t=0$.}
\end{subfigure}\hfill
\begin{subfigure}[b]{0.31\textwidth}
\centering
\paperimage[width=\linewidth]{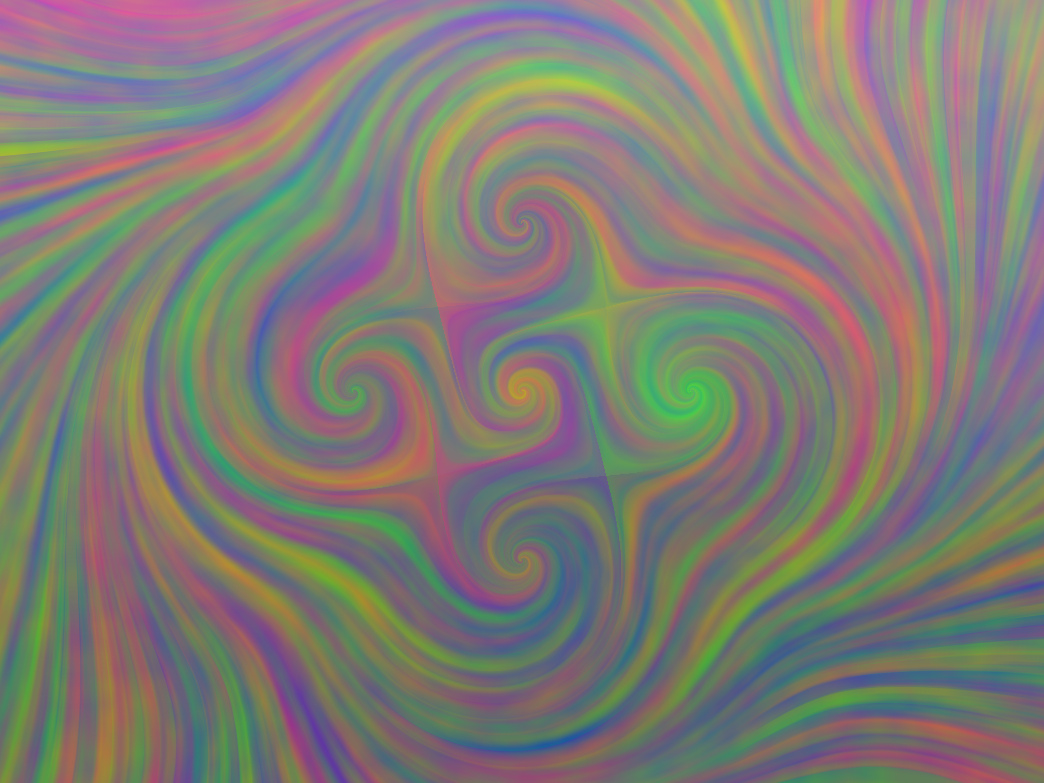}
\caption{$t=0.25$.}
\end{subfigure}\hfill
\begin{subfigure}[b]{0.31\textwidth}
\centering
\paperimage[width=\linewidth]{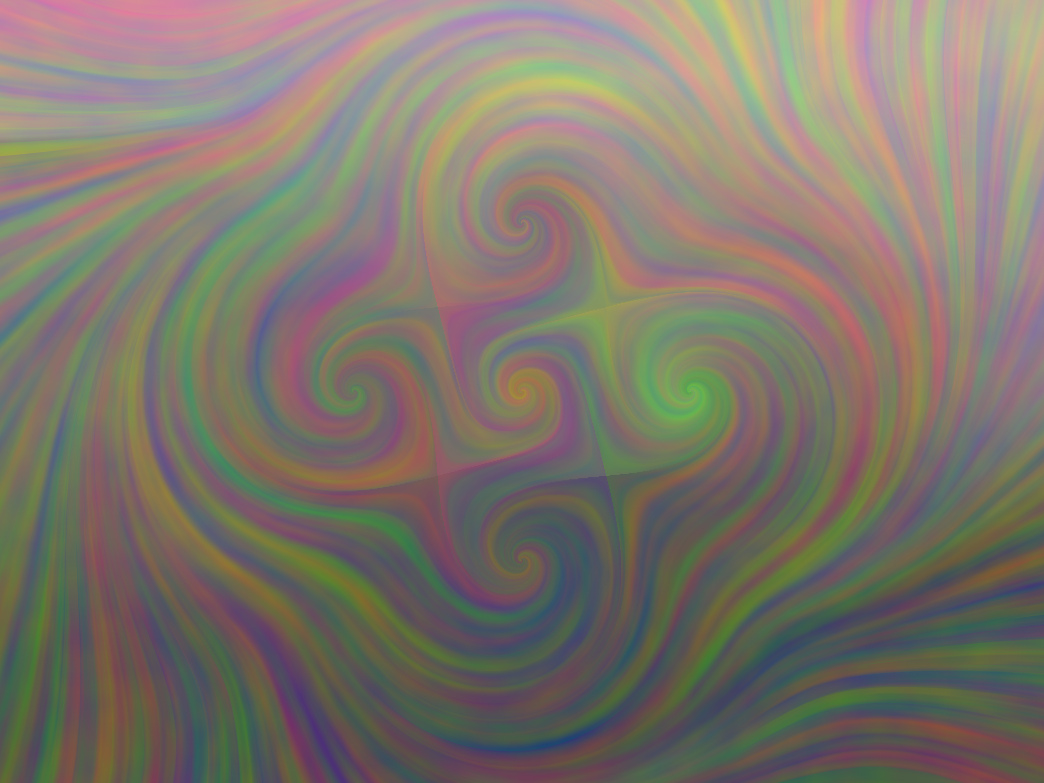}
\caption{$t=0.50$.}
\end{subfigure}

\medskip
\begin{subfigure}[b]{0.31\textwidth}
\centering
\paperimage[width=\linewidth]{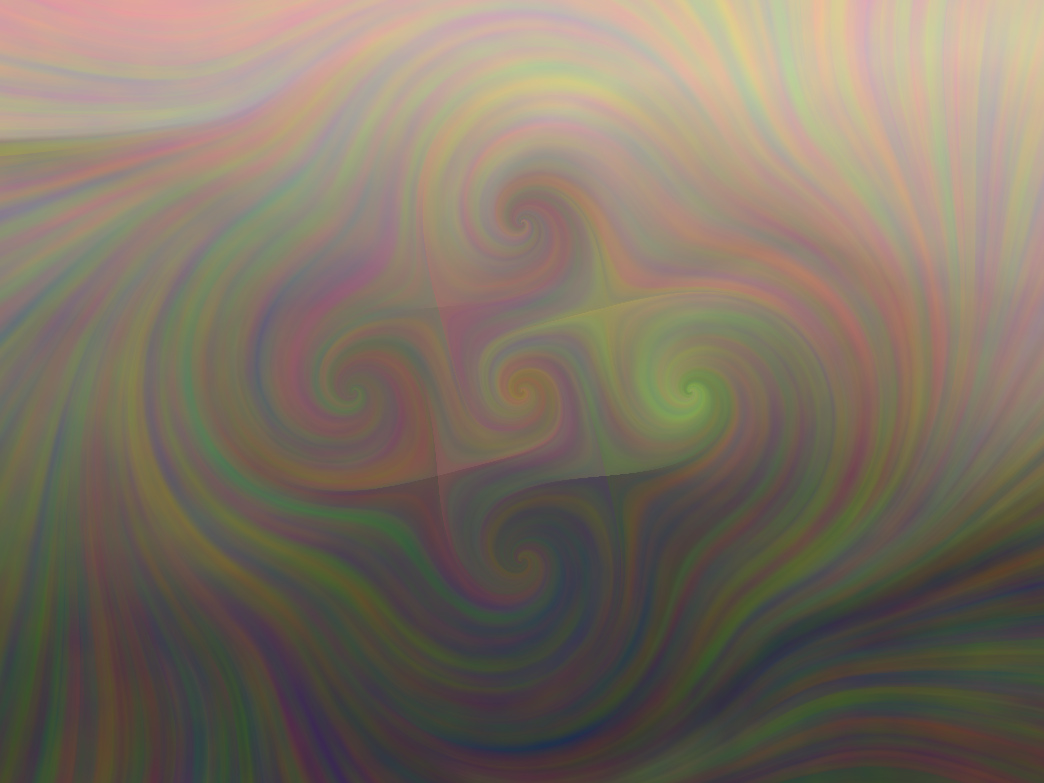}
\caption{$t=0.75$.}
\end{subfigure}\hfill
\begin{subfigure}[b]{0.31\textwidth}
\centering
\paperimage[width=\linewidth]{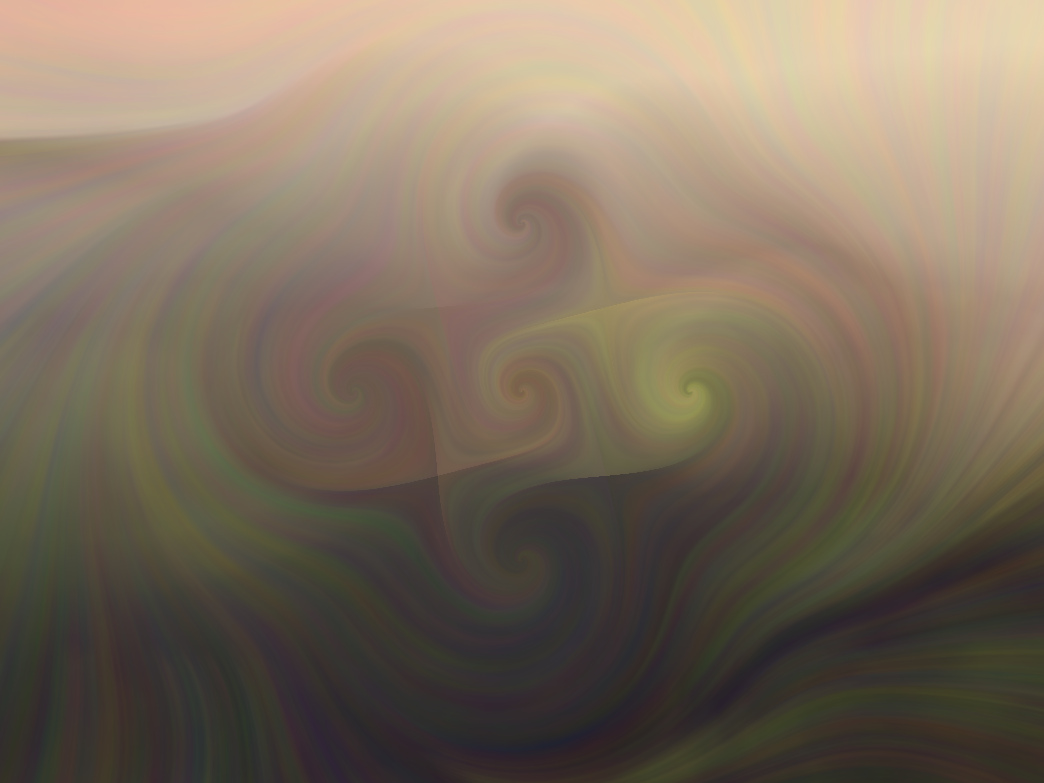}
\caption{$t=0.90$.}
\end{subfigure}\hfill
\begin{subfigure}[b]{0.31\textwidth}
\centering
\paperimage[width=\linewidth]{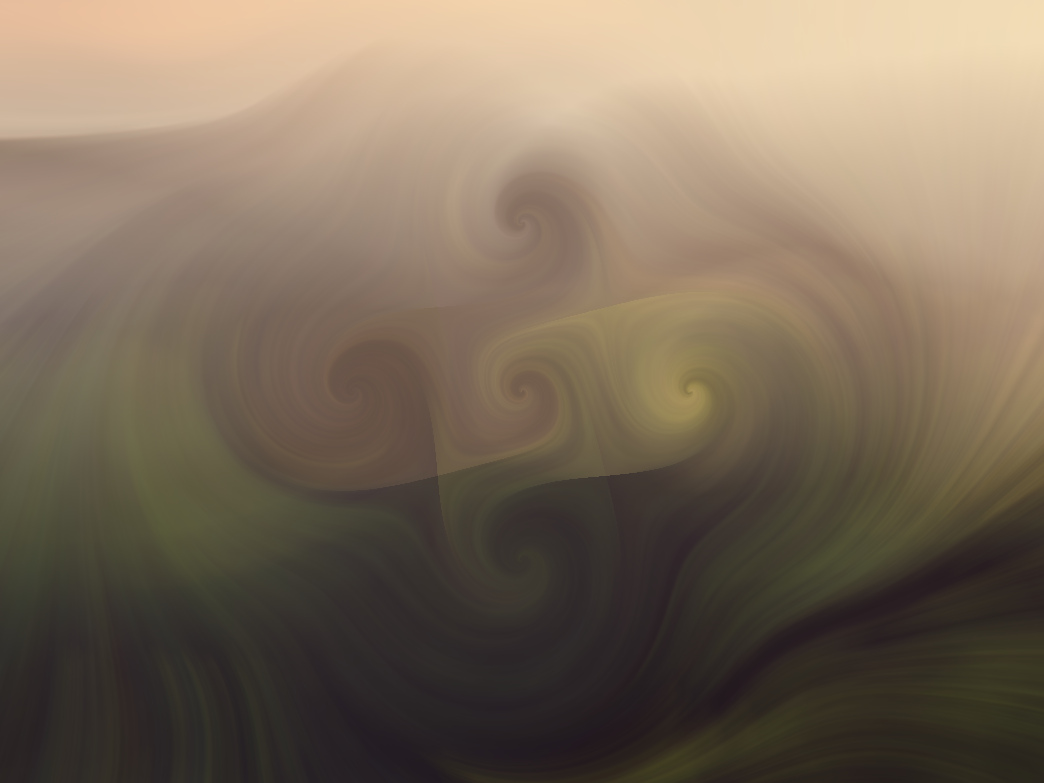}
\caption{$t=0.99$.}
\end{subfigure}
\caption{Transition from noise-based vector field visualization to photograph-based painterly images using the same convolution paths and increasing photograph contribution $t$.}
\label{fig:randomness_transition}
\end{figure}

The comparison in Figure~\ref{fig:randomness_transition} varies the original-image contribution $t$ in Equation~\eqref{eq:noise_image_mix} over $0$, $0.25$, $0.50$, $0.75$, $0.90$, and $0.99$, using the photograph in Figure~2. All other parameters are held fixed. We retain the palette and integration settings of Figure~\ref{fig:cic_straight_curved_comparison}, and use the smooth union of four circles (Equation~\eqref{eq:four_circle_union}), $\alpha=-4$, $|\beta|=4$ with a fixed tangential orientation, the same RGB noise realization, grain level $g=4$ ($16\times16$ pixels), and arithmetic RGB averaging.

At $t=0$, only the palette noise contributes to the convolution source. At intermediate values, the randomized texture and photograph are mixed before integration. As $t$ increases, the tonal and chromatic structure of the photograph becomes more prominent, while the geometric organization of the convolution paths remains unchanged. The final panel at $t=0.99$ retains a small random contribution and still applies convolution; the $t=1$ setting instead bypasses convolution and displays the unfiltered original photograph.

\subsubsection{Effect of the Spatial Scale of Randomization}

The initial color variation also has a spatial scale. Grain size can be varied independently of the mixing parameter and controls the relative visual importance of fine texture and large color regions. The two rows of Figure~\ref{fig:cic_straight_curved_comparison} illustrate this effect at $t=0$, with the palette and integration parameters fixed within each comparison. The ratio between the grain size and the integration distance is particularly important: the effects of a filter depend on how many distinct grains it samples along its path.

\subsubsection{Effect of the Definition of Color Average}

\begin{figure}[htbp!]
\centering
\begin{subfigure}[b]{0.31\textwidth}
\centering
\paperimage[width=\linewidth]{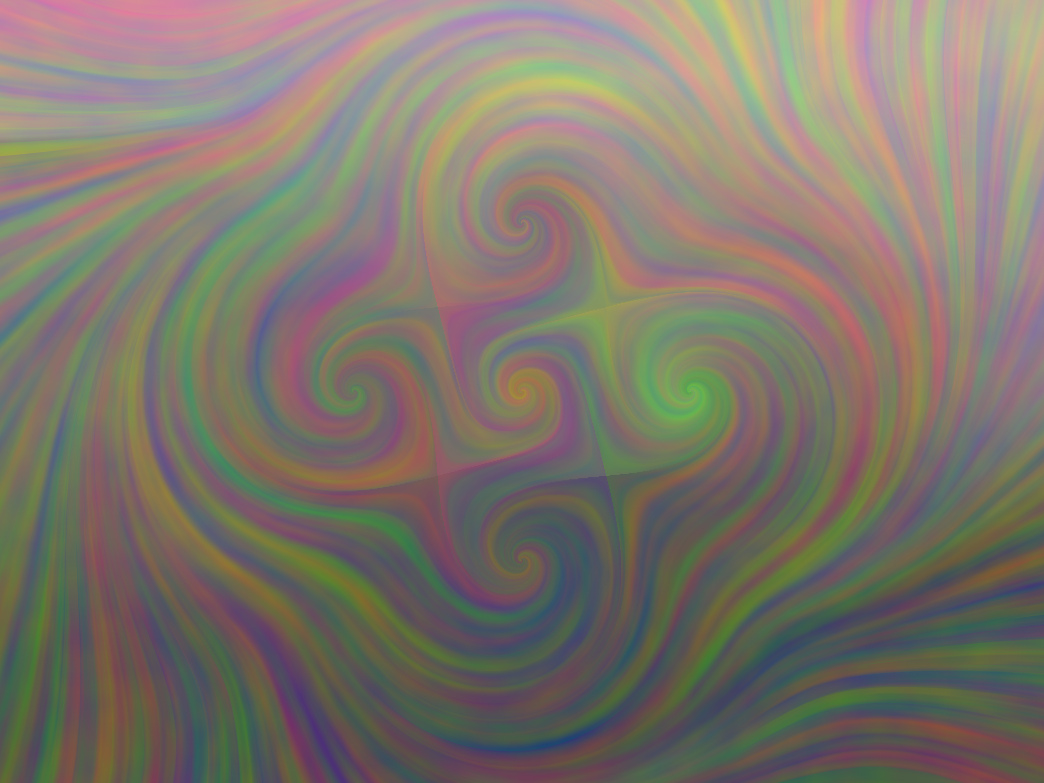}
\caption{RGB, $t=0.50$.}
\end{subfigure}\hfill
\begin{subfigure}[b]{0.31\textwidth}
\centering
\paperimage[width=\linewidth]{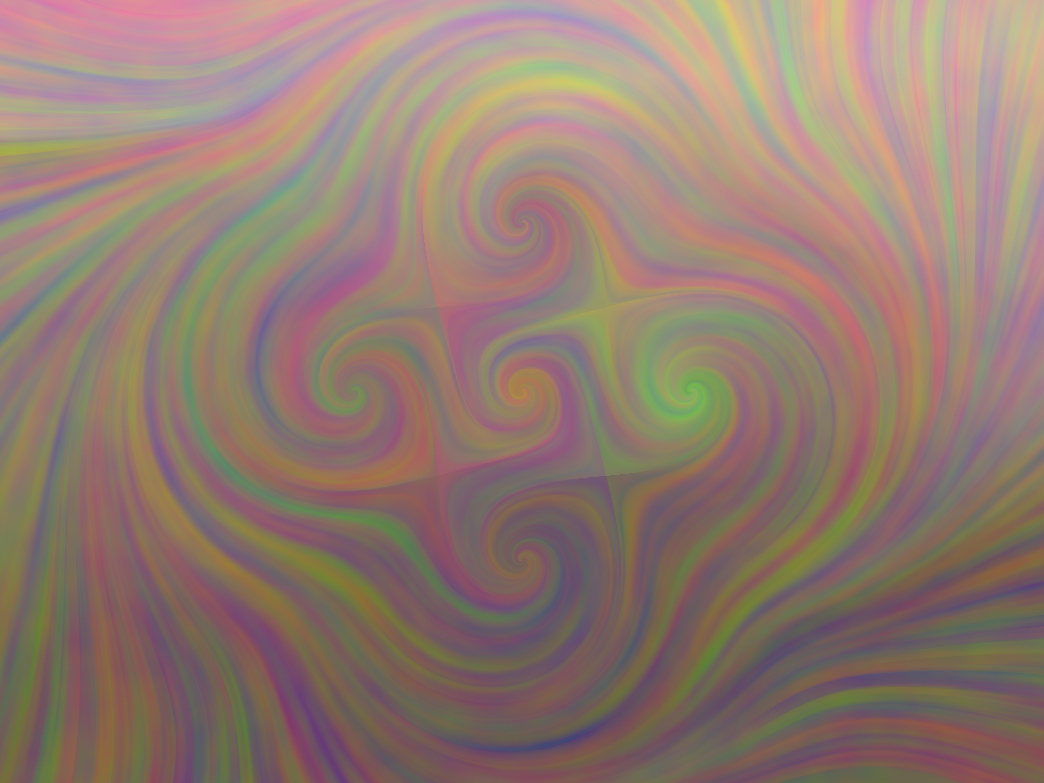}
\caption{Cartesian Lab, $t=0.50$.}
\end{subfigure}\hfill
\begin{subfigure}[b]{0.31\textwidth}
\centering
\paperimage[width=\linewidth]{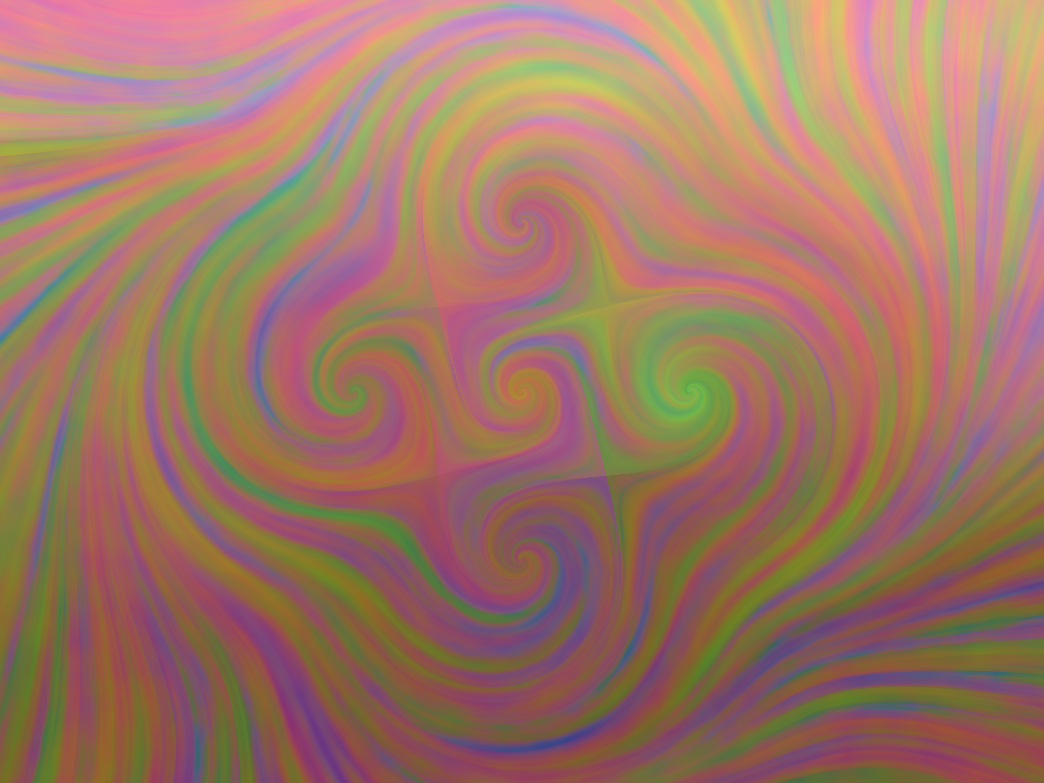}
\caption{Circular Lab, $t=0.50$.}
\end{subfigure}

\medskip
\begin{subfigure}[b]{0.31\textwidth}
\centering
\paperimage[width=\linewidth]{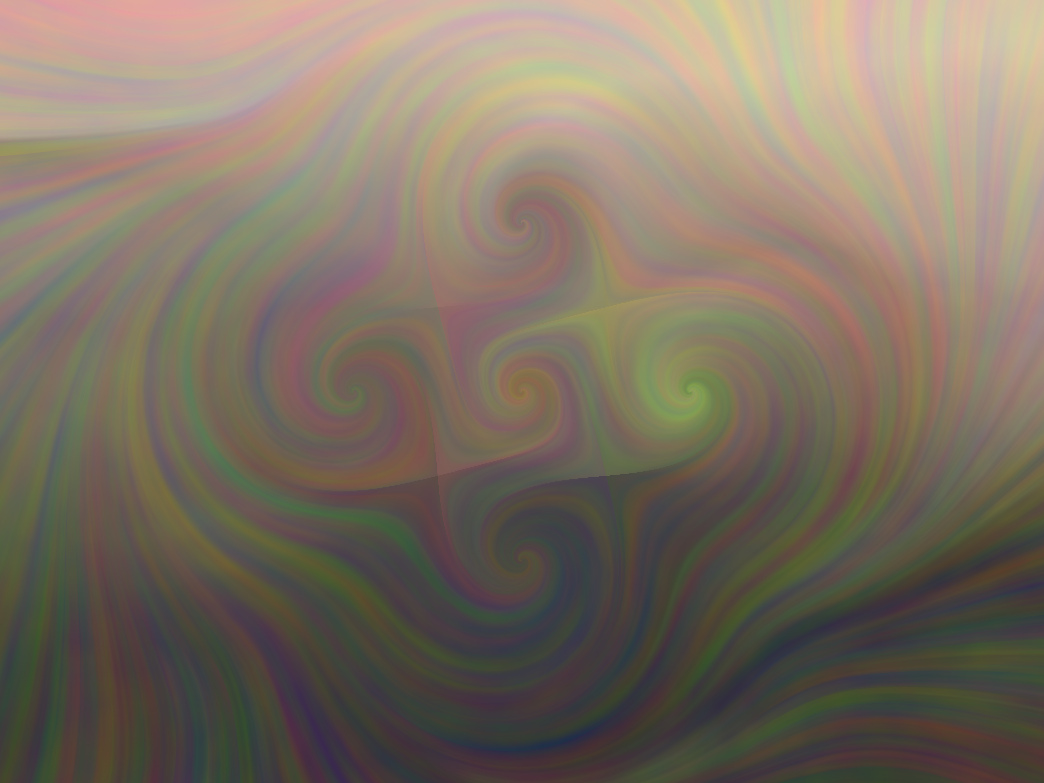}
\caption{RGB, $t=0.75$.}
\end{subfigure}\hfill
\begin{subfigure}[b]{0.31\textwidth}
\centering
\paperimage[width=\linewidth]{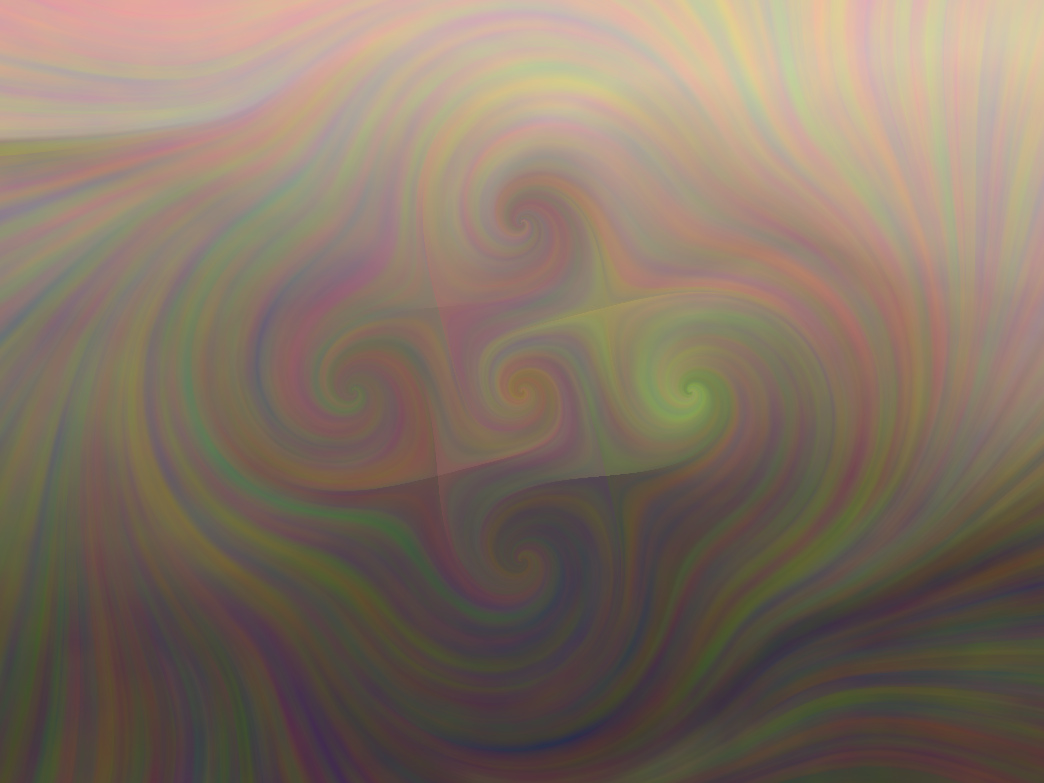}
\caption{Cartesian Lab, $t=0.75$.}
\end{subfigure}\hfill
\begin{subfigure}[b]{0.31\textwidth}
\centering
\paperimage[width=\linewidth]{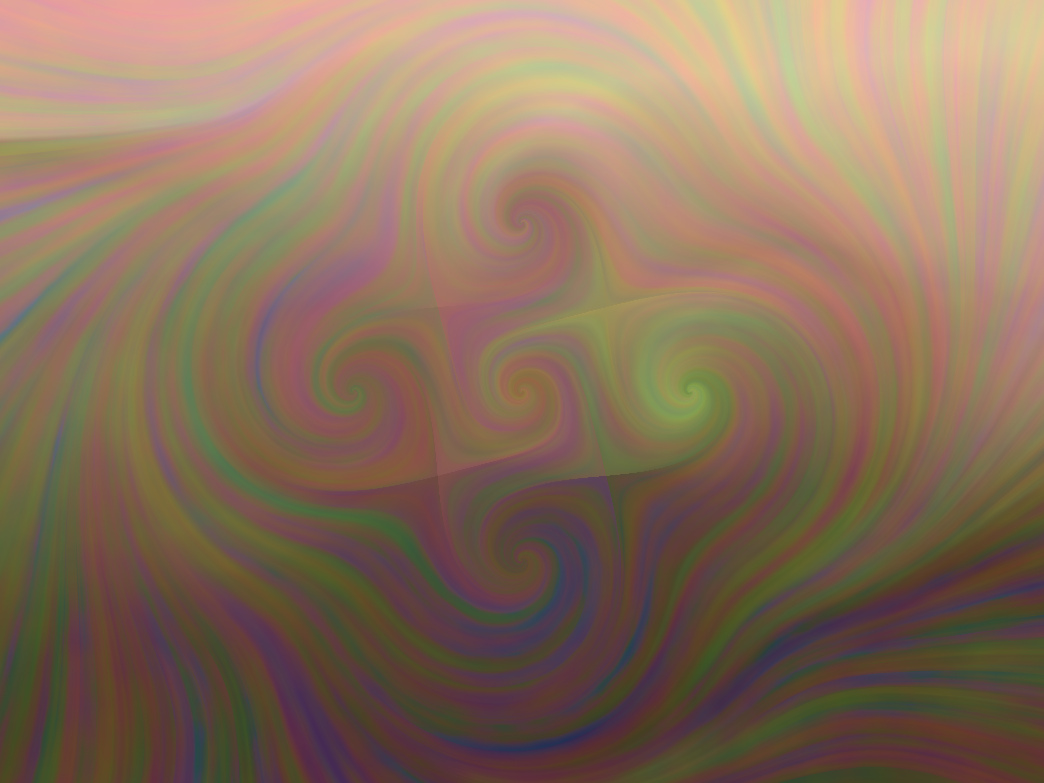}
\caption{Circular Lab, $t=0.75$.}
\end{subfigure}
\caption{Effect of RGB, Cartesian CIELAB, and circular CIELAB averaging (left to right) on convolution-based paintings with photograph contributions $t=0.50$ (top) and $t=0.75$ (bottom).}
\label{fig:cic_color_average}
\end{figure}

The arithmetic and circular averaging methods described in Section~\ref{sec:curved_integral_convolution} provide another independent artistic control. Figure~\ref{fig:cic_color_average} compares arithmetic RGB, Cartesian CIELAB, and circular CIELAB based on the method of \citet{akleman2023circular}. We retain the photograph, implicit function, field coefficients and orientation, RGB noise settings, palette, grain level, and integration parameters of Figure~\ref{fig:randomness_transition}. The two rows use $t=0.50$ and $0.75$, respectively. Only the definition of color average is varied across each row.

In palettes spanning different hue directions, Cartesian and coherence-attenuated circular averaging can yield different chroma even when their resultant hue directions agree. In these examples, circular CIELAB averaging produces more pronounced chromatic variations than Cartesian CIELAB averaging, consistent with its weaker attenuation of chroma under hue disagreement. The difference remains visible at both photograph contributions without changing the underlying convolution paths.

\subsection{Flow-Based Image Transformations}\label{sec:results_transformations}

Backward color transport provides a different interpretation of the
same ODE design framework. Rather than combining colors along an
integration path, the Ant Map samples the source image at the
backward-traced position corresponding to each output pixel.
Consequently, the designed field induces a spatial deformation
of the source image.

\begin{figure}[htbp!]
\centering
\begin{subfigure}[b]{0.31\textwidth}
\centering
\paperimage[width=\linewidth]{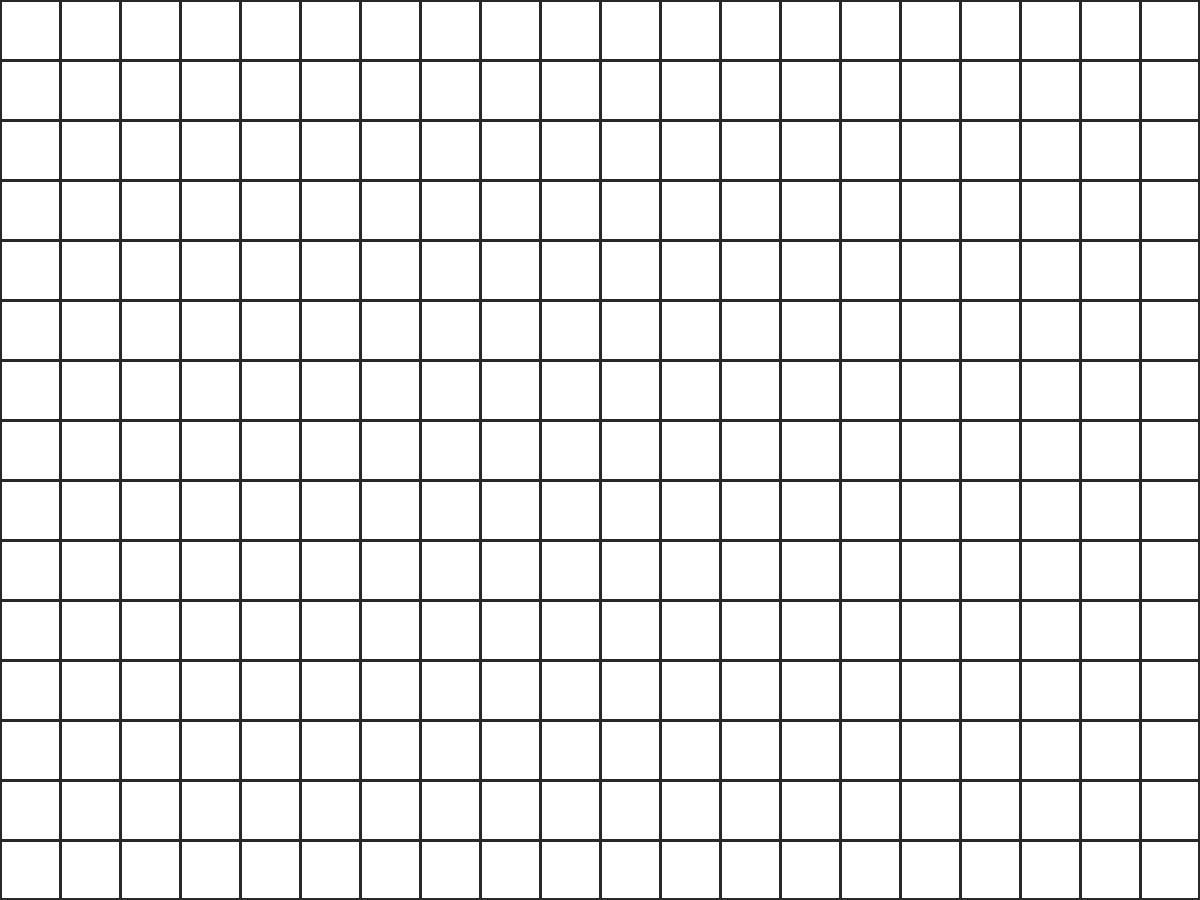}
\caption{Grid, $0\%$.}
\end{subfigure}\hfill
\begin{subfigure}[b]{0.31\textwidth}
\centering
\paperimage[width=\linewidth]{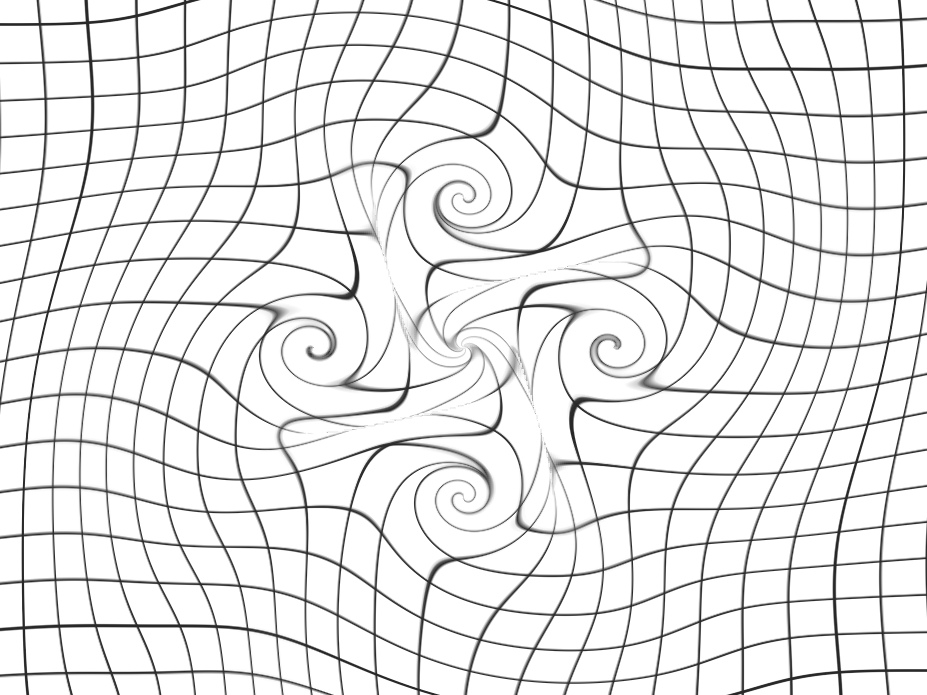}
\caption{Grid, $12.5\%$.}
\end{subfigure}\hfill
\begin{subfigure}[b]{0.31\textwidth}
\centering
\paperimage[width=\linewidth]{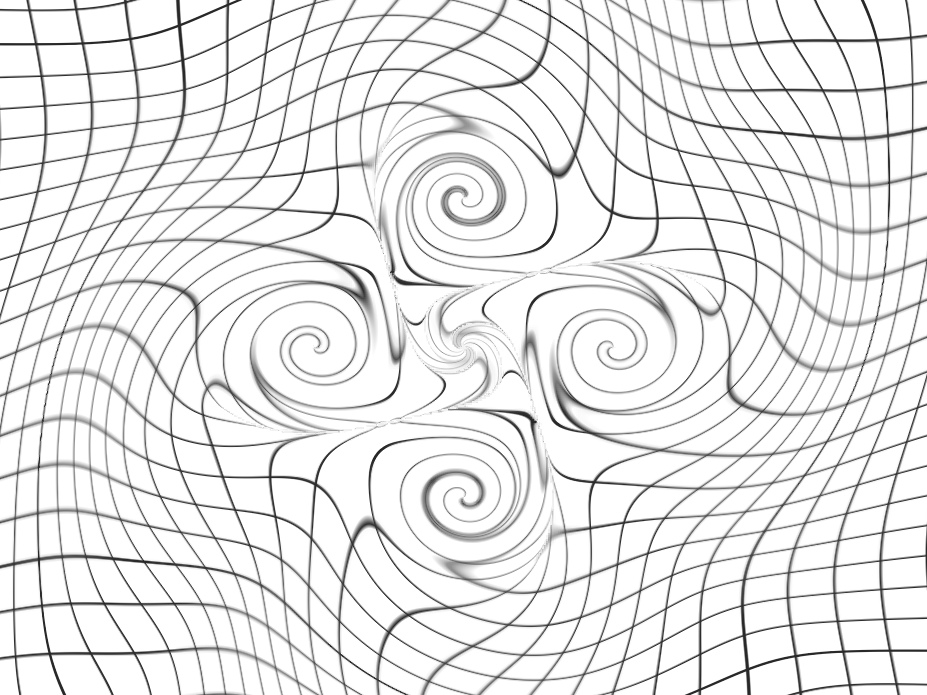}
\caption{Grid, $25\%$.}
\end{subfigure}

\medskip
\begin{subfigure}[b]{0.31\textwidth}
\centering
\paperimage[width=\linewidth]{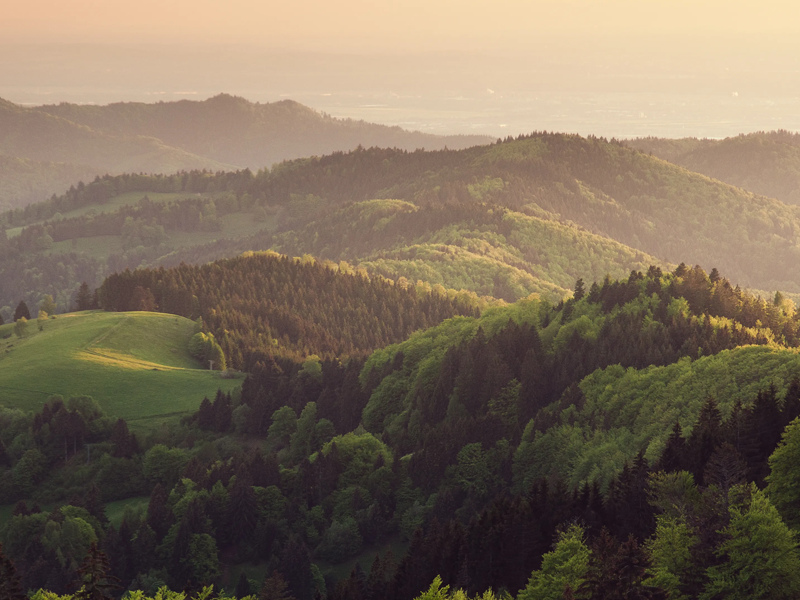}
\caption{Photograph, $0\%$.}
\end{subfigure}\hfill
\begin{subfigure}[b]{0.31\textwidth}
\centering
\paperimage[width=\linewidth]{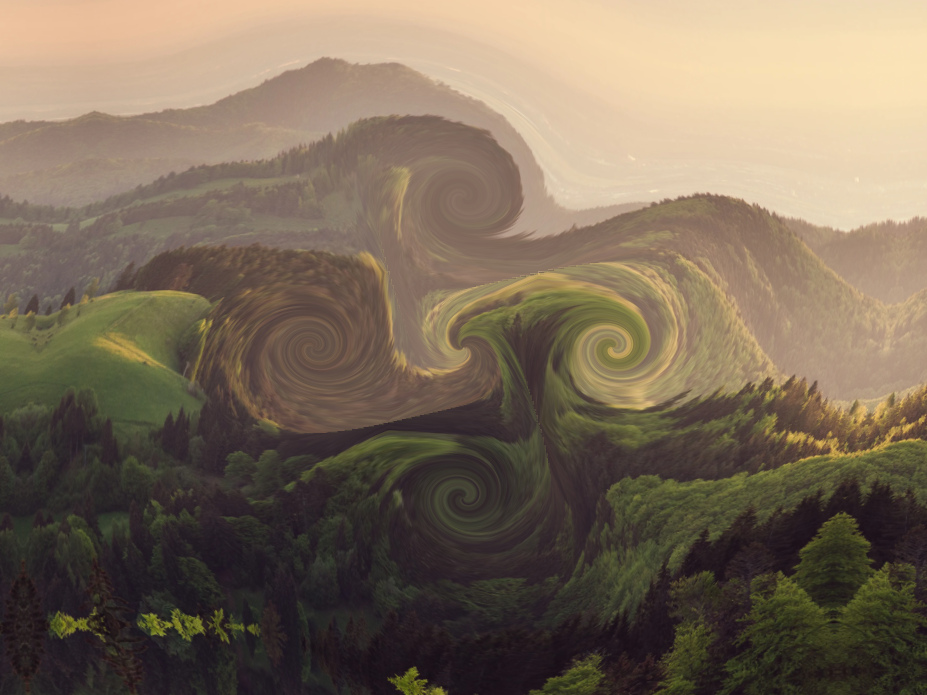}
\caption{Photograph, $12.5\%$.}
\end{subfigure}\hfill
\begin{subfigure}[b]{0.31\textwidth}
\centering
\paperimage[width=\linewidth]{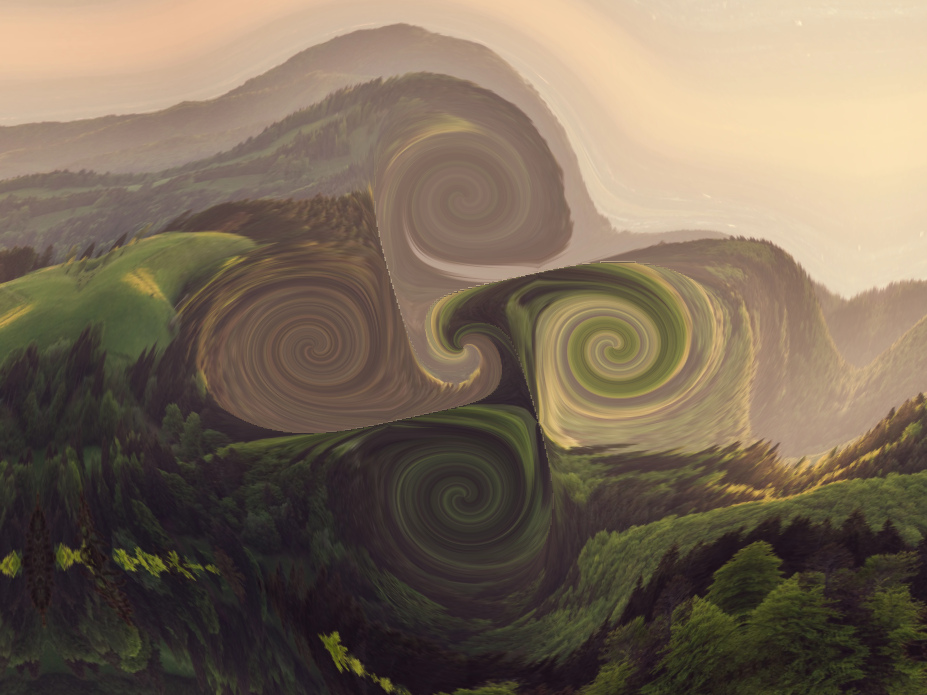}
\caption{Photograph, $25\%$.}
\end{subfigure}
\caption{Flow-based image transformations of a regular grid (top)
and a photograph (bottom) with increasing backward transfer distance
from left to right.}
\label{fig:transport}
\end{figure}

Figure~\ref{fig:transport} compares this operation on two sources:
a regular grid of $20\times15$ square cells and the photograph
in Figure~2. Both experiments use the smooth union of four circles
(Equation~\eqref{eq:four_circle_union}), $\alpha=-4$, and
$|\beta|=4$, with the same tangential orientation as in
Figure~\ref{fig:randomness_transition}. The backward transfer
distance is varied from $0\%$ to $12.5\%$ and $25\%$, with
the same integration settings in both rows. No random color
generation or convolution-based color averaging is applied.

The grid reveals how the designed field bends, stretches, and
compresses the source geometry. Increasing the transfer distance
produces progressively stronger spiral deformations, with fine
grid features becoming difficult to resolve in highly compressed
regions. The photograph exhibits analogous changes in the
organization of its features, illustrating the artistic potential
of flow-based image transformation. Unlike the convolution-based
paintings, these results retain spatially deformed source details
rather than averages of colors along entire paths.

\subsection{Evaluation of Vector Field Visualization Methods}
\label{sec:results_visualization_tests}

\begin{figure}[htbp!]
\centering
\begin{subfigure}[b]{0.31\textwidth}
\centering
\paperimage[width=\linewidth]{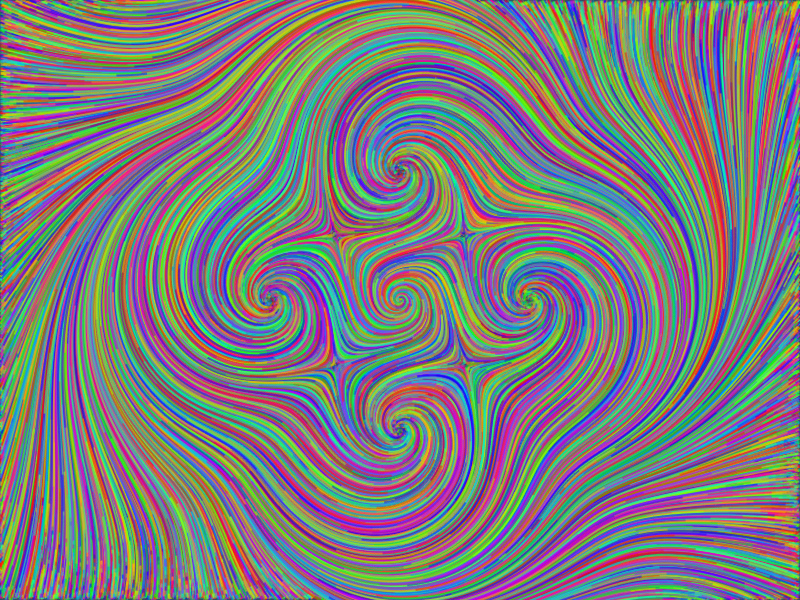}
\caption{Trajectories, field A.}
\end{subfigure}\hfill
\begin{subfigure}[b]{0.31\textwidth}
\centering
\paperimage[width=\linewidth]{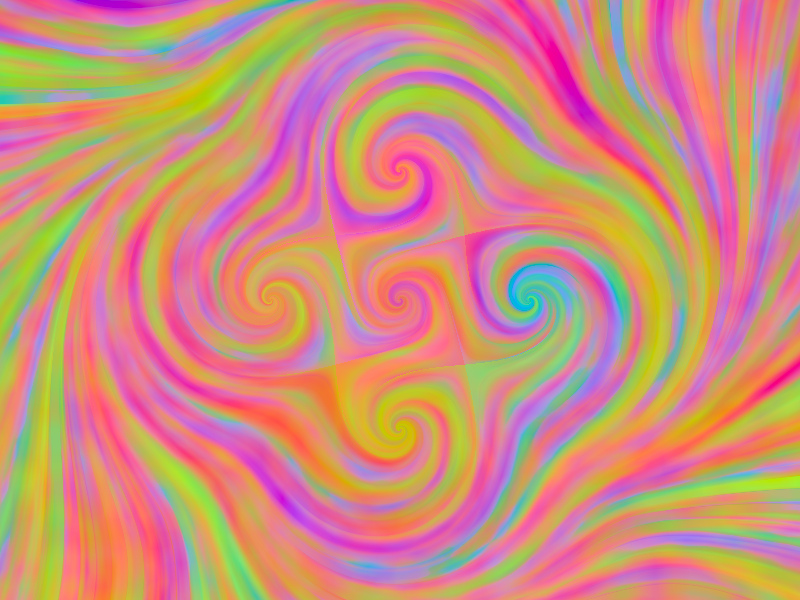}
\caption{CIC, field A.}
\end{subfigure}\hfill
\begin{subfigure}[b]{0.31\textwidth}
\centering
\paperimage[width=\linewidth]{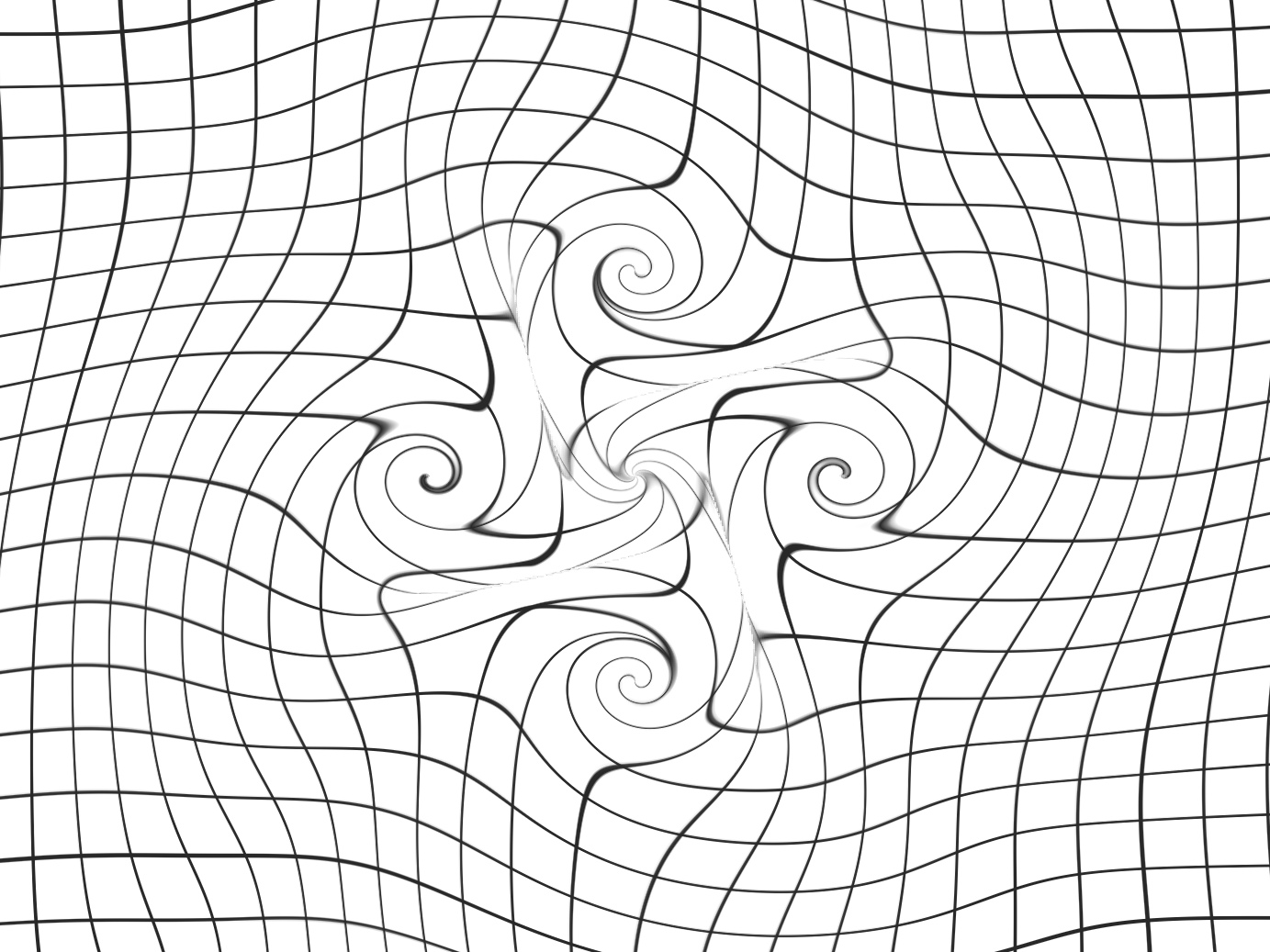}
\caption{Ant Map, field A.}
\end{subfigure}

\medskip
\begin{subfigure}[b]{0.31\textwidth}
\centering
\paperimage[width=\linewidth]{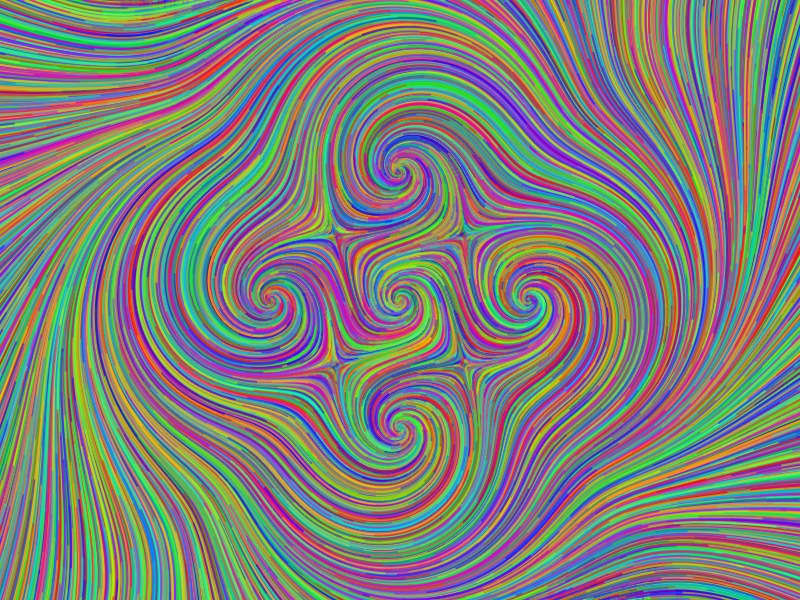}
\caption{Trajectories, field B.}
\end{subfigure}\hfill
\begin{subfigure}[b]{0.31\textwidth}
\centering
\paperimage[width=\linewidth]{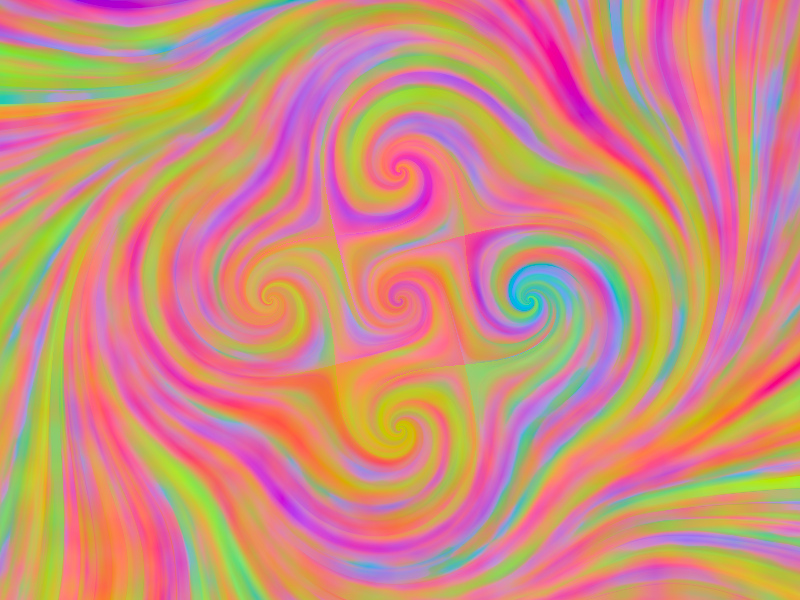}
\caption{CIC, field B.}
\end{subfigure}\hfill
\begin{subfigure}[b]{0.31\textwidth}
\centering
\paperimage[width=\linewidth]{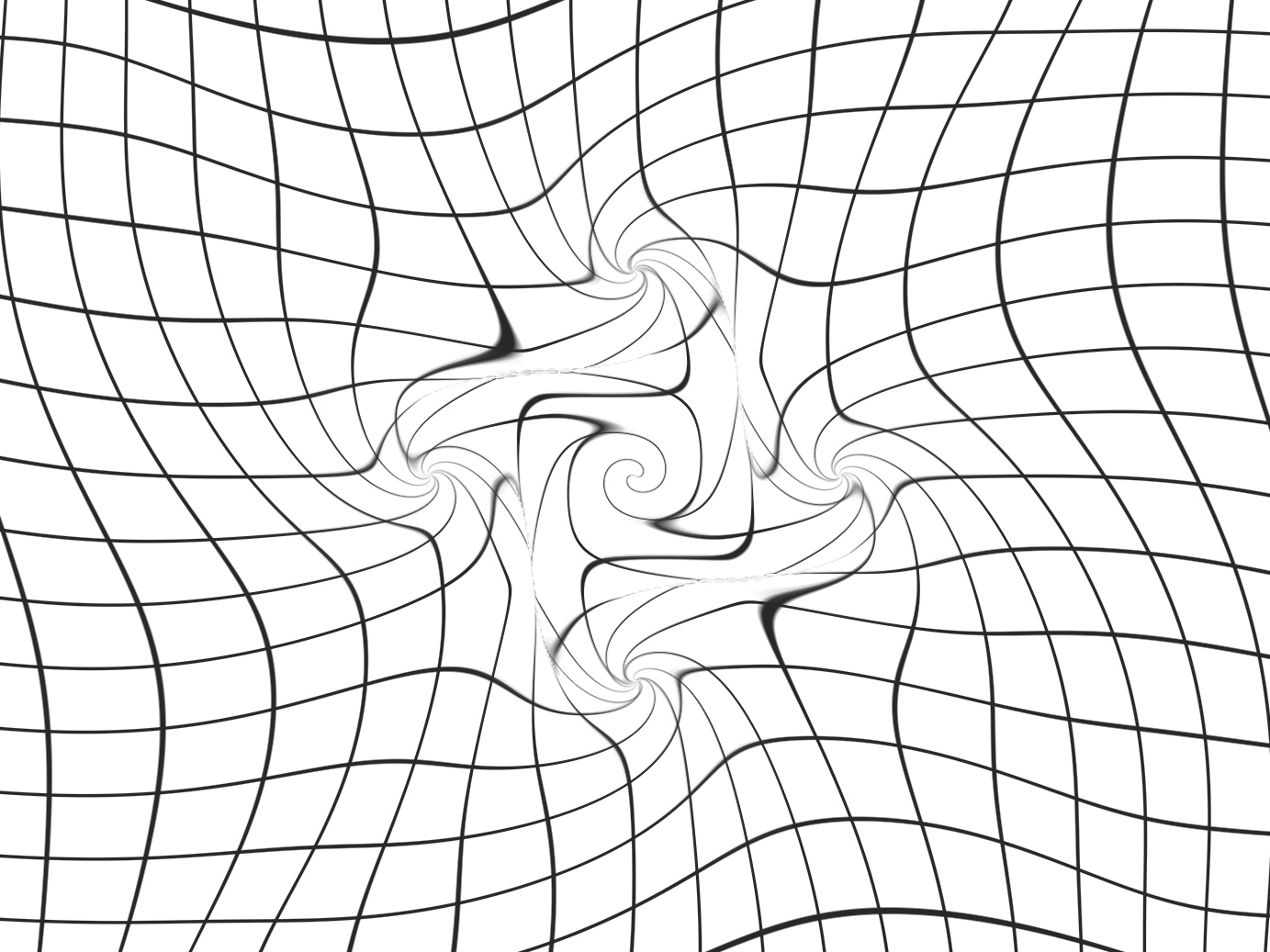}
\caption{Ant Map, field B.}
\end{subfigure}
\caption{Sensitivity of three visualization methods to complete
vector field reversal: field A, $(\alpha,\beta)=(-4,+4)$ (top);
field B, $(+4,-4)$ (bottom).}
\label{fig:benchmark}
\end{figure}

Geometrically designed vector fields provide controlled test cases
for comparing visualization methods because the underlying implicit
geometry and qualitative flow behavior can be prescribed. In
Figure~\ref{fig:benchmark}, we use the smooth union of four circles
(Equation~\eqref{eq:four_circle_union}) to examine the effect of
reversing an entire vector field. The first row uses
$(\alpha,\beta)=(-4,+4)$, whereas the second uses
$(\alpha,\beta)=(+4,-4)$. Thus the second vector field is the
negative of the first: the geometric paths of the integral curves
are unchanged, but the direction of motion along them is reversed.

We compare static trajectory-based illustrations, symmetric curved
integral convolution (CIC), and backward color transport (Ant Map).
Within each method, the rendering and integration settings are
held fixed while the two coefficients are reversed.
For CIC, we use the same randomized color texture in both images,
with no photograph contribution ($t=0$), RGB noise generation, nine
equally spaced palette hues with a phase of $45^\circ$, noise grain level $g=4$ ($16\times16$ pixels), cyclical
CIELAB averaging~\citep{akleman2023circular}, 100 integration steps
per direction, and an absolute integration distance setting of
$12.5\%$ of the image width. The Ant Map uses the same regular
grid as Figure~\ref{fig:transport} and a backward transfer
distance of $12.5\%$.

The trajectory-based illustrations in the first column reveal
essentially the same underlying flow geometry under reversal,
although individual colored strokes and their coverage may differ.
Without directional markers or temporal information, these
static trajectories do not explicitly indicate the direction of
motion. The two CIC images in the middle column are visually
indistinguishable. This agrees with the expected invariance of
symmetric convolution under complete vector field reversal.
For a flow map $\Phi_{\mathbf{V}}^s$ of a vector field
$\mathbf{V}$, wherever the flow is defined in both directions,
\[
\Phi_{-\mathbf{V}}^s(\mathbf{x})
=\Phi_{\mathbf{V}}^{-s}(\mathbf{x}).
\]
Consequently, reversal exchanges the forward and backward
samples of a symmetric convolution without changing their
collection. An order-independent color average with symmetric
sample weights therefore yields the same result in the ideal
formulation.

In contrast, the Ant Map images in the right column show
distinct grid deformations. Backward color transport samples
one end of a traced path rather than averaging samples on both
sides of a point. Reversing the field changes this source
location and hence the resulting deformation. This comparison
demonstrates that symmetric CIC and static trajectory
illustrations communicate unoriented flow geometry, while
backward color transport is sensitive to flow reversal.
These complementary properties suggest the usefulness of
geometrically designed fields as benchmarks for visualization
methods.

\section{Discussion and Conclusion}\label{sec:discussion}

Our experiments demonstrate how a common mathematical construction can support substantially different visual computing applications. We discuss the implications of these results for geometric control and artistic image synthesis, followed by the limitations of the present approach and possible directions for future research.

\subsection{Geometric Control of Vector Fields}

The principal motivation of this work is to make the design of vector fields more accessible by treating geometry as an input to the design process. In many applications, a differential equation is given and the objective is to understand the resulting behavior. In our approach, we reverse the order: we first specify a desired geometric structure and then construct an ordinary differential equation whose trajectories exhibit prescribed qualitative behavior relative to that structure. The implicit representation provides a common interface between these two aspects of the design problem.

An important feature of the current software suite is that users are not restricted to a collection of predetermined equations. They can directly enter their own implicit functions, and the software automatically computes the associated normal and tangent components and constructs the corresponding ordinary differential equation. The user does not need to derive the two component equations separately. By controlling the signs and magnitudes of the coefficients, the same implicit function can produce attracting, repelling, circulating, or stationary behaviors. This gives the designer a considerable degree of control over the intended spatial organization of the field, particularly in regular neighborhoods of the prescribed curves.

There is, however, an important distinction between designing a zero contour and designing an implicit function. As discussed in Section~\ref{sec:theory}, different functions with identical zero contours can yield different vector magnitudes and different balances of normal and tangential motion. Thus, beyond choosing the shape of a curve, the designer may also choose how the implicit function varies across the surrounding space. This additional freedom is potentially useful for creating different artistic effects without changing the primary geometric structure.

\subsection{Artistic Potential of Flow Visualization}

A second motivation of this work is to investigate the artistic possibilities of techniques developed primarily for the visualization of vector fields. When a spatially randomized image is filtered along a vector field, correlations between samples can reveal the geometric structure of the flow. If the underlying field is itself designed, rather than obtained from a preexisting simulation or measurement, the resulting visual structure can also be designed intentionally.

In particular, the convolution-based method suggests that scientific visualization and artistic image synthesis can be regarded as different uses of a common computational framework. A sufficiently varied random color texture can make the geometry of a field visible. Reducing the contribution of this randomized texture and increasing that of a source photograph introduces recognizable image information. Intermediate combinations provide a design space in which flow-aligned visual patterns can coexist with the structure of an existing image. The amount of randomness, the choice of palette, the spatial scale of the noise, and the definition of the color average become artistic parameters in addition to the implicit geometry of the vector field.

The four applications also demonstrate why it is useful to separate the construction of a field from its computational interpretation. Moving brushes can carry and deposit colors along trajectories; convolution combines colors encountered along forward and backward paths; and backward color transport uses the endpoint of an integration path to determine a spatial image transformation. These operations use the same geometric construction but do not produce equivalent images. The designer can therefore use a common representation to explore different modes of artistic image synthesis, transformation, and visualization.

\subsection{Limitations and Future Work}

Although the current software suite provides considerable flexibility, there are several opportunities to improve both its accessibility and expressive potential. These include alternative ways of specifying implicit geometry, additional controls over the flow, and improvements in numerical accuracy and visualization capabilities

\subsubsection{From Direct Equation Editing to Visual Shape Design}

For users familiar with mathematical expressions, the existing equation editor is a powerful way to design new vector fields. For artists and designers, however, drawing a desired shape may be substantially more intuitive than writing a function whose zero set represents that shape. We therefore envision three complementary ways of specifying implicit geometry: directly entering a mathematical expression, drawing a shape that is automatically converted into an implicit function, and selecting or extracting a shape from an existing image. The first is already available in the current Implicit Painting suite; the other two are intended to be integrated in future versions.

\paragraph{Implicit functions from user-drawn polygons.}
Our immediate objective is to allow users to draw and interactively edit arbitrary simple polygons and use their boundaries as prescribed geometric structures for the flow. This extension can build on our earlier work on functional construction of implicit shapes and the existing interactive implicit-modeling software \citep{AklemanChen1999ConstantTime,AklemanConstantTimeSoftware}. With an appropriate sign convention, a convex polygon can be represented through a maximum of affine functions associated with its edges. More general simple polygons can be represented using suitable hierarchical minimum and maximum operations. Such a representation should be chosen to reproduce the intended boundary, rather than merely the desired nonpositive sublevel set: redundant internal zero contours can otherwise introduce unintended features into the generated vector field.

These operations are already available in our related implicit-modeling applications. Instead of developing a separate method for constructing differential equations from drawn shapes, we plan to integrate the existing shape-to-function construction with the Implicit Painting suite. Once the user draws or edits a polygon, the resulting implicit function can be substituted into Equation~\eqref{eq:ode} to create the corresponding vector field automatically. The attraction or repulsion of the curve and the direction of circulation can then be selected independently of its geometry, just as in the current equation-based interface.

Exact minimum and maximum operations can introduce nondifferentiable locations. For a user who prefers rounded contours and smoother motion, we can provide approximate functional operations as alternative representations. In particular, our recent H\"older--Minkowski construction \citep{YildizEtAl2027HolderMinkowski,AklemanHolderMinkowskiSoftware} provides a mechanism for continuously varying the functional combination of implicit primitives. This would give the user control over both the geometry of the drawn shape and the regularity of the associated field. Smooth approximations need not preserve the exact polygonal boundary, and the resulting zero contours and critical points should be displayed so that their influence on the flow can be assessed.

A natural further extension is to incorporate editable spline-based and ray-polynomial models from our existing implicit-modeling applications \citep{AklemanRayPolynomialSoftware}. In this manner, users could move between direct mathematical specification and indirect, more visual specification of the same underlying scalar function.

\paragraph{Implicit functions from shapes in images.}
A third design method is to use geometric information from the source image itself. For example, users may wish to make the boundary of a face, a tree, a building, or some other depicted object an attracting or repelling curve. Image segmentation or interactive region selection could provide a mask for the desired feature, from which an implicit representation could be constructed. This can be achieved, for example, by extracting and approximating the boundary with a polygonal or spline-based model, or by constructing a suitably regularized signed-distance field from the selected region.

The extraction of geometric features need not be entirely automatic. An artist may wish to select, edit, combine, or disregard shapes detected in an image. This would allow the artist to determine which features should organize the trajectories and which should remain largely unaffected by the flow. In this approach, the source image may supply both color information and geometric information, while the two remain conceptually distinct. One could preserve selected visual features by designing flows that follow their boundaries, or deliberately transform them by choosing different normal and tangential behaviors. The extracted geometry would become an editable input to the same differential-equation construction, rather than an irreversible constraint on the final artwork.

\subsubsection{Additional Controls over the Flow}

\paragraph{Spatially varying coefficients and independently controlled contours.}
An additional design possibility is to allow different parts of an image to exhibit different qualitative behaviors. The current formulation uses global normal and tangential coefficients. These could be extended to spatially varying functions $\alpha(\mathbf{x})$ and $\beta(\mathbf{x})$, permitting local control of the strength and direction of motion. For a fixed differentiable implicit function, the energy identity retains the same pointwise form,
\begin{equation}
 \frac{d}{dt}\frac{f(\mathbf{x}(t))^2}{2}
 =\alpha(\mathbf{x}(t)) f(\mathbf{x}(t))^2
 \|\nabla f(\mathbf{x}(t))\|^2.
 \label{eq:spatially_varying_energy}
\end{equation}
The normal coefficient could therefore be chosen to produce local attraction or repulsion, independently of the tangential coefficient. Similarly, different connected components of a collection of implicit curves could be assigned different behaviors in their neighborhoods. This would allow the artist, for instance, to choose a clockwise attracting flow around one feature and a counterclockwise repelling flow around another. Appropriate smooth transitions between the coefficient regions would be necessary, and points where the coefficients or gradient vanish could introduce additional equilibria. Such a construction would extend the current global classification to spatially organized combinations of behaviors.

\paragraph{Time-dependent geometry and animation.}
The existing approach also suggests an extension to animated implicit shapes. Instead of treating the implicit function and its coefficients as fixed throughout the integration, we could vary the coefficients over time or interpolate between a family of implicit models. This would permit the artist to design how a flow and its associated artwork evolve, rather than simply animate particles in a fixed field. In the case of an explicitly time-dependent implicit function $f(\mathbf{x},t)$, the analysis must account for $\partial f/\partial t$; the original normal--tangent construction alone does not guarantee that the moving zero contour is invariant. Studying such time-dependent constructions is therefore a further mathematical as well as computational research problem.

\subsubsection{Numerical Limitations and Visualization Benchmarks}

The present framework provides local geometric control, but does not guarantee the absence of additional equilibria, singularities, or complicated behavior away from the prescribed contours. In particular, critical points of the implicit function are stationary in the original formulation, even when they are not on the target zero contour. Piecewise implicit functions can be nondifferentiable, and signed-distance representations may contain nonsmooth locations away from the boundary. Certain artistic rendering methods use numerical fallbacks near stationary points, which should be distinguished from the behavior of the underlying ODE.

There are also practical limitations arising from the use of discrete integration and image sampling. Large vector magnitudes, coarse integration steps, long trajectories, image boundaries, and pixel resolution can affect the quality of a rendered result. Absolute-length and relative-length stepping have different interpretations and can lead to different visual results. The use of higher-order or adaptive integration, together with consistent coordinate conventions across the applications, could improve accuracy where this is important. In backward color transport, even when the exact mathematical flow is invertible, the associated transformation of a discrete image need not be exactly reversible.

The design framework could also be used to construct a more extensive collection of reproducible test fields for vector visualization. Such a collection could include regular closed contours, multiple components, composite curves, and singular examples. The prescribed local normal and tangential behaviors, the implicit function, and the numerical rendering parameters could be documented together. In particular, reversing both coefficients offers a controlled way to compare visualization methods that reveal only streamline geometry with methods that communicate the orientation of motion. The ability to generate many such related cases may be useful for developing and testing new visual representations, independently of the artistic applications.

Finally, extending the design workflow to higher-dimensional implicit models is a longer-term possibility, building on our earlier work on three-dimensional implicit painting. For a regular implicit surface in three dimensions, a normal direction is available from the gradient, but the tangent plane does not specify a unique tangential direction. Additional geometric or directional information would therefore be needed to generalize the present two-dimensional circulation controls.

\subsection{Conclusion}

We have revisited the construction of ordinary differential equations from implicit functions from the perspective of vector field design. By organizing the normal and tangential components into explicitly controlled qualitative behaviors, including the zero cases, we make the geometric structure of a field an accessible design parameter. The goal is not merely to visualize a given differential equation, but to construct one whose behavior serves a chosen geometric or artistic purpose.

The Implicit Painting suite uses this common construction for trajectory visualization, abstract and photograph-based painting, curved integral convolution, and flow-based image transformations. The combination of controlled geometry and controlled color randomness provides a particularly interesting connection between vector field visualization and artistic image synthesis. More generally, the separation of implicit geometry, dynamics, and rendering makes it possible for these aspects of the image-generation process to be modified independently.

We intend to extend the suite beyond direct equation editing by connecting it to our existing interactive implicit-modeling applications and by incorporating shape extraction from images. This will enable users to specify the desired geometry mathematically, draw it interactively, or derive it from an existing image. In all of these cases, the construction of the corresponding differential equation can remain largely automatic, leaving the designer free to concentrate on the geometric organization and artistic appearance of the final result.

\section*{Disclosure of AI Assistance}

Generative AI tools (ChatGPT) were used throughout the preparation of 
this manuscript and the collaborative development of the interactive 
software suite and its accompanying website. The software was developed 
through an iterative process in which the author specified the 
mathematical formulations, functional requirements, computational 
methods, interface preferences, and intended artistic behaviors. 
ChatGPT assisted in generating, modifying, documenting, and debugging 
the code, while the author interactively tested the implementations, 
identified problems, evaluated the visual results, and directed 
successive revisions.

ChatGPT also assisted in organizing, drafting, and editing the 
manuscript and in designing comparative experiments. Selected 
illustrative source images in the supplementary material were generated 
using AI image-generation tools; the corresponding experimental 
outputs were produced using the Implicit Painting software.

The fundamental research concepts, geometric design objectives, 
mathematical framework, and artistic direction originate from the 
author's research. The author is responsible for verifying the 
mathematical and computational claims, interpreting the experimental 
results, and ensuring the accuracy and integrity of the final work.

\bibliographystyle{plainnat}
\bibliography{references}

\clearpage
    \begin{center}
        {\LARGE\bfseries Supplementary Material\par}
        \vspace{0.5em}
        {\Large\bfseries
        Implicit Painting: Geometric Design of Two-Dimensional Vector Fields for Artistic Image Synthesis and Visualization
        \par}
    \end{center}
    \vspace{1em}

\setcounter{section}{0}
\setcounter{figure}{0}
\setcounter{table}{0}
\setcounter{equation}{0}

\renewcommand{\thesection}{S\arabic{section}}
\renewcommand{\thefigure}{S\arabic{figure}}
\renewcommand{\thetable}{S\arabic{table}}
\renewcommand{\theequation}{S\arabic{equation}}

\section{Additional Vector Fields and Artistic Examples}
\label{sec:extended_gallery}

The examples in the main paper concentrate on relatively few implicit
geometries and one source photograph so that individual geometric and
color parameters can be varied in controlled comparisons. Here we extend
the gallery in two directions: polygonal implicit curves with nonsmooth
boundaries and alternative source images with different spatial and
chromatic organizations.


\providecommand{\suppgalleryimage}[1]{%
  \IfFileExists{#1}{\paperimage[width=\linewidth]{#1}}{%
    \fbox{\parbox[c][0.60\linewidth][c]{0.89\linewidth}{%
      \centering\small Planned image\\[0.4em]
      \scriptsize\texttt{\detokenize{#1}}}}}}

\subsection{Polygonal Implicit Geometry}

The triangle and square presets illustrate a different kind of
geometric control from the smooth implicit curves considered in the
main paper. The presets are represented by the maximum of affine
functions associated with the polygon edges:
\begin{align}
f_{\triangle}(x,y)
&=\max\bigl(-y-0.78,\,
0.866x+0.5y-0.7,\,
-0.866x+0.5y-0.7\bigr),\\
f_{\square}(x,y)
&=\max\bigl(x-0.72,\,-x-0.72,\,
y-0.72,\,-y-0.72\bigr).
\end{align}
Both functions are negative inside their corresponding polygons.
Unlike smooth regular functions, these piecewise-affine functions
are not differentiable at locations where the active affine
function changes. They therefore provide examples of the visual
behavior obtained when the numerical implementations encounter
switching locations in the implicit function.

\begin{figure}[htbp!]
\centering
\begin{subfigure}[b]{0.31\textwidth}
\centering
\suppgalleryimage{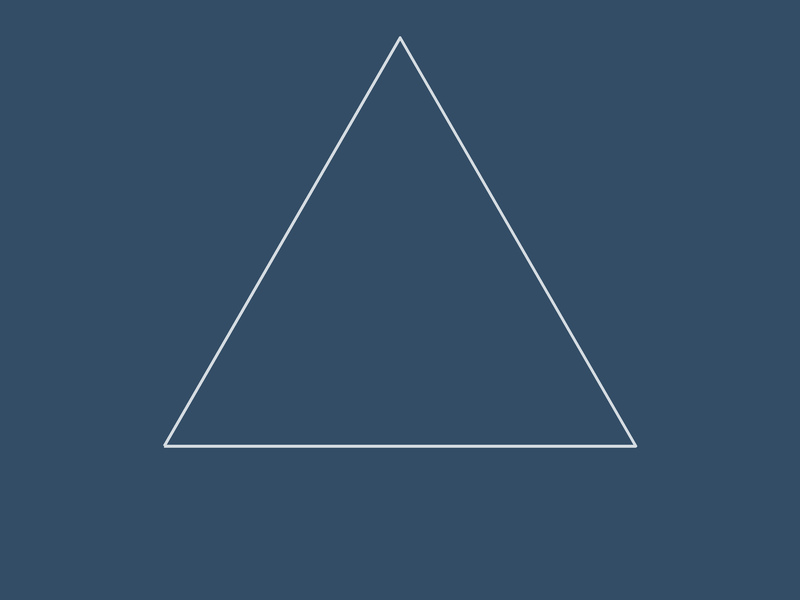}
\caption{Triangle.}
\end{subfigure}\hfill
\begin{subfigure}[b]{0.31\textwidth}
\centering
\suppgalleryimage{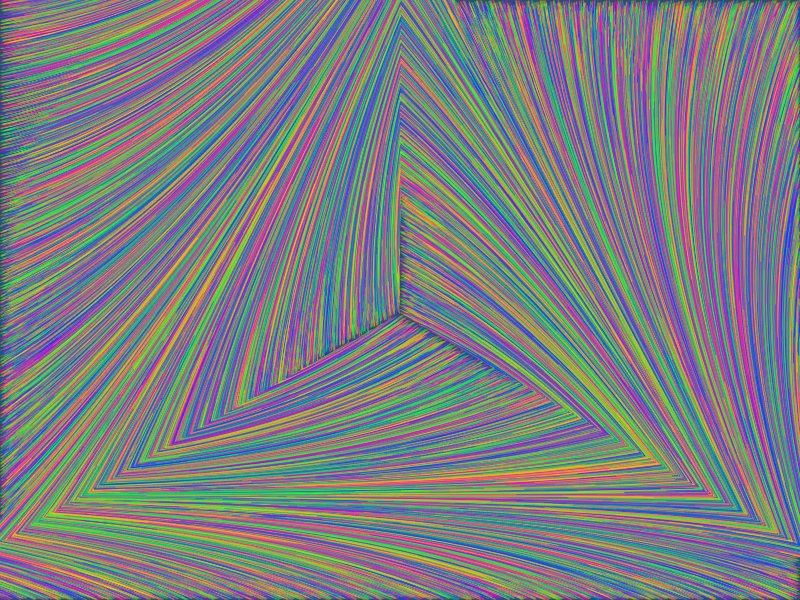}
\caption{Triangle trajectories.}
\end{subfigure}\hfill
\begin{subfigure}[b]{0.31\textwidth}
\centering
\suppgalleryimage{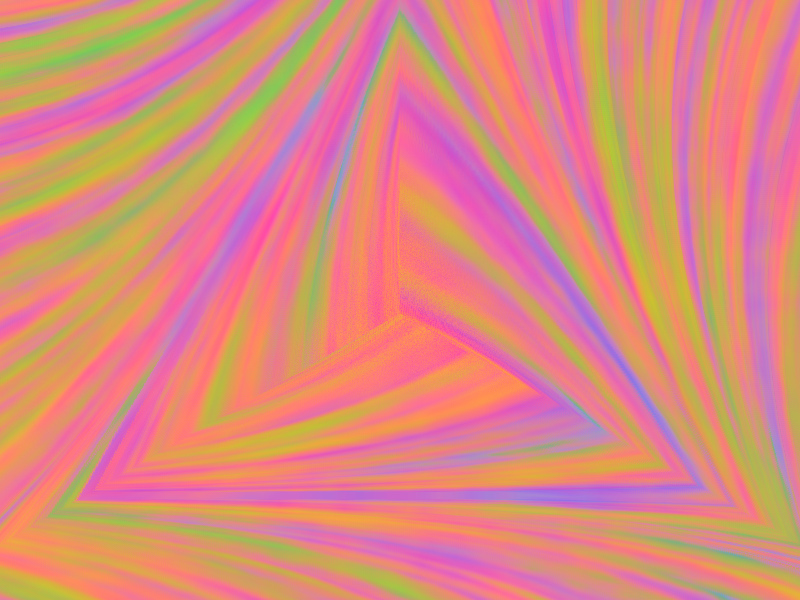}
\caption{Triangle CIC.}
\end{subfigure}

\medskip
\begin{subfigure}[b]{0.31\textwidth}
\centering
\suppgalleryimage{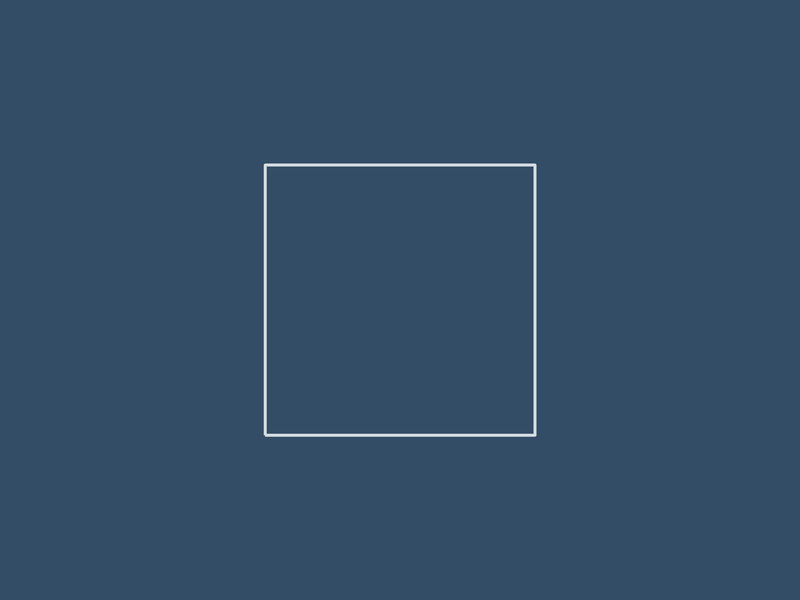}
\caption{Square.}
\end{subfigure}\hfill
\begin{subfigure}[b]{0.31\textwidth}
\centering
\suppgalleryimage{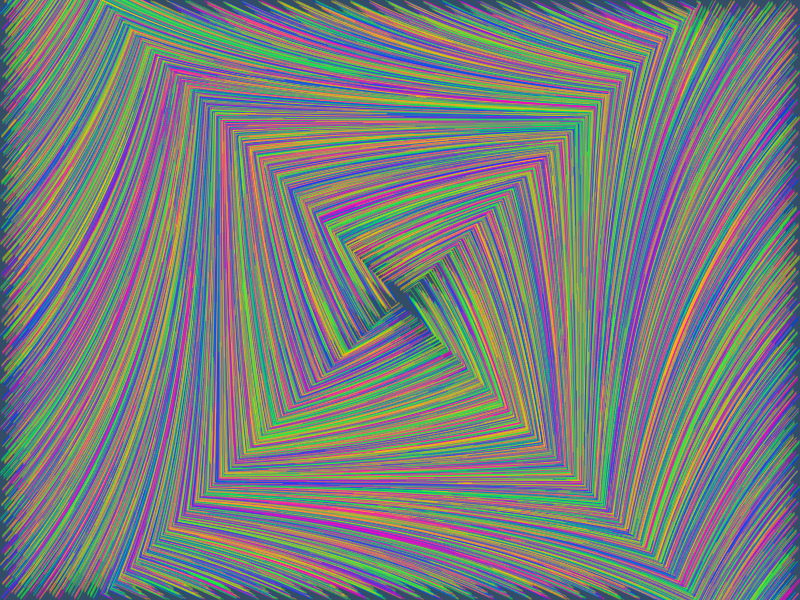}
\caption{Square trajectories.}
\end{subfigure}\hfill
\begin{subfigure}[b]{0.31\textwidth}
\centering
\suppgalleryimage{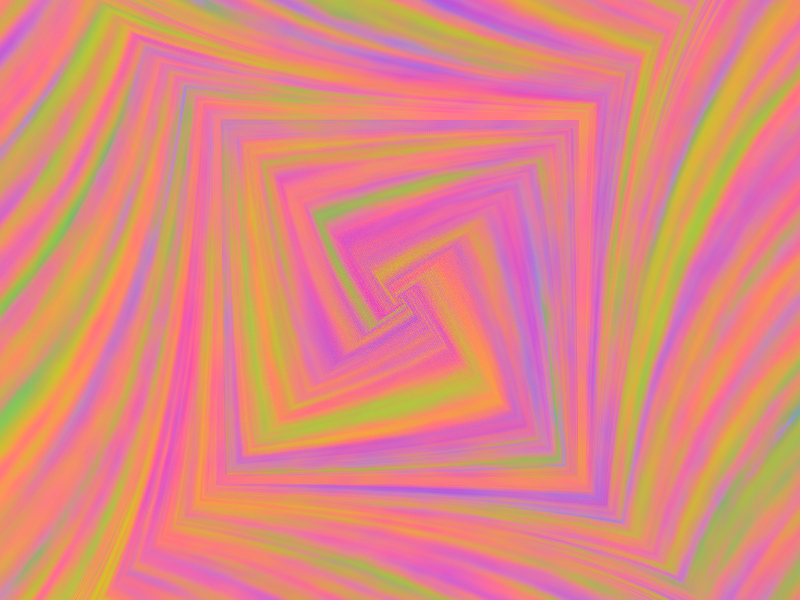}
\caption{Square CIC.}
\end{subfigure}
\caption{Polygonal implicit geometries (left), corresponding trajectories (middle), and noise-based convolution images (right).}
\label{fig:gallery}
\end{figure}

Figure~\ref{fig:gallery} compares the zero contours,
static trajectory illustrations, and noise-based curved integral
convolution for the two sets of implicit geometries. We used the same field coefficients, $\alpha=-4$ and $|\beta|=4$, with fixed
tangential orientation in both rows. For the trajectories, retain
the settings of Figure~\ref{fig:fields}: 700 randomly seeded
trajectories, up to 80 integration steps, a fixed step distance of
2 pixels, and a hue of $45^\circ$. For CIC, use $t=0$, RGB noise
generation, nine equally spaced palette hues with a phase of
$45^\circ$, grain level $g=4$, circular CIELAB averaging
\citep{akleman2023circular}, 100 steps per direction, and an
absolute integration distance of $12.5\%$ of the image width.
The comparison is intended to show how the organization of the
flow changes with the polygonal geometry.

\subsection{Alternative Source Images}

We also consider two colorful illustrative input images that differ
considerably in their geometric and chromatic organization. The first
shows brightly colored architectural facades, which contain prominent
straight edges and relatively large color regions. The second shows
flowers and foliage, with organic boundaries and fine local variations.
Both are AI-generated source images created for these supplementary
experiments and resized to $600\times400$ pixels. The resulting
paintings and transformations were produced by the Implicit
Painting software, not by generative AI.

\begin{figure}[htbp!]
\centering
\begin{subfigure}[b]{0.31\textwidth}
\centering
\suppgalleryimage{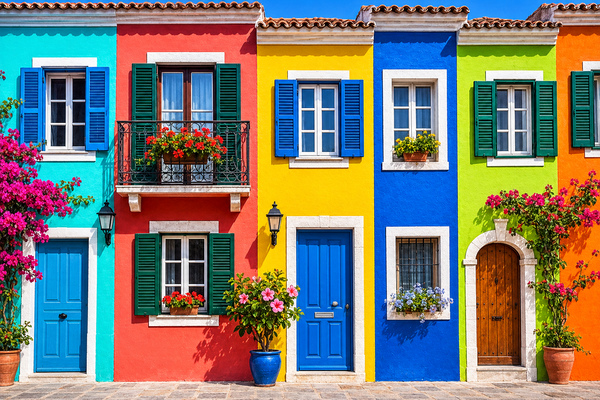}
\caption{Architectural source.}
\end{subfigure}\hfill
\begin{subfigure}[b]{0.31\textwidth}
\centering
\suppgalleryimage{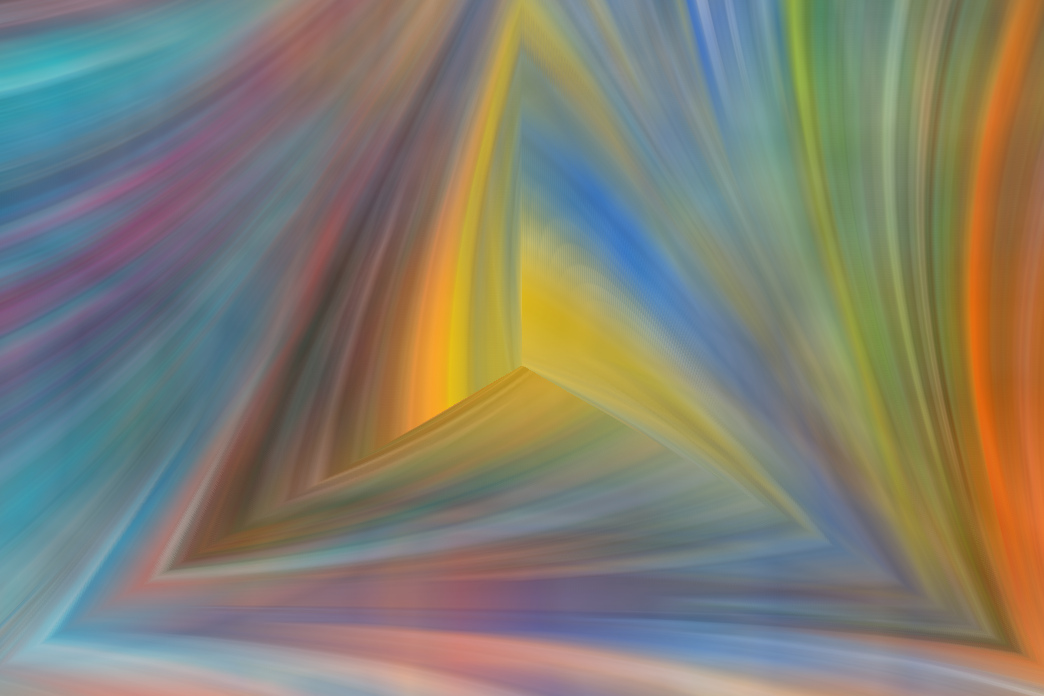}
\caption{CIC painting.}
\end{subfigure}\hfill
\begin{subfigure}[b]{0.31\textwidth}
\centering
\suppgalleryimage{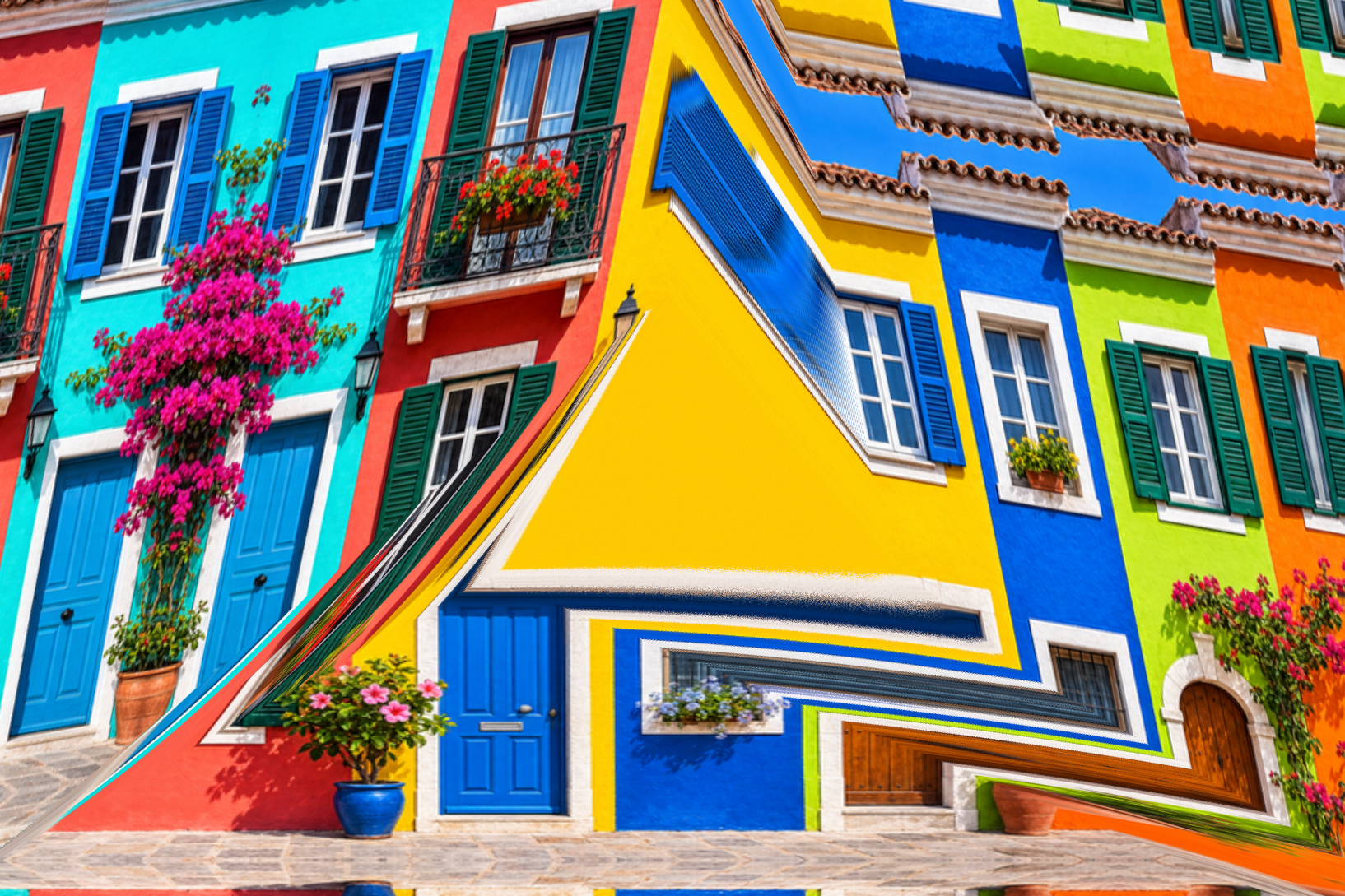}
\caption{Ant Map.}
\end{subfigure}

\medskip
\begin{subfigure}[b]{0.31\textwidth}
\centering
\suppgalleryimage{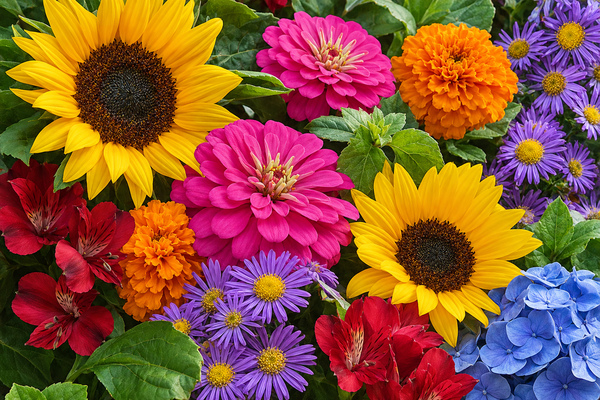}
\caption{Floral source.}
\end{subfigure}\hfill
\begin{subfigure}[b]{0.31\textwidth}
\centering
\suppgalleryimage{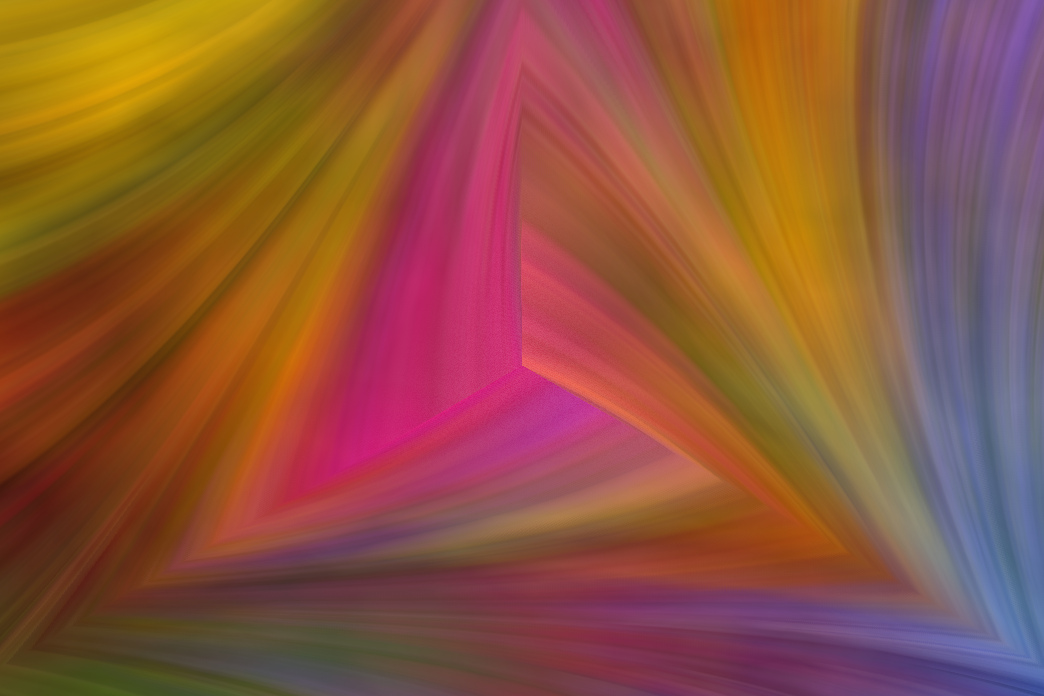}
\caption{CIC painting.}
\end{subfigure}\hfill
\begin{subfigure}[b]{0.31\textwidth}
\centering
\suppgalleryimage{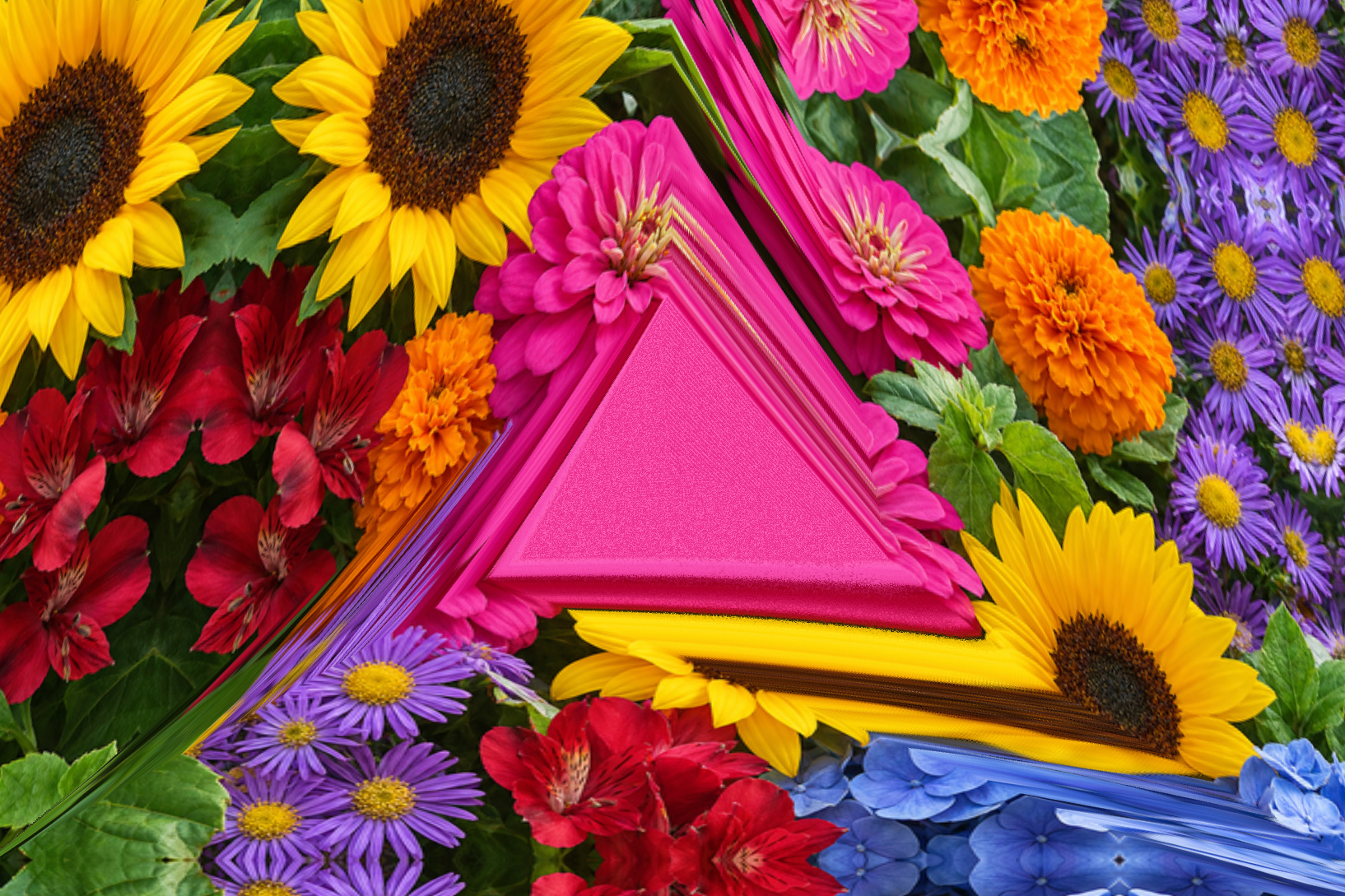}
\caption{Ant Map.}
\end{subfigure}
\caption{Two contrasting colorful source images (left), convolution-based paintings (middle), and backward color transport (right).}
\label{fig:gallery_source_images}
\end{figure}

The comparison in Figure~\ref{fig:gallery_source_images}
uses the same triangular implicit function and field coefficients for
both sources. For the convolution-based paintings, we retained the CIC
settings above but introduced the source-image contribution $t=0.75$.
For the Ant Map, we used an absolute backward transfer distance of
$12.5\%$ of the image width and 100 integration steps. The original
images, their convolution-based paintings, and their flow-based
transformations are juxtaposed to illustrate the effect of changing
the source while retaining the same designed implicit geometry.

\clearpage
\section{Interactive Implicit Painting Software: Quick-Start Guide}
\label{sec:software_guide}

The four interactive applications are accessible through the project
page at
\url{https://people.tamu.edu/~ergun/software/implicit_painting/}.
They share the geometric vector field construction of the main paper
but use the resulting trajectories for different image-generation
operations. This guide provides a starting workflow rather than an
exhaustive description of every interface control. The computational
meaning of the parameters is explained in
Section~\ref{sec:implementation}, and the settings of the illustrated
experiments are reported in the Results section.

\subsection{Common Workflow}

\begin{enumerate}
\item Select an application according to the intended output:
trajectory visualization, abstract or photograph-based painting,
curved integral convolution (CIC), or backward color transport
(Ant Map).
\item Select a predefined implicit curve or enter an expression
for $f(x,y)$ in the equation editor. The smooth union of four
circles in Equation~\eqref{eq:four_circle_union} is a useful
starting example.
\item Adjust the normal and tangential components independently,
using the direction and magnitude controls. For example, attraction
with nonzero tangential motion produces a combination of normal
motion and circulation. The mathematical sign convention is
explained in Section~\ref{sec:theory}.
\item Select the rendering and integration settings, and load a
source image when a photograph or image transformation is desired.
Modify one parameter at a time to distinguish its effect from
changes in the underlying field.
\item Use the image-saving control to export the result as a PNG
file. Record the implicit expression, coefficients, integration
settings, color settings, and source image if the output is to
be reproduced.
\end{enumerate}

\subsection{Getting Started with the Four Applications}

\paragraph{Vector field visualization and abstract painting.}
Select static trajectories to examine the geometric paths, animated
particles to observe their motion, or continuous drawing to create
abstract paintings. As a starting comparison, the four-circle
trajectory example in Figure~\ref{fig:fields} uses 700 randomly
seeded trajectories, up to 80 steps per trajectory, a fixed step
distance of 2 pixels, and a hue of $45^\circ$. The number of colors,
brush lifetime, width, and opacity can then be varied independently.

\paragraph{Photograph-based painting.}
Load a photograph and select either RGB interpolation of HSV palette
colors or the source-dependent CIELAB color construction. The
comparison in Figure~\ref{fig:photo} uses 100 concurrent brushes,
a maximum lifetime of 80 integration steps, a stroke width of
2 pixels, an opacity of 0.5, and four palette directions with a phase
of $45^\circ$. Vary the source contribution $t$ from 0 to 0.75
to explore the relationship between randomized colors and the
original photograph. Pause or restart the painting when required.

\paragraph{Curved integral convolution (CIC).}
Begin with a randomized texture ($t=0$) and a prescribed implicit
curve. For example, use four palette hues, a phase of $45^\circ$,
noise grain level $g=4$, RGB noise generation, arithmetic RGB
averaging, 100 samples per direction, and an absolute integration
distance of $12.5\%$ of the image width. Increasing the photograph
contribution produces the transition illustrated in
Figure~\ref{fig:randomness_transition}. Keeping the noise texture
fixed while changing the averaging method permits comparisons
such as Figure~\ref{fig:cic_color_average}.

\paragraph{Ant Map: backward color transport.}
Load a photograph or calibration grid, select the implicit curve and
flow parameters, and choose absolute-distance integration. Begin with
a backward transfer distance of zero and increase it, for example,
to $12.5\%$ and $25\%$ of the image width, as in
Figure~\ref{fig:transport}. Choose a sufficiently large number of
integration steps and retain it when comparing transfer distances.
This application samples a source position at the endpoint of the
backward trajectory rather than averaging colors along the path.

\paragraph{Reproducibility.}
For the stochastic drawing modes, independently generated images may
differ in individual strokes even when their geometry and parameters
are identical. When comparing CIC renderings, retain the same cached
noise texture. The exact source image and the software version should
also be recorded. The web-based project page provides access to the
interactive interfaces, where users can explore additional parameter
combinations beyond those included in the paper.


\end{document}